\documentclass[pdflatex,sn-mathphys-num]{sn-jnl}
\usepackage{multirow}%
\usepackage{amsmath,amssymb,amsfonts}%
\usepackage{amsthm}%
\usepackage{mathrsfs}%
\usepackage[title]{appendix}%
\usepackage{textcomp}%
\usepackage{manyfoot}%
\usepackage{booktabs}%
\usepackage{algorithm}%
\usepackage{algorithmicx}%
\usepackage{algpseudocode}%
\usepackage{listings}%
\usepackage{yhmath} %
\usepackage[bbgreekl]{mathbbol}%
\usepackage{yfonts}%
\numberwithin{equation}{section}%
\usepackage{placeins}%
\usepackage{xcolor}
\usepackage{graphicx}%
\usepackage{soul}
\definecolor{TODOcolor}{HTML}{888800}
\definecolor{REDcolor}{HTML}{ff8888}
\definecolor{CYANcolor}{HTML}{00ffff}
\definecolor{olivegreen}{HTML}{BAB86C}
\definecolor{teagreen}{rgb}{0.82, 0.94, 0.75}
\definecolor{lightpurple}{rgb}{0.82, 0.75, 0.94}
\definecolor{lightyellow}{rgb}{1.00, 1.00, 0.13}

\DeclareFontFamily{U}{rcjhbltx}{}
\DeclareFontShape{U}{rcjhbltx}{m}{n}{<->rcjhbltx}{}
\DeclareSymbolFont{hebrewletters}{U}{rcjhbltx}{m}{n}
\let\aleph\relax\let\beth\relax
\let\gimel\relax\let\daleth\relax
\DeclareMathSymbol{\aleph}{\mathord}{hebrewletters}{39}
\DeclareMathSymbol{\beth}{\mathord}{hebrewletters}{98}
\DeclareMathSymbol{\gimel}{\mathord}{hebrewletters}{103}
\DeclareMathSymbol{\daleth}{\mathord}{hebrewletters}{100}
\DeclareMathSymbol{\lamed}{\mathord}{hebrewletters}{108}
\DeclareMathSymbol{\mem}{\mathord}{hebrewletters}{109}
\DeclareMathSymbol{\ayin}{\mathord}{hebrewletters}{96}
\DeclareMathSymbol{\tsadi}{\mathord}{hebrewletters}{118}
\DeclareMathSymbol{\qof}{\mathord}{hebrewletters}{113}
\DeclareMathSymbol{\shin}{\mathord}{hebrewletters}{152}
\DeclareSymbolFontAlphabet{\mathbbm}{bbold} 
\DeclareSymbolFontAlphabet{\mathbb}{AMSb}
\newcommand{\beq}{\begin{equation}}
\newcommand{\eeq}{\end{equation}}
\newcommand{\beqa}{\begin{eqnarray}}
\newcommand{\eeqa}{\end{eqnarray}}
\newcommand{\bea}{\begin{align}}
\newcommand{\eea}{\end{align}}
\newcommand{\nn}{\nonumber}

\newcommand{\pbr}[2]{ \{ \hspace*{-2.5pt} [\hspace*{1.4 pt} #1 , #2\hspace*{1.4 pt} ] 
\hspace*{-2.5pt} \} }

\newcommand{\der}{\partial}

\newcommand{\inn}{\hspace*{2pt}\raisebox{-1pt}{\rule{6pt}{.3pt}\hspace*{0pt}\rule{.3pt}{8pt}\hspace*{3pt}}}

\newcommand{\ka}{\varkappa}

\newcommand{\Phib}{\overline{\Phi}}

\newcommand{\bx}{{\mathbf{x}}}

\newcommand{\bv}{{\mathbf{v}}}

\newcommand{\abar}{\bar{a}{}} 
\newcommand{\bbar}{\bar{b}{}} 
\newcommand{\cbar}{\bar{c}{}} 
\newcommand{\omt}{\tilde{\omega}{}}

\newcommand{\ugamma}{\underline{\gamma\!}\,}

\newcommand{\abbar}{\bar{\bar{a}}}
\newcommand{\bbbar}{\bar{\bar{b}}}
\newcommand{\mubbar}{\bar{\bar{\mu}}}
\newcommand{\gothtext}[1]{{\frakfamily\large #1}}
\theoremstyle{thmstyleone}%

\theoremstyle{thmstyletwo}%
\theoremstyle{thmstylethree}%

\begin{document}
\title[Non-Keplerian galaxy rotation curves from quantum fluctuations of the spin connection]{Towards non-Keplerian galaxy rotation curves from quantum fluctuations of the spin connection} 
\author[1]{\fnm{M.E.} \sur{Pietrzyk}}
\author[2,3]{\fnm{V.A.} \sur{Kholodnyi}}
\author*[2,4]{\fnm{I.V.} \sur{Kanatt\v{s}ikov}}
\author[5]{\fnm{J.} \sur{Kozicki}}
{\small 
\affil[1]{\orgdiv{School of Physics and Astronomy}, \orgname{University of Birmingham}, 
\city{Birmingham}, \postcode{B15 2TT}, 
\country{UK}}
\affil[2]{\orgdiv{Archimedes Institute for Fundamental and Interdisciplinary Science Research, 
213 Rue de la Soleillette, 
Saint-Rapha\"{e}l, 83700, 
France}} 
\affil[3]{\orgdiv{Wolfgang Pauli Institute, 
 Vienna 1090,~Austria}} 
\affil*[4]{\orgname{National Quantum Information Center in Gda\'nsk}, 
{Gda\'nsk},~{80-309},~\country{Poland}}
\affil[5]{\orgdiv{Faculty of Applied Physics and Mathematics}, \orgname{Gda\'{n}sk~University~of~Technology}, \city{Gda\'{n}sk},~\postcode{80-233},~\country{Poland}}
} 

\abstract{We further develop the first-principles derivation of
modified Newtonian dynamics emerging for nonrelativistic test particles in a gravitational field on the background of the quantum spin connection foam (SCF), which describes the quantum state of Minkowski spacetime and its Galilean limit within precanonical quantum gravity (pQG). We extend our earlier derivations of qMOND, MOND, and mMOND from the second, third, and fourth moments of the geodesic equation (i.e., averages of its powers over the quantum spin connection) to the fifth and sixth moments. The resulting qMOND potentials are expressed in terms of bivariate and trivariate Lauricella functions, respectively. From the fifth moment we derive a modification of Milgrom's MOND (mMOND), while the sixth moment recovers the original MOND formulation; both regimes prove to be consistent with the observed baryonic Tully--Fisher relation, with mMOND predicting slightly different theoretical power-law indices that remain within observational errors. We obtain new, theoretically derived interpolating functions (IFs) $\mu^{(5)}$ and $\mu^{(6)}$ and demonstrate that both the acceleration-based (via $\mu$) and force-based (via $\nu$) formulations of MOND and mMOND emerge at low accelerations or forces, respectively, as an effect of the SCF in the non-inertial frame defined by the Galilean SCF's own effective mean-field acceleration arising from high moments of the spin connection distribution given by pQG. Finally, we derive non-Keplerian galaxy rotation curves (in the point-mass approximation) from first principles within the pQG/SCF framework, without postulating dark matter halos, and present the effective ``phantom halo'' density profiles emerging as a universal consequence of the immersion of massive bodies in the quantum SCF.}


\maketitle
\begin{flushright}
  
  \gothtext{Derive, don't postulate!}
  
  \vspace*{2pt}
  
  {\scshape\small Jerzy Lewandowski}\footnote{In memoriam Jerzy Lewandowski (1959--2024). The motto above is from his review talk on spin foams in loop quantum gravity given around 2015, as remembered by IK. The notion of ``spin connection foam'' was prompted by the term but not the LQG framework; Jerzy, we suspect, would have regarded it with his characteristic caution. %
    }
\end{flushright}

\vspace*{10pt}
\tableofcontents
\section{Introduction}

The quest for  
a synthesis of quantum theory and general relativity 
capable of producing observable predictions at achievable energy scales has a long history dating back to early investigations \citep{dedonder26,rosenfeld1,salisbury,rosenfeld2,rocci,bronstein,gupta,feynman}. In recent years, 
the area of sub-Planckian ``quantum gravity phenomenology'' has been widely explored from a variety of perspectives 
from quantum information to quantum cosmology \citep{ameli1,menezes,addazi,alonso,freidel,vedral,white25,qgrdm,smolin,cadoni20,cadoni19,bojow,eichhorn,oppenh23,kiefer23,riahi,wieland26,aspelm,koch26,koch26s,oriti26,neutrino,hamber,carlip,xue,tallinn26,mandal26}. 

In a series of recent papers \citep{mg17,epl25,bial22,dice24,mpla25,igmon25},
we argued that quantum gravitational effects are already observable in
galactic and cosmological phenomena --- namely through the small
cosmological constant, Milgrom's acceleration threshold $a_0$ in MOND,
and the modification of Newtonian dynamics at accelerations of the order
of $a_0 \sim \sqrt{\Lambda}$ (in units $c=1$), which manifests itself in
galactic outskirts. This approach allowed us to derive, from first
principles, non-Keplerian galaxy rotation curves at large galactocentric
distances, consistent with MOND postulates while extending beyond them,
all without invoking postulated galactic dark matter halos or
modifications of general relativity posing as alternatives to dark matter.

These results were obtained within precanonical quantum gravity (pQG),
a framework initially formulated in the metric approach
\citep{ikm1,ikm2,ikm3,ikm4}. In that early formulation, however, the
spin connection term in the Dirac operator --- a crucial component of
precanonical quantization --- was treated as emergent from
self-consistency with the classical averaged metric. This made the
covariant Schr\"odinger equation non-linear and integro-differential,
in potential conflict with the fundamental superposition principle of
quantum theory. That limitation was subsequently resolved in the
precanonical quantization of vielbein gravity
\citep{ikv1,ikv2,ikv3,ikv4,ikv5}, which is based on a Dirac-like
analysis of constraints in the singular De Donder--Weyl (DDW)
Hamiltonian formulation \citep{mydirac} applied to the vielbein
Einstein--Palatini Lagrangian, followed by quantization of the
corresponding Dirac brackets.

Precanonical quantization relies on the DDW Hamiltonian formulation of
field theory --- a manifestly covariant framework that treats space and
time on an equal footing, without requiring a $3+1$ split
\citep{dedonder11,dedonder,rund,kastrup}, and without using classical 
artifacts of infinite-dimensional 
spaces of field configurations or initial (boundary) data. 
It extends the canonical
Hamiltonian formalism of field theory, which is limited to globally
hyperbolic spacetimes, to general spacetimes, and takes the
Poincar\'e--Cartan form of the calculus of variations \citep{kastrup}
as its starting point. The arena of this formulation is the
finite-dimensional extended polymomentum phase space --- the
polymomentum phase space bundle over spacetime, whose sections are
classical field configurations; the infinite-dimensional space of these
configurations serves as the arena of the canonical covariant phase
space formulations. A central development was the construction of
Poisson--Gerstenhaber and Dirac brackets defined on differential forms
\citep{ik5,mybr1,mybr2,mybr3,mydirac}, which generalize the classical
Poisson algebra to the DDW Hamiltonian formulation and provide the
algebraic foundation of precanonical quantization.

This construction uses the equivalence class of Poincar\'e--Cartan forms
modulo semibasic forms of top degree $n$ --- the polysymplectic
structure --- as an algebraic device generating brackets of observables,
which are represented by differential forms of all horizontal degrees;
the brackets are then the Schouten--Nijenhuis brackets of multivector
fields mapped to forms by the polysymplectic structure. The underlying symmetry, 
that of graded polysymplectomorphisms, was already
formulated in \citep{mybr1} and was later carried over, together with the
construction of graded brackets, to general multisymplectic manifolds with a
closed non-degenerate $n+1$-form of degree higher than two as the defining
structure \citep{cantrijn1,cantrijn2}. When the polysymplectic structure
was introduced \citep{mybr1}, its definition as an equivalence class was
inspired by the discussion in Cari\~nena et al.\ \citep{carinena91},
although the idea was set aside in that paper.

An earlier version of the bracket, due to Goldschmidt \citep{gold73} and
Kijowski \citep{kij73}, uses the full Poincar\'e--Cartan form as an
analogue of the symplectic form in mechanics --- the origin of the term
``multisymplectic'', an inherently misleading choice in this context, as
is the tendency to call the bracket, and the later brackets of the same
tradition, Poisson. The Goldschmidt--Kijowski bracket, however, is
defined only on a narrow class of $(n-1)$-forms: it is neither a Poisson
bracket nor even a Lie one, its Jacobi identity holding only up to
homotopy. It is therefore unsuitable both for a bracket form of the DDW
Hamiltonian equations and as a basis for quantization: no product can be
defined on $(n-1)$-forms, and the lack of an exact Jacobi identity is
incompatible with Dirac quantization, which replaces Poisson brackets by
commutators. Even the later introduction of graded Lie brackets
\citep{cantrijn1,cantrijn2} and of $L_\infty$ brackets \citep{rogers} on
general multisymplectic ($n$-plectic) manifolds  
has not removed the limitation inherited from the
original multisymplectic framework in either sense of the term: the
putative multisymplectic analogues of Poisson brackets remain graded Lie
(or Leibniz) brackets or their homotopy $L_\infty$ analogues, unlikely to
provide a basis for Dirac quantization or a bracket form of the field
equations. The way out was found in \citep{mybr1}: the polysymplectic
alternative, internally consistent in its terminology from the
polymomentum phase space onwards and replacing the multiphase space of
\citep{kij73}, has vindicated itself by allowing one to traverse, within
a few decades, the path leading from the then novel mathematical
structures of the De Donder--Weyl Hamiltonian theory through precanonical
quantization and precanonical quantum gravity to the observed phenomena
in the sky \citep{mg17,epl25,bial22,dice24,mpla25}. 
By contrast, multisymplectic geometry, whose mathematical luster has
not delivered on the promise that has kept a generation of
multisymplectic geometers working within the general multisymplectic
framework, has yet to demonstrate how it treats fields or variational
problems in physics without tweaking the formalism by incorporating
elements of the polysymplectic framework, which has been in place since
\citep{mybr1} and has subsequently been further developed --- within the 
mathematical rigor of theoretical physics --- in \citep{mybr2,mybr3,ik5}  
(see below).~{\it Non omne quod nitet aurum est.}

Instead, the polysymplectic structure, viewed as an equivalence class --- with
operations that do not depend on the choice of a representative and
hence are connection-, coordinate- and chart-independent, as shown
explicitly in \citep{mybr2,paufler1} --- has led, among other results \citep{mybr1,mybr2,mybr3,ik5,ik-basic,ik-bial95,ik-novel},  
to the following: 
\begin{itemize}
\item the formulation of the polysymplectomorphism symmetry
of the polysymplectic form in terms of the generalized graded Lie
derivative with respect to multivector fields;
\item the concept of horizontal Hamiltonian forms of different degrees
(whose exterior differentials can be mapped to multivectors via the
polysymplectic structure) as representatives of observables or of
suitable field variables in the DDW formalism;
\item the Poisson brackets on those form-valued field variables,
induced by the Schouten--Nijenhuis brackets of the Hamiltonian
multivectors;
\item the representation of the DDW Hamiltonian field equations via the
bracket with the DW Hamiltonian function and the exterior differential;
\item the identification of the Gerstenhaber algebra of Hamiltonian
forms as the analogue, within the DDW theory, of the Poisson algebra of
functions on the phase space in mechanics;
\item the Hamiltonian Noether theorem;
\item the identification of the conjugate pairs of form-valued
variables, which generalize the Heisenberg subalgebra and are suitable
for quantization via the Dirac rule.
\end{itemize}
These constructions thus predate by three decades the recent
incorporation of similar structures, to name but a few
\citep{deleon24,deleon25a,deleon25b,deleon26}, within more general
frameworks of action-dependent Herglotz-type field theories and
multicontact geometry, whose practical relevance in fundamental
physics remains to be seen.

The brackets defined by the polysymplectic structure were first
identified as a Gerstenhaber algebra in \citep{mybr1,ik-basic} and, with
the exterior product of semibasic forms, as a higher-order Gerstenhaber
algebra in \citep{mybr2}. The genuine Poisson--Gerstenhaber structure,
with the co-exterior product
$F\bullet G=\ast^{-1}(\ast F\wedge\ast G)$ defined on the space of
Hamiltonian semibasic forms via the map given by the top horizontal
form \citep{ik5}, was published in \citep{mybr3}; this predates the cup
product constructed via the same map in \citep{deleon25a}. 
The same applies to the Gerstenhaber algebra itself, to the bracket
representation of the field equations in terms of the exterior
differential and the bracket with the DW Hamiltonian function, and to
the consequent Noether theorem --- and even to examples similar to
those treated in \citep{mybr1,mybr2,ik1}. In fact, even more complicated
field theories have been treated in \citep{tp1,tp2,mx19,mx21,mx26,barb} 
using the polysymplectic framework and a generalized Dirac bracket of form-valued variables
for  the analysis of DDW constraints.  
Even the generalized Leibniz rule of the ``extended Poisson bracket'' introduced in
\citep{grabowski} (eq.~(4.36)), used in \citep{deleon25b}, follows the
pattern of the graded higher-order Leibniz rule
for the higher-order Gerstenhaber algebra presented in 
\citep{mybr2} (see eq.~(3.23)).

The quantization
procedure based on Dirac's replacement of Poisson--Gerstenhaber brackets
by commutators naturally leads to a hypercomplex extension of quantum
theory, in which operators and wavefunctions take values in the
spacetime Clifford algebra.
(Note that, while multisymplectic and polysymplectic geometries have
been extensively studied \citep[see, e.g.,][]{sardan,deleon,gotay,
romanroy,bridges09,wurz,forger,jose,sloan}, they do not, in general,
provide a working definition of Poisson and Dirac brackets suitable for
field quantization. The alternative definitions proposed in the literature
\citep{mydkp,struck,deleon25a,deleon25b,martinez} either lack the
algebraic properties required for quantization or fall within the
context of action-dependent field theories or of other geometrized
formulations of the covariant DDW formalism, incorporating  structures
originally found within the approach based on the polysymplectic structure, as
described above.) 
 Indeed, the Clifford-algebra-valued quantities arise directly as a result of Dirac 
quantization of the brackets of field variables represented by differential forms.

In the resulting formulation, quantum fields are described by Clifford-algebra-valued wave functions defined over the finite-dimensional (covariant configuration) bundle coordinatized by field variables and spacetime coordinates, rather than by functionals over field configurations, operator-valued distributions, or nets of local observable algebras. The dynamics is governed by a manifestly covariant, Dirac-like precanonical Schr\"odinger equation. Although this contrasts sharply with the infinite-dimensional Schr\"odinger functional formulation of canonical quantization, the standard functional Schr\"odinger representation has been shown to emerge from the precanonical quantization framework for infinitesimal $1/\varkappa$ \citep{iks1,iks2,iksc1,iksc2,iksc3,iky1,iky3}. Here, $\varkappa$ is an ultraviolet parameter with dimensions of inverse spatial volume that naturally arises in the representation of basic $(n-1)$-forms $\upsilon_\mu := \partial_\mu \mathbin{\inn} (dx^0 \wedge dx^1 \wedge dx^2 \wedge dx^3)$ (for $n=4) $ by dimensionless Clifford algebra elements via the quantization map $\upsilon_\mu \mapsto \frac{1}{\varkappa}\gamma_\mu$.

Furthermore, the analysis of the DDW Hamiltonian operator in $SU(2)$ quantum Yang--Mills theory \citep{my-ymmg} indicates that the physical scale of $\varkappa$ is intimately tied to the mass gap scale of non-Abelian gauge theories. This connection provides a bridge, within pQG, for estimating the
realistic value of the cosmological constant, $\Lambda \sim (8\pi G \hbar \varkappa)^2$, and of the Milgromian
acceleration threshold, $a_0 \sim 8\pi G \hbar \varkappa$ --- both linked to the Planck scale of $\hbar G$ and to the (hadronic) scale of
$\varkappa$ \citep{ik-mink,tp1,tp2,mg17,epl25,dice24,bial22}. 

The connection with MOND --- a phenomenological modification of
Newtonian dynamics at low accelerations, invoked in the context of the
missing-mass problem and the flat rotation curves of galaxies
\citep{mond1,mond2,mond3,mond4,mond5,mondwhite} --- has been
established in \citep{bial22,mg17,dice24,epl25,mpla25} by considering
a test particle moving in the spin connection foam (SCF) --- a
background of a fluctuating spin connection describing the quantum
geometry of spacetime in pQG.

This paper further develops and refines our earlier considerations
regarding the quantum gravitational origin of MOND and its
generalizations. 
Specifically, we extend our analysis in
\citep{mpla25} to the fifth and sixth moments of the spin connection,
derive new MOND interpolating functions (IFs) $\mu^{(5)}$ and $\mu^{(6)}$ 
and the series of inverse interpolating functions (IIFs) $\nu^{(n)}$, $n=2,\ldots,6$,  
directly from the physical picture underlying the emergence of MOND
and mMOND from qMOND --- i.e., from the dynamics of a test particle
moving in the SCF. Along the way, we obtain, a weakly $r$-dependent  
generalization of the baryonic Tully--Fisher relation: the asymptotic
rotation speed scales with baryonic mass and galactocentric distance
as $(M^5/r)^{1/18}$ and $(M^{13}/r)^{1/50}$ for the 3rd- and
5th-order mMOND, in close proximity to the classic MOND prediction
$v_\infty\propto M^{1/4}$. The same dynamics is shown to source, for a point mass immersed in the
SCF, phantom density profiles with no Newtonian counterpart: in MOND
and mMOND they mirror the standard MOND phantom halos, whose tails
decay more slowly than those of any conventional dark matter halo ---
the same slow asymptotics that underlies the generalized
Tully--Fisher relation above --- while the phantom mass grows without
saturation.
We also complement the description of the SCF given in
\citep{mg17,epl25,bial22,dice24} with a constraint on the quantum
state of Minkowski spacetime, which may prove useful in future
post-Newtonian and relativistic considerations, such as gravitational
lensing in MOND treated as an effect of the SCF in pQG.

This work is structured as follows. In Section~2 we outline basic
elements of precanonical quantum gravity in the vielbein formulation
and describe its simplest solutions representing the SCF of Minkowski
and Galilean spacetimes. In Section~3 we recall the results of our
previous studies of the quantum modifications of Newtonian dynamics
emerging from the quantum randomness of the spin connection. Then, in
Sections~4 and~5, we study the modifications of the Newtonian
potential and Newtonian dynamics associated with the fifth and sixth
moments of the spin connection, respectively. The quantum
generalizations of the Newtonian potential (qMOND potentials) are
found to be expressible in terms of bivariate and trivariate Lauricella
functions; we also present the corresponding rotation curves, explain
the transition from the qMOND to the mMOND and MOND regimes along with
the corresponding theoretically derived interpolating functions
$\mu^{(5)}$ and $\mu^{(6)}$, and discuss the mMOND version of the
baryonic Tully--Fisher relation with the exponent $13/50 = 0.26$
instead of the standard $1/4$. In Section~6 we graphically compare our
derived interpolating functions with those known in MOND. In
Section~7 we show how MOND and mMOND emerge in the force-based
formulation --- from the same physical picture based on pQG/SCF rather
than by a formal inversion of the acceleration-based formulation ---
and compare our theoretically derived IIFs $\nu^{(n)}$ with those
commonly used in MOND phenomenology, including the RAR. In Section~8
we discuss the phantom density profiles for qMOND of orders 2--6, MOND
of orders 2, 4, and 6, and mMOND of orders 3 and 5. Finally, in
Section~9 we draw conclusions and outline perspectives.

\section{Precanonical quantization of gravity and quantum spin connection foam}

Let us briefly recall the necessary elements of precanonical quantization of pure vielbein gravity following earlier presentations \citep{ikv1,ikv2,ikv3,ikv4}. The starting point is the Einstein-Palatini Lagrangian density expressed in terms of vielbein variables: 
\beq \label{lagra} 
{\mathfrak L}= \frac{1}{8\pi G} \left( {\mathfrak e} e^{\alpha}_I e^{\beta}_J \left(\der_{[\alpha} \omega_{\beta ]}^{IJ} +\omega_{[\alpha}^{IK}\omega_{\beta ] K}{}^J \right) - \Lambda {\mathfrak e}\right) , 
\eeq 
where the independent dynamical fields are the tetrad components $e^{\alpha}_I$ and the spin connection components $\omega_\alpha^{IK}$, ${\mathfrak e} = \det(e^I_\mu)$, and $\Lambda$ denotes the cosmological constant. We set $c=1$ for convenience. The approach outlined below works in any number dimensions and signatures. However, we will use it in this paper in the context of $(1+3)-$dimensional spacetime. 

Within the De Donder--Weyl (DDW) Hamiltonian framework \citep{dedonder11,dedonder,kastrup,rund} 
 polymomenta associated with the field variables $(e,\omega)$ are introduced, leading to primary constraints: 
 \begin{align} \label{constr} \begin{split} 
 {\mathfrak p}{}^\alpha_{e^I_\beta} = \frac{\der {\mathfrak L} }{\der\der_\alpha e^I_\beta} \approx 0, \quad {\mathfrak p}{}^\alpha_{\omega_\beta^{IJ}} =\frac{\der {\mathfrak L} }{\der \der_\alpha{\omega_\beta^{IJ}}} \approx \frac{1}{8\pi G} {\mathfrak e} e^{[\alpha}_Ie^{\beta ]}_{J }.
\end{split} 
\end{align} 
On the constraint surface (\ref{constr}), the DDW Hamiltonian density takes the form: 
\beq 
\label{eham} 
\mathfrak{e} H \approx -{\mathfrak p}{}^\alpha_{\omega_\beta^{IJ}}\omega_\alpha^{IK}\omega_{\beta K }{}^J
+ \frac{1}{8\pi G}\Lambda {\mathfrak e}. 
\eeq
Analysis of these constraints using the generalized Dirac bracket formalism for DDW formulation \citep{mydirac,tp1,tp2,barb}
yields the following fundamental Dirac brackets  of differential--form--valued field and polymomentum variables 
\begin{align} \label{dbra}
\pbr{{\mathfrak p}^\alpha_e}{e' \upsilon_{\alpha'}}{\!}^D &=0, \nn \\ 
\quad \pbr{p^\alpha_\omega}{\omega'\upsilon_\beta}{\!}^D &= \delta^\alpha_\beta \delta_\omega^{\omega'} ,  \\
\quad 
\pbr{{\mathfrak p}^\alpha_e }{ {\mathfrak p}_\omega^{\alpha'} \upsilon_{\alpha'}}{\!}^D &=\pbr{{\mathfrak p}^\alpha_e }{\omega \upsilon_{\alpha'}}{\!}^D =\pbr{{\mathfrak p}^\alpha_\omega}{e' \upsilon_{\alpha'}}{\!}^D =0 , \nn
\end{align}
along with analogous expressions for other pairs of $0-$ and $3-$form--valued 
field variables $(e, \omega)$ and their polymomenta ${\mathfrak p}^\alpha_e, {\mathfrak p}^\alpha_\omega$.  

Quantization of those brackets proceeds via the generalized Dirac quantization rule 
\beq 
[\hat{F}, \hat{G}] = - i\hbar \widehat{\mathfrak{e} \pbr{F}{G}{}^D} ,
\eeq 
 resulting in operator representations: 
\beq 
\hat{e}{}^\beta_I = - 8\pi i G \hbar\ka \ugamma{}^{J}\frac{\der}{\der \omega_{\beta}^{IJ}} ,
\label{ebiop} 
\eeq 
\beq 
\hat{g}{}^{\mu\nu} = - 64 \pi^2 G^2 \hbar^2\ka^2 \eta^{IK} \eta^{JL} \frac{\der^2}{\der {\omega_\mu^{IJ}} \der {\omega_\nu^{KL}}} , 
\label{gop} 
\eeq 
where $\ugamma^I \ugamma^J + \ugamma^J \ugamma^I = 2 \eta^{IJ}$, and $\ka$ is the ultraviolet parameter intrinsic to precanonical quantization, with the dimension of an inverse spatial volume.

The dynamics of quantum gravity in this approach is governed by the precanonical Schr\"odinger equation: 
\beq \label{pseq}
 ({i\hbar\varkappa\not\!\hat{\nabla} - \hat{H}}) \Psi =0 , 
\eeq 
with the DDW Hamiltonian operator  obtained from (\ref{eham}): 
\beq 
\hat{H} = 8\pi G \hbar^2\ka^2 \ugamma^{IJ} \omega_\alpha^{KM}\omega_{\beta M}{}^L \frac{\der}{\der \omega_{\beta}^{KL}} \frac{\der}{\der \omega_{\alpha}^{IJ}} + \frac{1}{8\pi G} \Lambda  
\label{hDDWoper} \eeq 
and the quantized Dirac operator 
\beq 
\hat{\not\hspace*{-0.2em}\nabla} = - 8\pi i G \hbar\ka \ugamma{}^{IJ}\frac{\der}{\der \omega_{\mu}^{IJ}} \left(\der_\mu 
+ \frac{1}{4} \omega_{\mu KL}\ugamma{}^{KL} \stackrel{\leftrightarrow}{\vee}\right) , 
\label{nablaoper} \eeq 
both defined by  the procedure of quantization of DDW Hamiltonian systems with constraints.  
 The tetrad-induced spacetime Dirac matrices $\gamma^\mu = e^\mu_I \ugamma^I$ become differential operators via (\ref{ebiop}), 
 and the spin connection term acts on the Clifford-algebra-valued wave function $\Psi (\omega, x)$ through the commutator: 
 \beq \label{cprod} 
 {\ugamma}{}^{IJ} \stackrel{\leftrightarrow}{\vee} \Psi = \frac12 \left[\ \ugamma{}^{IJ}, \Psi\ \right] . 
 \eeq

Thus the manifest form of the precanonical Schr\"odinger equation for quantum gravity is given by: 
\beq \label{psegrav} 
\ugamma{}^{IJ} \frac{\der}{\der \omega_{\mu}^{IJ}} 
\Big ( \der_\mu + \frac{1}{4} \omega_{\mu}^{KL}\ugamma{}_{KL} \stackrel{{\leftrightarrow}}{\vee}
-\ \omega_{\mu M}^{K}\omega_{\beta}^{ML} \frac{\der}{\der \omega_{\beta}^{KL}} \Big) \Psi (\omega,x) 
- \lambda \Psi (\omega,x) = 0 ,
\eeq 
where the dimensionless parameter 
\beq \label{lam} 
\lambda = \frac{\Lambda}{ (8\pi G \hbar\varkappa)^2}
\eeq 
encodes the fundamental constants $G$, $\hbar$, and the precanonical quantization scale $\ka$. 
The invariant scalar product for Clifford-algebra-valued wave functions is defined as: 
\beq 
\label{scprod} \left\langle \Phi | \Psi \right\rangle = \mathrm{Tr} \! \int \prod_{\mu, I,J} d \omega_\mu^{IJ}  \left( \Phib\  \hat{\mathfrak e}{}^{-6} \Psi \right ), 
\eeq 
with $\Phib = \ugamma{}^0 \Phi^\dagger \ugamma{}^0$ and $\hat{\mathfrak e}{}^{-6} = \widehat{\det(g^{\mu\nu})}{}^3$, 
constructed from the metric operator in (\ref{gop}). 

In this framework, quantum gravity is described by solutions of (\ref{psegrav}): the Clifford-algebra-valued amplitudes $\Psi(\omega, x)$ and 2-point functions $\left< \omega, x | \omega', x'\right>$, which are Green's functions of (\ref{psegrav}). They represent a quantum geometry of spacetime called the spin connection foam (SCF). In the next section we will consider the simplest SCF corresponding to 
quantum analogs of Minkowski and Galilean spacetimes.

\subsection{SCF of quantum Minkowski and Galilean spacetimes}

We now recall the construction of the spin connection foam (SCF) corresponding to the quantum analog of Minkowski spacetime in Cartesian coordinates, where all components of the spin connection vanish at the classical level, i.e., in the precanonical Schr\"odinger equation~(\ref{psegrav}) we set $\omega_\mu^{IJ} = 0$; 
this treatment generalizes and complements the earlier considerations in \citep{epl25,dice24,bial22,ik-mink}.
In this setting, assuming a vanishing cosmological constant $\Lambda = 0$, equation~(\ref{psegrav}) reduces to a much simpler equation 
\begin{equation} \label{36_rev}
\ugamma^{IJ}D_{IJ} \Psi = 0 \,, 
\end{equation}
where we use the notation $D_{IJ} = \der_{\omega_\mu^{IJ}} \der_\mu$. 
We will adopt the standard notation for the Minkowski spacetime Dirac matrices: $\gamma^I, \gamma^{IJ}, ...$ 
instead of $\ugamma^I,  \ugamma^{IJ}, ...$ in the previous section. 
Squaring the operator in (\ref{36_rev}), using the standard Clifford algebra identity
\beq \label{clid}
\gamma^{IJ}\gamma^{KL}=\gamma^{IJKL}+\big(\eta^{JK}\gamma^{IL}-\eta^{JL}\gamma^{IK}-\eta^{IK}\gamma^{JL}+\eta^{IL}\gamma^{JK}\big)+\eta^{IL}\eta^{JK}-\eta^{IK}\eta^{JL}, 
\eeq
and %
the representation~(\ref{gop}) of the metric operator, 
 we obtain the operator identity 
\begin{equation} \label{1_re}
\big(\gamma^{IJ}D_{IJ}\big)^2=   %
\frac{2}{a_*^2}\,
\hat g^{\mu\nu}\partial_\mu\partial_\nu+\gamma^{IJKL}D_{IJ}D_{KL}  , 
\end{equation}
with $a_*= 8\pi G\hbar \varkappa$. 
The last term can be rewritten in terms of the tetrad operator (\ref{ebiop}) %
as 
\beq \label{1are}
{a_*^2\,\gamma^{IJKL}D_{IJ}D_{KL}=\hat g^{\mu\nu}\partial_\mu\partial_\nu + 
\tfrac12\,\gamma^{IK}[\hat e^\mu_I,\hat e^\nu_K]\,\partial_\mu\partial_\nu} \,.
\eeq
Substituting (\ref{1are}) into (\ref{1_re}) we obtain 
\beq \label{DD}
\big(\gamma^{IJ}D_{IJ}\big)^2 \Psi = \frac{3}{a_*^2}\,\hat g^{\mu\nu}\partial_\mu\partial_\nu  \Psi 
+ \frac{1}{2a_*^2}\,\gamma^{IK}[\hat e^\mu_I,\hat e^\nu_K]\,\partial_\mu\partial_\nu  \Psi .
\eeq

According to the correspondence principle, to characterize the SCF associated with Minkowski spacetime, we require  solutions satisfying 
\begin{align} \label{averg}
\langle \hat{g}^{\mu\nu}  \rangle &= \eta^{\mu\nu} \,, \\
\label{averee}
\langle  \gamma^{IK}[\hat e^{(\mu}_I,\hat e^{\nu)}_K] \rangle &= \gamma^{IK}[ e^{(\mu}_I , e^{\nu)}_K ] = 0  .
\end{align}
The latter equality holds identically for classical tetrads. 

Sufficient conditions to meet these requirements are 
\begin{align} 
\hat{g}^{\mu\nu} \Psi  = \eta^{\mu\nu}\,\Psi & , 
\label{2_rev}\\
\gamma^{IK}[\hat e^{(\mu}_I,\hat e^{\nu)}_K]\der_\mu\der_\nu \, \Psi = 0 & .\label{2a_rev}  
\end{align}
Equations~(\ref{36_rev}), (\ref{DD}), (\ref{2_rev}), and~(\ref{2a_rev}) then imply the d'Alembert equation
\beq \label{3_rev}
 \eta^{\mu\nu}\,\partial_\mu\partial_\nu\,\Psi = 0 ,
\eeq
for massless modes on the spacetime base  of the spin-connection bundle, the ultrahyperbolic equation 
\begin{equation}\label{5_rev}
\eta^{IK} \eta^{JL} \frac{\der}{\der \omega_\mu^{IJ}} \frac{\der}{\der \omega_\nu^{KL}} \Psi
+ \frac{1}{a_*^2} \eta^{\mu\nu} \Psi = 0,
\end{equation}
for massive modes on the fibers of the spin-connection bundle, along with the additional condition %
\beq \label{5ee}
\gamma^{IK} \left [\gamma^J  \frac{\der}{\der \omega_\mu^{IJ}}
,\gamma^L  \frac{\der}{\der \omega_\nu^{KL}} \right ] 
\,\Psi = 0  . 
\eeq
In view of~(\ref{5_rev}) and~(\ref{3_rev}),  %
condition~(\ref{5ee}) can also be written as %
\beq \label{5ga5}  %
\gamma^{IJKL} \frac{\der}{\der \omega_\mu^{IJ}} \frac{\der}{\der \omega_\nu^{KL}}
    \partial_\mu\partial_\nu \Psi =0 \,. 
\eeq
From (\ref{5_rev}) we conclude that $a_* = 8\pi G \hbar \varkappa$ represents the characteristic range scale (or the inverse ``mass'') of the modes propagating in the four $(3+3)$-dimensional subspaces formed by the 24 components of the spin connection. Notably, this scale is directly related to the cosmological constant as $\Lambda = \lambda a_*^2$, where $\lambda$ is a dimensionless coefficient determined by the operator ordering of the second term in equation~(\ref{psegrav}).

Thus, the SCF corresponding to the quantum analog of Minkowski spacetime is described by equations~(\ref{3_rev}),  (\ref{5_rev}) and~(\ref{5ga5}). 

In the non-relativistic limit $c \to \infty$, the d'Alembert equation~(\ref{3_rev}) reduces to the Poisson equation %
\begin{equation} \label{gal1}
\delta^{ij} \der_i \der_j \Psi = 0 \,.
\end{equation}
Meanwhile, the set of ultra-hyperbolic equations~(\ref{5_rev}) together with  %
condition~(\ref{5ga5}) reduces to a single modified Helmholtz equation
\begin{equation} \label{gal2}
\eta^{JL} \frac{\der}{\der \omega_0^{0J}} \frac{\der}{\der \omega_0^{0L}} \Psi
+ \frac{1}{2 (8\pi G \hbar \varkappa)^2} \Psi = 0
\end{equation}
in the static spacetime limit, where the only nonvanishing spin connection components are $\omega_0^{0j}$ with $j=1,2,3$.
Note that, in our conventions, $\eta^{ik} = -\delta^{ik}$ for spatial indices $i, j, k = 1,2,3$. In what follows, we adopt the notation $\omega_0^{0i} = \tilde{\omega}^i$ and $\tilde{\omega} = \sqrt{\delta_{ij} \tilde{\omega}^i \tilde{\omega}^j}$.   Equations~(\ref{gal1}) and~(\ref{gal2}) then describe the SCF of the Galilean spacetime. 

The normalized ground state, defined by $\langle \Psi | 0 \rangle = \Psi_0$, and solving (\ref{gal2}), 
is given by
\begin{align}
\Psi_0 (\tilde{\omega}) &= \frac{1}{\sqrt{2\sqrt{2}\pi a_*}} \frac{e^{-\tilde{\omega}/\sqrt{2}a_*}}{\tilde{\omega}} \,, \label{mo22} \\
\langle 0 | 0 \rangle &= 4\pi \int_0^\infty \! d\tilde{\omega} \, \tilde{\omega}^2 |\Psi_0(\tilde{\omega}^i)|^2 = 1. \label{norm}
\end{align}

Due to the spherical symmetry of the ground state in spin-connection space ($\omega$-space), the mean value of the components vanishes:
\begin{equation} \label{omi}
\langle \tilde{\omega}^i \rangle =
\int\! d\tilde{\omega}^1 \int\! d\tilde{\omega}^2 \int\! d\tilde{\omega}^3 \, 
\tilde{\omega}^i |\Psi_0(\tilde{\omega}^i)|^2 = 0.
\end{equation}
 The variance, however, is nonzero:
\begin{equation}
\bar{a}^2 = \langle \tilde{\omega}^i \tilde{\omega}_i \rangle
= 4\pi \int_0^\infty\! d\tilde{\omega} \, \tilde{\omega}^4 |\Psi_0|^2
= %
a_*^2. \label{avom2}
\end{equation}
Similarly, the second moments are nonvanishing:
\begin{equation}
\langle \tilde{\omega}^i \tilde{\omega}^j \rangle
= \int\! d\tilde{\omega}^1 \int\! d\tilde{\omega}^2 \int\! d\tilde{\omega}^3 \,
\tilde{\omega}^i \tilde{\omega}^j |\Psi_0(\tilde{\omega}^i)|^2
= \frac{1}{3} \delta^{ij} \bar{a}^2, \label{omij}
\end{equation}
as are all higher moments:
\begin{equation}
\langle (\tilde{\omega}^i \tilde{\omega}_i)^n \rangle
= 4\pi \int_0^\infty\! d\tilde{\omega} \, \tilde{\omega}^{2n+2} |\Psi_0|^2
= \frac{(2n)!}{2^n} \bar{a}^{2n}. \label{avom2k}
\end{equation}
For instance, the fourth moment evaluates to
\begin{equation}
\langle (\tilde{\omega}^i \tilde{\omega}_i)^2 \rangle
= 4\pi \int_0^\infty\! d\tilde{\omega} \, \tilde{\omega}^6 |\Psi_0|^2
= 6 \bar{a}^4, \label{avom4}
\end{equation}
and the sixth to
\begin{equation}
\langle (\tilde{\omega}^i \tilde{\omega}_i)^3 \rangle
= 4\pi \int_0^\infty\! d\tilde{\omega} \, \tilde{\omega}^8 |\Psi_0|^2
= 90 \bar{a}^6. \label{avom6}
\end{equation}

\section{Quantum modifications of the Newtonian potential in the Galilean SCF and the emergence of MOND}
\label{sec:sec3}
 
 In this section, 
  we summarize the results of our earlier studies  \citep{epl25,dice24,mpla25,mg17} where the Milgromian dynamics of galaxies (MOND) has been derived 
  within the pQG framework. 
 
 We assume that the motion of test particles in quantum SCF is described by the usual geodesic equation. For the movement of a nonrelativistic test particle in the field of\ a point mass source embedded in the Galilean SCF the Christoffel  connection term 
comprises the Newtonian term and a fluctuating contribution of SCF,   
  which, in the Galilean approximation, 
where $\Gamma^{i}_{00} = \omega^{i0}_0$, 
coincides with  $\omt^i$ whose statistical properties are determined by eqs. (\ref{gal1}) and (\ref{gal2}) above. Therefore, 
   in the given approximation, test particles on the background of Galilean SCF  obey the geodesic equation of motion 
 \beq  \label{mo3a} 
\ddot{x}{}^i   
=  - GM \frac{x^i}{r^3} - \tilde{\omega}{}^i \, . 
\eeq
In what follows, the standard gravitational parameter $GM$ is denoted
as $\mu$, following the tradition of celestial mechanics; $\mu(u)$,
with an explicit argument, is the traditional notation for the MOND
interpolating functions, which we also use below.

The quantum average of (\ref{mo3a}) reproduces the classical equation of motion as 
$\langle \omt^i \rangle =0.$ However, the nonvanishing higher moments of 
$\omt^i$ lead to modifications of dynamics.  In our previous papers \citep{epl25,dice24,mpla25,mg17} 
we have shown that the second, third and fourth moments of equation (\ref{mo3a}) lead to the following 
respective quantum modification of\ Newtonian dynamics (qMOND) due to the effects of nonrelativistic SCF: 
\beq \label{ddx2}
|\ddot{\bx}|^{(2)} = \left (\frac{\mu^2}{r^4} + \abar^2 \right)^{1/2} \, , 
\eeq
\beq \label{ddx3}
|\ddot{\bx}|^{(3)}=  \left (\frac{\mu^3}{r^6} +  \frac{5}{3}\abar^2 \frac{\mu}{r^2} \right)^{1/3} \, , 
\eeq

\beq \label{ddx4}
|\ddot{\bx}|^{(4)} = \left ( \frac{\mu^4}{r^8} + \frac{10}{3}  \frac{\abar^2 \mu^2}{r^4} + \bbar{}^4 \right)^{1/4} \,.  
\eeq
Here, 
$\bbar{}^4 = \langle \tilde{\omega}{}^4\rangle = 6\abar^4$ %
is the fourth moment of the spin connection. Physically, those can be understood as consequences of the respective 
 modifications of\ the Newtonian potential 
(called qMOND potentials) 
due to quantum fluctuations of the spin connection (interpreted in the sense of quantum randomness inherent to the ground state of the nonrelativistic SCF given by (\ref{mo22})). Namely,  from (\ref{ddx2})-(\ref{ddx4}) we obtain 
\begin{align}  
\label{phi2}
\Phi^{(2)}(r) &= - \frac{\mu}{r}\, {}_2F_1\left(-\frac{1}{2}, -\frac{1}{4}; \frac{3}{4}; -\frac{ \abar^2 r^4}{\mu^2}\right) 
\,, \\
\label{phi3} 
\Phi^{(3)}(r) &= - \frac{\mu}{r}\, {}_2F_1\left(-\frac{1}{3}, -\frac{1}{4}; \frac{3}{4}; -\frac{5 \abar^2 r^4}{3 \mu^2}\right) 
\, , 
 \\
\Phi^{(4)} (r) %
 &=   - \frac{\mu}{r} \;F_1\!\left(-\frac{1}{4}; -\frac{1}{4}, -\frac{1}{4}; \frac{3}{4};
 - \frac{\alpha\abar^2 r^4}{\mu^2}, - \frac{\alpha^* \abar^2 r^4}{\mu^2} \right) .   
 \label{phi4}
\end{align}  
Here, ${}_2F_1$ are  Gauss hypergeometric functions, $F_1$ are Appell functions,  and 
$\alpha = \frac13 (5 +i {\sqrt{29}})$, $\alpha^* = \frac13 (5  - i {\sqrt{29}})$ 
such that $\alpha\alpha^*=6$.  
All these potentials are Newtonian $-\mu/r$ at small distances and slowly growing at very large scales 
determined by the scale of $\abar$ of the order of $\sqrt{\Lambda}$:  
\begin{align}
 \Phi^{(2)}(r) &\rightarrow \abar r, \label{as2} \\ 
 \Phi^{(3)}(r) &\rightarrow \sqrt[3]{45 \mu\abar^2}\, r^{1/3},  \label{as3} \\
 \Phi^{(4)}(r) &\rightarrow \bar{b} r = \sqrt[4]{6} \abar r.  \label{as4}
\end{align}
From (\ref{ddx2})--(\ref{ddx4}), using the kinematic relation $|\ddot{\bx}| = \bv^2/r$, one readily derives the 
rotation velocities around the central mass: 
 \begin{align}\label{rv2}
{\bv}^{(2)}(r)& = \left (\frac{\mu^2}{r^2} + \abar^2 r^2\right)^{1/4} \, , \\
\label{rv3}
{\bv}^{(3)}(r) &=  \left (\frac{\mu^3}{r^3} +  \frac{5}{3}\abar^2 {\mu} r \right)^{1/6} \, , \\
\label{rv4}
{\bv}^{(4)}(r) &= \left ( \frac{\mu^4}{r^4} + \frac{10}{3} {\abar^2 \mu^2}+ \bbar{}^4 r^4\right)^{1/8} \, . 
\end{align}
Around their respective minima  at $r_m^{(2,3,4)}$ given by  
 \begin{align} \label{rm2}
r_m^{(2)} &= \sqrt{ \frac{\mu}{\abar}} \, , \\
 \label{rm3}
r_m^{(3)} &= \sqrt{\frac{3\mu}{\sqrt{5}\bar{a}}}
 \approx 1.16 \sqrt{ \frac{\mu}{\abar}}
\, , \\
 \label{rm4}
r_m^{(4)} &= \sqrt{ \frac{\mu}{\bar{b}}}  = \sqrt{\frac{\mu}{\sqrt[4]{6}\abar}} \approx 0.8 \sqrt{\frac{\mu}{\abar}}  \, ,
\end{align}
these rotation curves are very flat parabolas 
\beq \label{v234}
 v^{(2,3,4)}(r) \approx %
 v_m^{(2,3,4)}  +  %
 s^{(2,3,4)}    \left (r - r_m^{(2,3,4)}\right)^2 
\eeq 
with steepnesses of the cosmological order 
(due to the relation between $\abar$ and $\sqrt{\Lambda}$  following from (\ref{lam}) and (\ref{avom2})) 
\begin{align} 
 s^{(2)} &=  \sqrt[4]{\frac{\abar^5}{8 \mu^3}} \approx 0.59 \sqrt[4]{\frac{\abar^5}{\mu^3}} \,,\label{sts2}
 \\
 s^{(3)} &\approx 0.22 \sqrt[4]{\frac{\abar^5}{\mu^3}}\,,\label{sts3}
 \\
 s^{(4)}  &\approx 1.21 \sqrt[4]{\frac{\abar^5}{\mu^3}}  \,, \label{sts4}
\end{align}
and with the circular velocities at the minima given by 
 \begin{align} 
 v_m^{(2)} & =  \sqrt[4]{2\mu\abar} \approx 1.19 \sqrt[4]{\mu\abar} \, ,\label{vm2}
 \\
 v_m^{(3)} &\approx 1.17 \sqrt[4]{\mu\abar} \, ,\label{vm3}
 \\
 v_m^{(4)} &\approx 1.3  \sqrt[4]{\mu\abar} \,. \label{vm4}
 \end{align}

These flat parabolas can be approximated, in a wide range of galactocentric
distances around their respective minima $r^{(2,3,4)}_m$, by flat rotation
curves with a relative tolerance $\epsilon$ (say, $\epsilon = 0.05$):
\beq \label{vr234}
v^{(2,3,4)}(r) \approx \left(1+\epsilon\right) v^{(2,3,4)}_m
\pm \epsilon\, v^{(2,3,4)}_m \,,
\eeq
i.e.\ via the band $v^{(2,3,4)}_m \le v \le (1+2\epsilon)\,v^{(2,3,4)}_m$. Its centre lies a
tolerance $\epsilon$ above the minimum value $v^{(2,3,4)}_m$ rather than at $v^{(2,3,4)}_m$
itself: the parabola touches $v^{(2,3,4)}_m$ only at $r^{(2,3,4)}_m$ and stays above it
elsewhere, so a flat fit with the tolerance $\epsilon$ is centred above the minimum.

 For this tolerance, we obtain the left and right radii $r^{(n)}_{\rm left}$ and $r^{(n)}_{\rm right}$
that bound the band of velocities deviating from $(1+\epsilon)v^{(n)}_m$ by less than $\epsilon$.
To leading order in $\epsilon$, the width
$\Delta r^{(n)} = r^{(n)}_{\rm right} - r^{(n)}_{\rm left}$ of this band takes,
for each moment $n$, the form 
\begin{align} 
\Delta r^{(2)} %
 &\approx 4 \sqrt{\epsilon}  r^{(2)}_m \, ,\label{drm2}  %
\\
\Delta r^{(3)} %
  &  \approx 4 \sqrt{2} \left( 1 + \frac{115}{18}\,\epsilon \right)\sqrt{\epsilon}\, r^{(3)}_m \, ,\label{drm3}
\\
\Delta r^{(4)} %
 &\approx 3.66 \sqrt{\epsilon} r^{(4)}_m  %
\, .\label{drm4}
\end{align}
For $n=3$ the next-to-leading term is retained because it is unusually large:
the relative correction $115/18\,\epsilon$ exceeds those of the other moments
($3/2\,\epsilon$ for $n=2$ and $\simeq 1.8\,\epsilon$ for $n=4$).

Hence, in the point-mass approximation, a galaxy of baryonic mass
$\mathfrak{M}_{\mathrm{bar}} \approx 5 \times 10^{10}\,M_\odot$, and with the
characteristic acceleration scale
$\bar{a} = \sqrt{\Lambda/\lambda} \sim 10^{-10}\,\mathrm{m}/\mathrm{s}^2$
(estimated from its relations to the Milgromian acceleration scale
$a_0$, as discussed below),
has the circular velocity (up to prefactors of order one, dependent on the moment order,
cf.\ \eqref{rm2}--\eqref{rm4} and \eqref{vm2}--\eqref{vm4})
$v_m \approx (G\mathfrak{M}_{\mathrm{bar}}\bar{a})^{1/4} \approx 160\,\mathrm{km}/\mathrm{s}$
at $r_m \approx \sqrt{G\mathfrak{M}_{\mathrm{bar}}/\bar{a}}
\approx 26\,\mathrm{kly}$.
With the range of values of $\bar{a}$ allowed by its relations to
$a_0$ for moments of different orders $n$ (see below), the minima of the
three rotation curves in \eqref{rv2}--\eqref{rv4} fall at
$r_m^{(n)} \approx 20$--$30\,\mathrm{kly}$, with
$v_m^{(n)} \approx 180$--$200\,\mathrm{km}/\mathrm{s}$. 
The radial range over which the rotation curves are flat to within the
tolerance $\epsilon = 0.05$ is then comparable to $r_m^{(n)}$ itself,
$(0.8$--$1.7)\,r_m^{(n)}$, i.e. roughly $20\,\mathrm{kly}$ for $n=2,4$ and
$50\,\mathrm{kly}$ for $n=3$.
This is broadly compatible with the non-Keplerian rotation curves
typical of galaxies of this baryonic mass. The $20$--$50\,\mathrm{kly}$
flatness range predicted by the qMOND analysis is, however, rather
narrow, and the continued rise of the circular velocity at larger
galactocentric distances implied by the qMOND asymptotes is hardly seen
in the data. This mismatch between the qMOND asymptotes and the observed
rotation curves is explained in the next subsection, where the
mechanism of the emergence of the deep-MOND regime from qMOND is clarified. 

\subsection{The emergence of MOND and mMOND from qMOND}

 The quantum randomness of the non-relativistic spin connection leads to a mean-field acceleration 
arising from the non-vanishing standard deviation $\abar=\sqrt{\langle \tilde{\omega}{}^2\rangle}$. This results in the transition from the Newtonian behavior of the qMOND potentials (\ref{phi2})-(\ref{phi4}) at short distances to slowly rising potentials at very large distances. The radial gradients of these large-distance asymptotes of the potentials lead to a force which is entirely due to the quantum fluctuations of the spin connection. This implies that every physical reference frame immersed in SCF is non-inertial. 
 In a non-inertial reference frame 
 moving with the mean-field acceleration arising from quantum spin-connection fluctuations, 
 Newton's second law acquires an additional fictitious force term:
 \beq \label{nin}
 |\ddot{\bx}| = \frac{GM}{r^2} + \frac{\der \Phi_\mathrm{as}(r)}{\der r} \,, 
 \eeq
where the fictitious force is determined from the asymptotic behavior of the qMOND potentials far away from the gravitating center,  $\Phi^{(n)}_\mathrm{as}(r)$ given by the right-hand sides of (\ref{as2}) - (\ref{as4}) 
for $n=2,3,4$. By defining a new acceleration 
\beq \label{gnew}
g = |\ddot{\bx}| - \frac{\der \Phi_\mathrm{as}(r)}{\der r} , 
\eeq 
substituting it into the qMOND equations of motion, eqs. (\ref{ddx2}), (\ref{ddx3}) and (\ref{ddx4}), 
and interchanging the roles of force $GM/r^2$ and acceleration $g$ %
we obtain 
three variants of modified dynamics written in the form of MOND: 
\beq
\frac{GM}{r^2} = \mu^{(n)}\left( \frac{g}{a^{(n)}_0}\right) g \,, \label{mond}
\eeq
where 
\begin{align}
a^{(2)}_0 &= 2\abar \,, \label{a02}
\\ 
a^{(3)}_0 &= \sqrt{3} \left( \frac{5\abar^2 GM}{3}\right )^{1/3} r^{-2/3} \,, \label{a03}
\\ 
a^{(4)}_0 &= \frac{6^{7/4}}{5} \abar \approx 4.6 \abar  \, \label{a04}
\end{align} 
are characteristic (Milgromian) scales of acceleration, with a mild $r$- and $M$-dependence in the case of $a^{(3)}_0$, 
and 
\begin{align}
\mu^{(2)}(u) & = \frac{1}{2u} \left( \sqrt{4u^2+1}-1\right) \,,\label{ifmu2}
\\ \mu^{(3)}(u) & = \left( 1+ \frac{1}{ (\sqrt{3} u)^3}\right )^{1/3} - \frac{1}{ \sqrt{3} u}  \,, \label{ifmu3}
\\ %
   \mu^{(4)}(u) &= \frac{1}{\alpha\, u}\!\left(\sqrt[4]{\alpha^4 u^4 + 4\alpha\, u^2 + 1} - 1\right), 
   \quad \alpha = \frac{6\sqrt{6}}{5} 
\,. \label{ifmu4}
\end{align} 
are the respective interpolating functions (IFs), which arise here on theoretical grounds rather than from galactic phenomenology as in the original MOND. The dimensionless variable $u = g/a^{(n)}_0$ in these expressions of IFs is defined with $a^{(n)}_0$ of the corresponding order $n$ as in eqs. (\ref{a02}) - (\ref{a04}). 

The IFs $\mu^{(2)}(u)$ and $\mu^{(4)}(u)$ describe the transition between the Newtonian dynamics at large accelerations 
$g \gg a_0$, when $\mu^{(2,4)}(u) \rightarrow 1$, and the deep-MOND regime 
\beq
\frac{g^2}{a_0}=\frac{GM}{r^2}    \label{deepmond}
\eeq
at low accelerations $g \ll a_0$,  %
when $\mu^{(2,4)}(u) \rightarrow u$. In contrast, because of the $r$-dependence of the asymptotic acceleration $\der_r \Phi^{(3)}_\mathrm{as}(r)$ and the corresponding $a^{(3)}_0(r)$ in (\ref{a03}), $\mu^{(3)}(u)$ transitions from the Newtonian limit at large accelerations, where $\mu^{(3)}(u) \rightarrow 1$ at large $u$, to what we call the deep-mMOND (modified MOND) regime 
  \beq
  \frac{g(r)^3}{a_0(r)^2} = \frac{GM}{r^2} \label{deepmm}
  \eeq
reached at small accelerations, $u\rightarrow 0$, where $\mu^{(3)}(u) \rightarrow u^2$ rather than $u$ as in MOND. 
 
 We find that transforming from qMOND in an inertial frame to MOND and mMOND in the effective non-inertial reference frame 
 (associated with a free fall in the mean-field of quantum fluctuations of local 3-accelerations, i.e., the non-relativistic spin connection) yields the following behavior of galaxy rotation curves. In the deep-MOND regime (\ref{deepmond}), the rotation velocity around a gravitating center approaches a constant value $v_\infty = (GMa_0)^{1/4}$ at distances $r\gg \sqrt{GM/a_0}$, 
 whereas in the deep-mMOND regime (\ref{deepmm}) it falls off slowly as a power law given by 
\beq \label{vr3}
v(r) =  %
\left(\frac{75G^5M^5\abar^4}{r}\right)^{1/18} \approx 1.271 \left(\frac{\mu^5\abar^4}{r}\right)^{1/18}  
\eeq  
at distances $r\gg \sqrt{{GM}/{\sqrt{5\sqrt{3}} \abar}} \approx 0.58 \sqrt{GM/\abar}$. The asymptote of the deep-MOND regime is known to reproduce  the empirical baryonic Tully-Fisher relation (BTFR) \citep{mcgaugh00} with the power-law index $1/4$ consistent with the observed range $[0.25,0.33]$ \citep{mond6}.  In turn, the asymptote of our deep-mMOND regime, with the power-law index $5/18 \approx 0.28$, also falls within the observed range. 
Moreover, for $v(r)\propto r^{-1/18}$ the variation in $v(r)$  over an order of magnitude in $r$ is only $(\ln 10)/18 \approx 13 \%$. Consequently, the deviation from the constant-velocity behavior is almost indistinguishable 
from the intrinsic scatter of BTFR, $0.05-0.1\,\mathrm{dex}$\, \citep{mcgaugh11,lelli16}, in typical galaxy samples, and the effective scaling remains consistent with the empirical BTFR  within observational uncertainties.  Nevertheless, dedicated data filtering or analysis of fine structures in the BTFR --- such as local deviations reported in high-resolution studies \citep{mond4,salucci19,mcgaugh11,lelli16,lelli19,mond6,ponom18} 
--- could, in principle, distinguish the MOND and mMOND regimes in different populations of galaxies. 

The second, third, and fourth moments of eq.~(\ref{mo3a}), which we
reviewed above following our previous paper \citep{mpla25}, do not
 fully describe the dynamics and possible regimes of
a gravitational system immersed in the SCF. Moreover, the IFs
$\mu^{(2)}$, $\mu^{(3)}$, $\mu^{(4)}$ derived from this consideration
are close to the well-known simple IF in MOND,
$\mu_{\mathrm{simple}}= u/(1+u)$, which works well on galactic scales
but is known to transition too slowly above the Milgromian $a_0$\, $(u=1)$ to be
fully compatible with the Solar System data
\citep{mond4,solar0,solar1,solar2,solar3,solar4,solar5,desmond24,desmond26}. The simple IF
is also the standard  choice for the MOND prediction in the ongoing
wide-binary tests of gravity \citep{banik18,banik24}, which remain
actively debated \citep[see, e.g.,][for the latest discussions]{hern26,cookson26,chae26}. 

Since our derived IFs of orders 2, 3, and 4 slightly improve on the
simple IF in the speed of the transition to the Newtonian regime, one
may ask whether the higher moments of the geodesic equation yield IFs
with an even faster transition and, consequently, a better
compatibility with the Solar System and wide-binary tests. This
question is addressed below by studying the effects of the fifth and
sixth moments of the geodesic equation in the quantum SCF,
eq.~(\ref{mo3a}).

\section{The fifth-order qMOND and mMOND} 
\label{sec:phi5}

Let us consider a modification of Newtonian dynamics arising from the quantum average of the fifth degree of Eq.~(\ref{mo3a}) by following the procedure developed earlier in \citep{mpla25}. We first note that all pure odd moments of the spherically symmetric distribution defined by the wave function of the Galilean SCF, Eq.~(\ref{mo22}), vanish: 
\beq
\big\langle \tilde{\omega}^i \big\rangle
= \big\langle \tilde{\omega}^i \tilde{\omega}^j \tilde{\omega}^k \big\rangle
= \big\langle \tilde{\omega}^i \tilde{\omega}^j \tilde{\omega}^j \tilde{\omega}^k \tilde{\omega}^l \big\rangle
= 0 \,.  
\eeq
Using the expressions for the moments in (\ref{avom2}), (\ref{omij}), (\ref{avom4}), and the 
fourth-rank isotropic moment tensor 
\beq
\big\langle \tilde{\omega}^i \tilde{\omega}^j \tilde{\omega}^k \tilde{\omega}^l \big\rangle
= \frac{2}{5}\,\abar^4
\left( \delta^{ij}\delta^{kl} + \delta^{ik}\delta^{jl} + \delta^{il}\delta^{jk} \right) \,,
\eeq
whose contraction yields 
\beq
\left\langle \tilde{\omega}{}^i \tilde{\omega}{}^j \tilde{\omega}{}^j \tilde{\omega}{}^k \right \rangle = 2 \abar^4 \delta^{ik}  \, , \label{om5}
\eeq
  we obtain from Eq. (\ref{mo3a}):
\begin{align}  \label{mom5}
(\ddot{\bx})^2 (\ddot{\bx})^2 \ddot{x}{}^k &=\left\langle
\left(\frac{\mu^2 x^i x^i}{r^6} +2\mu \frac{x^i \omt^i}{r^3} +\omt^i \omt^i\right) 
\left(\frac{\mu^2 x^j x^j}{r^6} +2\mu \frac{x^j \omt^j}{r^3} +\omt^j \omt^j\right) 
 \right. \nn \\
 &\times   \bigg( -  \frac{\mu x^k}{r^3} - \omt^k\bigg) \bigg\rangle %
 =  - \frac{\mu x^k}{r^3} \left (\frac{\mu^4}{r^8} + \frac{14}{3}\frac{\mu^2 \abar^2}{r^4} + 14 \abar^4 \right) \ . 
\end{align} 
Then Eq. (\ref{mom5}) yields the absolute value of the acceleration: 
\begin{equation} \label{ddx5}
|\ddot{\bx}|^{(5)} = \left(\frac{\mu^5}{r^{10}} + \frac{14}{3}\frac{\mu^3 \abar^2}{r^6} + \frac{14 \mu \abar^4}{r^2} \right)^{1/5}.
\end{equation}
Due to spherical symmetry, the right-hand side can be interpreted as the negative gradient of the potential:
\begin{equation} \label{phi5int} 
\Phi^{(5)} (r) = \int \left(\frac{\mu^5}{r^{10}} + \frac{14}{3}\frac{\mu^3 \abar^2}{r^6} + \frac{14 \mu \abar^4}{r^2} \right)^{1/5} dr.
\end{equation} 
This potential can be expressed (up to a constant) in terms of the Appell function $F_1$ (see Appendix~A):
\begin{equation}\begin{aligned} \label{phi5a}
\Phi^{(5)} (r) &= -\frac{\mu}{r} F_1\left(-\frac{1}{4};-\frac{1}{5}, -\frac{1}{5};\frac{3}{4};-
\frac{s_+ \bar{a}^2r^4}{\mu^2}, -\frac{s_- \bar{a}^2r^4}{\mu^2}
\right) \,, %
\end{aligned}\end{equation}
where 
\beq
s_{\pm}= \frac{-7 \pm   i\sqrt{77}}{3}  \,.
\eeq
An equivalent expression for the fifth-order qMOND potential (see Appendix~A) is given by
\beq \label{phi5b}
\Phi^{(5)} (r) = 
\frac{5}{3}  \sqrt[5]{14\mu\abar^4} \,          %
r^{3/5}\,
F_1\Biggl(
-\frac{3}{20};-\frac15,-\frac15;\frac{17}{20};
 \frac{s_+\mu^2}{14\ \bar{a}^2\,r^4}    ,\frac{s_-  \mu^2}{14\ \bar{a}^2\,r^4}
\Biggr)
+C.     
\eeq
The expressions in (\ref{phi5a}) and  (\ref{phi5b}) correspond to converging bivariate hypergeometric series defining the Appell functions at small and large $r$, respectively. 

The potential $\Phi^{(5)} (r)$  approaches the Newtonian potential $-\mu/r$ for small $r$, and it grows asymptotically as $\frac53\sqrt[5]{14 \mu \bar{a}^4} \, r^{3/5} \approx 2.825 \sqrt[5]{\mu \bar{a}^4} \, r^{3/5} $ at very large $r$.

As the Appell function $F_1$ is the bivariate particular case of the multivariate Lauricella functions $F_D^{(n)}$ 
\citep{functions,erdelyi,appel13}, 
\begin{equation} \label{lauri2}
F_1(a; b_1, b_2; c; x, y) = F_D^{(2)}(a; b_1, b_2; c; x, y) , 
\end{equation} 
we can represent the results in (\ref{phi5a}) and (\ref{phi5b}) in terms of the bivariate Lauricella function. 
The appearance of the Lauricella function suggests that higher-order moments lead to qMOND potentials expressed in terms of multivariate Lauricella functions --- as confirmed in the next section, where the sixth-order qMOND potential indeed involves the trivariate Lauricella function $F_D^{(3)}$. 

\begin{figure}[t]
\centering
        \includegraphics[width=0.98\linewidth]{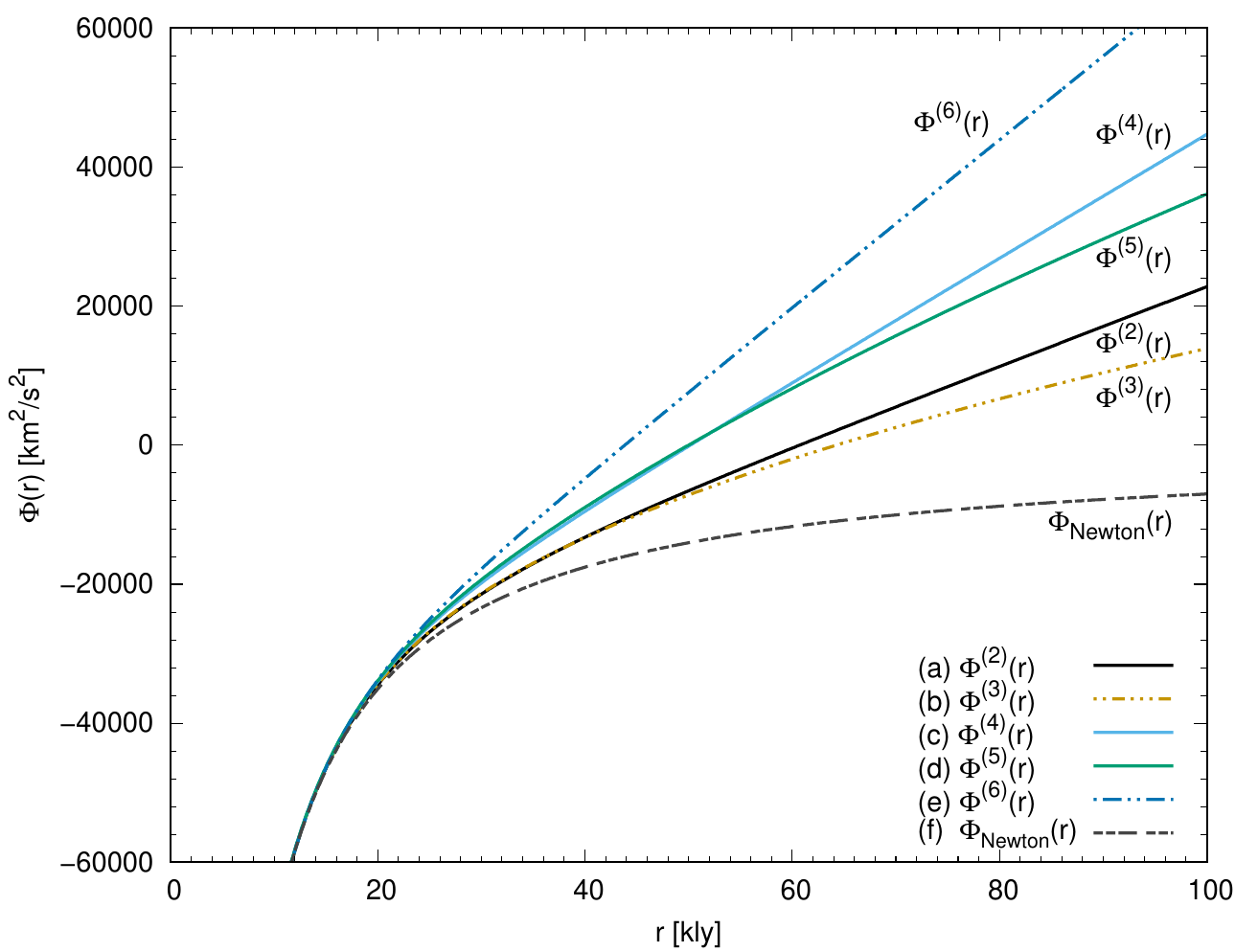}
        \caption{%
        qMOND potentials for $M = 5\times10^{10}\,M_\odot$,
$\abar = a_0/2 = 6\times10^{-11}\,\mathrm{m/s^2}$;
see eqs.~(\ref{phi2}), (\ref{phi3}), (\ref{phi4}), (\ref{phi5a}), (\ref{phi6a}).}
        \label{fig:phi23456}
\end{figure}

Figure~\ref{fig:phi23456} compares $\Phi^{(5)} (r)$ with $\Phi^{(2)} (r)$, $\Phi^{(3)} (r)$, $\Phi^{(4)} (r)$, 
and $\Phi^{(6)}(r)$, which is derived in Section \ref{sec:phi6}. The distances in $\mathrm{kly}$ and the strengths of the potentials in $(\mathrm{km/s})^2$ are calculated for the central point mass
$\mu = GM$ with $M = 5\times10^{10}\,M_\odot$ and for $\abar$ identified
with $a_0/2 = 6\times10^{-11}\,\mathrm{m/s^2}$. This identification is an
order-of-magnitude estimate: the coefficient may vary from $1/2$ for the
second-order MOND to below $1/6$ for the sixth-order MOND to be discussed
below (cf.~(\ref{a06})).  

\subsection{The rotation curve in the $\Phi^{(5)}$ potential} 

For the circular velocity, from $v = \sqrt{ar}$ we obtain 
\beq  \label{v5}  
|\mathbf{v}|{}^{(5)} = %
\left(\frac{\mu ^5}{r^5} + \frac{14 \mu ^3 \bar{a}^2}{3 r}+  14 \mu  r^3 \bar{a}^4 \right)^{1/10} \, . 
\eeq
At small $r$, it reproduces the Keplerian decline $\propto 1/\sqrt{r}$, and at large $r$ it grows asymptotically as $\propto {r}^{3/10}$. 
This circular velocity has the minimum at 
\beq \label{rm5}
r_m^{(5)} =  \sqrt[4]{\frac{1}{126} \left(\sqrt{1939}+7\right)} \sqrt{\frac{\mu }{\bar{a}}}  \approx 0.80 \sqrt{\frac{\mu }{\bar{a}}} %
\, , 
\eeq
where 
\beq \label{vm5}
v_m^{(5)} = |\mathbf{v}|{}^{(5)}(r_m)  = 
\frac{2^{13/40} \sqrt[10]{\sqrt{1939}+61} }{3^{3/20} \sqrt[8]{\sqrt{\frac{277}{7}}+1}} \sqrt[4]{\mu \bar{a}} 
\approx 1.32 \sqrt[4]{\mu \bar{a}}
 \, . 
\eeq

In the vicinity of $r_m$, the circular velocity is a flat parabola 
\begin{equation}\label{v5flat}
|\mathbf{v}|{}^{(5)} \approx %
v_m^{(5)}                             + 0.95 \sqrt[4]{\frac{\abar^5}{\mu^3}}(r-r_m^{(5)})^2  . 
\end{equation}

The $\propto r^{3/10}$ slow asymptotic growth of the circular velocity in (\ref{v5}) widens the region of the approximately flat rotation curve obtained from the $\Phi^{(5)}(r)$ potential.  

\begin{figure}[t]   
\centering
        \includegraphics[width=0.98\linewidth]{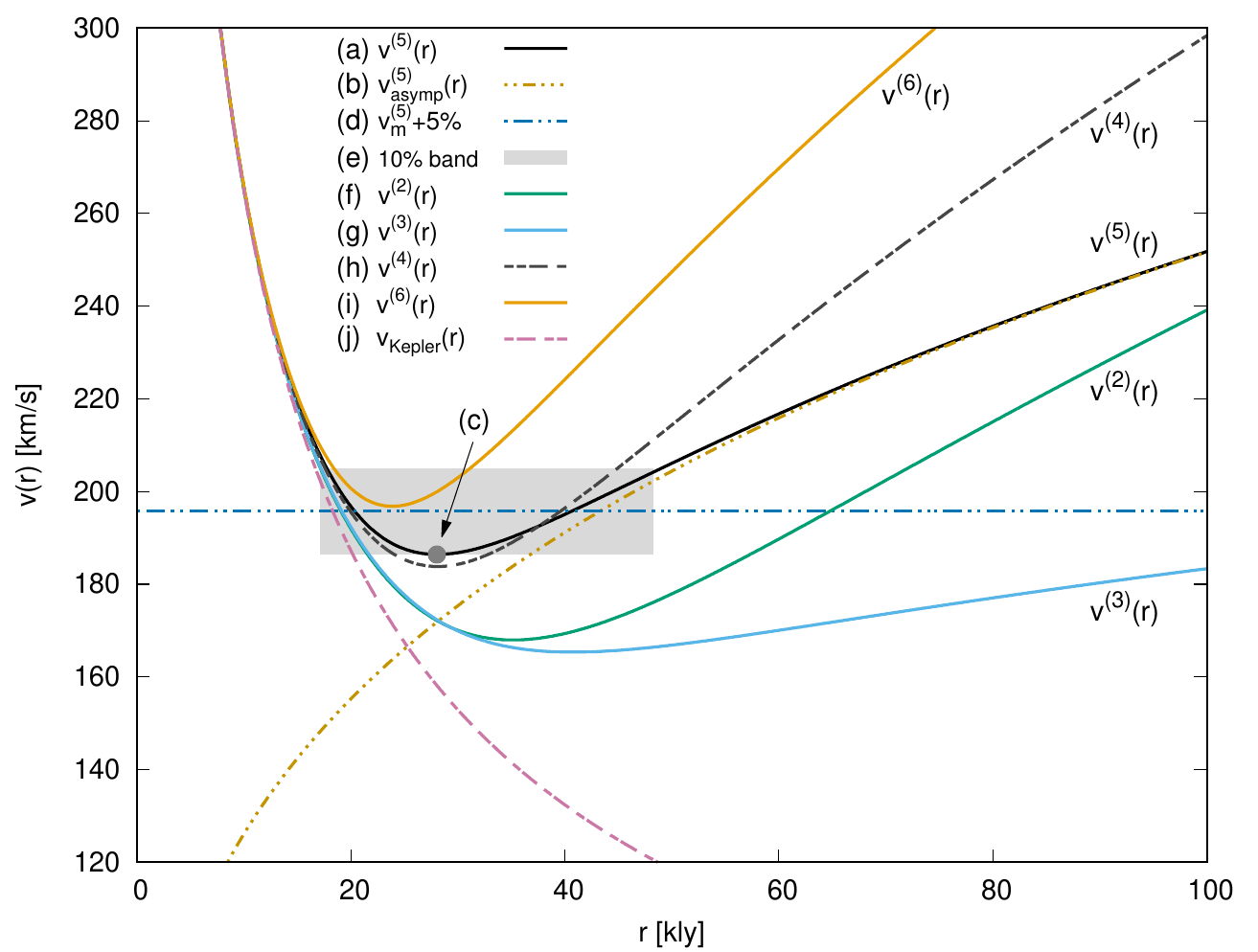}
        \caption{qMOND rotation curves 
        for a point-mass galaxy with $M=5\times10^{10}\,M_{\odot}$ and $\bar{a}=a_0/2$: %
            (a) %
            $v^{(5)}(r)$;
            (b) The asymptote of $v^{(5)}$: $v^{(5)}_{\mathrm{asympt}}(r)=\sqrt[10]{{14}\mu r^3 \bar{a}^4}$;
            (c) The minimum of $v^{(5)}$: $v^{(5)}_{m} \approx 1.32 \left(\mu \bar{a} \right)^{1/4}$ at $r^{(5)}_{m} \approx 0.80 \sqrt{{\mu }/{\bar{a}}}$;
            (d) The level at 105\% of $v^{(5)}_m$;  %
            (e) The $\pm 5\%$ flatness band of $v^{(5)}(r)$ centered on this level; %
            (f) %
                $v^{(2)}(r)$  from (\ref{rv2});
            (g) %
                 $v^{(3)}(r)$  from (\ref{rv3});
            (h) %
                $v^{(4)}(r)$  from (\ref{rv4});
            (i) %
                $v^{(6)}(r)$ from (\ref{vorb6});
            (j) The Keplerian rotation curve: $v_{\mathrm{Kepler}}(r)=\sqrt{{\mu}/{r}}$.
            }
        \label{fig:vorb5}
\end{figure}

Figure~\ref{fig:vorb5} shows the rotation curve $v^{(5)}(r)$ together with
$v^{(2)}(r)$, $v^{(3)}(r)$, $v^{(4)}(r)$, the Keplerian curve, and
$v^{(6)}(r)$, derived in Section~\ref{sec:phi6}. 
The plateau of $v^{(5)}(r)$ --- the region where the curve lies between
$v^{(5)}_m$ and $1.10\,v^{(5)}_m$ --- is wider than those of
$v^{(4)}(r)$ and $v^{(6)}(r)$, yet narrower than those of $v^{(2)}(r)$
and $v^{(3)}(r)$; the plateau widths are $0.89$, $0.96$, $2.04$, $0.72$
and $0.59$ in units of $\sqrt{\mu/\abar} \approx 35 \mathrm{kly}$ for $n=2,\dots,6$, respectively.

\subsection{%
Modified MOND (mMOND) from  $\Phi^{(5)}(r)$}  
\label{sec:mphi5}

The asymptotic behavior of $\Phi^{(5)}$ at large $r$ is 
  $\propto r^{3/5}$. %
Therefore, similar to the case of $\Phi^{(3)}$, 
 the analogue of the mean-field acceleration is $r$-dependent.  
It is also evident from (\ref{ddx5}), where the asymptotic acceleration due to the fluctuations 
(quantum randomness) of the spin connection in SCF 
equals (replace $\mu$ with $GM$ to avoid possible confusion with the interpolating function appearing below)
\begin{equation}
\label{bbarb}
\bar{\bar{b}}(r)=\sqrt[5]{\frac{14 GM  \bar{a}^4}{r^2}} \,.
\end{equation} 
Following our previous scheme of derivation of MOND and its interpolation functions from qMOND, let us  
transform the dynamics to the non-inertial reference frame of asymptotic accelerations $\bbbar(r)$ 
by adding a fictitious force to the Newtonian force: %
\beq \label{ddotx5}
|\ddot{x}| - \bbbar(r) = \frac{GM}{r^2} \, .
\eeq
By substituting this redefinition of force and acceleration into the fifth-order qMOND law in (\ref{ddx5}) 
and introducing the new Newtonian acceleration in accordance with (\ref{ddotx5}): 
\beq \label{g5}
g(r) = |\ddot{x}| - \bbbar(r) \, , 
\eeq 
we obtain 
\beq \label{mmond5}
\frac{GM}{r^2} = \sqrt[5]{ g(r)^5 + \frac{\sqrt{14}\, g(r)^{5/2}\, \bbbar(r){}^{5/2}}{3} + \bbbar(r){}^{5}} - \bbbar(r)  \, . 
\eeq
 This modified dynamics can be cast in a MOND-like form 
\beq\label{mmonds}
\frac{GM}{r^2} = \bar{\bar{\mu}} \left(\frac{g(r)}{a_0(r)}\right) g(r) \, , 
\eeq
with an $r-$dependent IF  $\mubbar (u)$, $u= u(r) = {g(r)}/{a_0(r)}$,  
 and a properly defined $r-$dependent acceleration scale $a_0(r)$:  
 \begin{subequations}
 \begin{align}
\label{ifmmond5}
\bar{\bar{\mu}}(u) = \mu^{(5)} (u)
&= \frac{\sqrt[3]{14}}{15^{2/3} u} \left(
\sqrt[5]{
  \frac{15^{10/3}}{14^{5/3}} u^5
+ \frac{\left(5\times 15^{2/3}\right)}{\sqrt[3]{14}} u^{5/2}
+ 1
}-1\right)\\
&{ \approx  \frac{0.40}{u} \left(\sqrt[5]{102.35\, u^5 +  12.61\, u^{5/2} + 1}-1\right) } , 
 \end{align}
 \end{subequations}
\beq \label{a0r}
a_0(r) = \sqrt[3]{\frac{15^2}{14}}\;\bar{\bar{b}}(r)
       = %
       \sqrt[3]{\frac{15^2}{14}}
       \sqrt[5]{\frac{14\,GM\,\abar^4}{r^2}}
       \approx 4.28\,%
       \sqrt[5]{\frac{GM \abar^4}{r^2}} \,.
\eeq 
The asymptotes of $\mu^{(5)}(u)$ are as follows:   
 \begin{align} \label{mu5as}
\mu^{(5)}(u) &= 1 - \frac{14^{1/3}}{15^{2/3}}\,\frac{1}{u} + O(u^{-5/2}) \,, 
& u &\to \infty \,,
\\
\mu^{(5)}(u) &= u^{3/2} + \frac{17\cdot 15^{2/3}}{14^{4/3}}\,u^{4} + O(u^{13/2}) \,,   
& u &\to 0 \,.
\end{align}
 The function  $\mu^{(5)} (u)$ interpolates between the Newtonian dynamics at large $u$ and 
 the new (``fifth-order'') deep-mMOND  regime (according to the terminology introduced in our previous paper \citep{mpla25}) given by 
\beq \label{dmmond5}
\frac{g(r)^{3/2}}{a_0(r)^{3/2}}\, g(r) = \frac{GM}{r^2} 
\eeq
at small $g(r)\ll a_0(r)$. 

The asymptotic rotation curve following from fifth-order mMOND is obtained
by substituting the kinematic relation $g=v^2/r$ and the $r$-dependent
$a_0(r)$ from Eqs.~(\ref{bbarb}) and (\ref{a0r}) into the mMOND law
(\ref{dmmond5}):
\beq \label{v55}
v^5 = GM\, a_0^{3/2}(r)\sqrt{r} 
    = \frac{15}{14^{1/5}}\,\frac{(GM)^{13/10}\abar^{6/5}}{r^{1/10}}
    \approx 8.85\,\frac{(GM)^{13/10}\abar^{6/5}}{r^{1/10}} \,.
\eeq
Hence, at distances $r>r^{(5)}_{\rm mmond}$, where $a_0(r)>GM/r^2$, the
orbital velocity decays extremely slowly:
\beq \label{vr50}
v(r) \approx %
1.55\, \left(\frac{(GM)^{13}\abar^{12}}{r}\right)^{1/50} 
\eeq
with 
\beq  \label{rmmond5}
r^{(5)}_\mathrm{mmond} = \frac{14^{1/12}}{15^{5/12}}\sqrt{\frac{GM}{\abar}}
\approx 0.40\,\sqrt{\frac{GM}{\abar}} \,.
\eeq
This transition radius is about $30\%$ smaller than the critical distance
$r^{(3)}_{\rm mmond}\approx 0.58\sqrt{GM/\abar}$ obtained from the potential
$\Phi^{(3)}$ \citep{mpla25}, and coincides with the standard Milgromian
distance $r_M=\sqrt{GM/a_0}$ if $a_0$ is identified with
$a_0^{(5)}\approx 6.15\,\abar$; see eq.~(\ref{a0355}) below.

The power law $v \propto (GM)^{13/50}$ in (\ref{vr50}) is the fifth-order
mMOND version of the baryonic Tully--Fisher relation. While the deep-MOND
regime reproduces the observed BTFR with the index $1/4$, and the third-order
deep-mMOND regime yields the index $5/18 \approx 0.278$ (cf.\ Section~3.1),
the fifth-order deep-mMOND regime gives the index $13/50 \approx 0.26$, which
also falls within the range $[0.25,0.33]$ consistent with observations \citep{lelli16,ponom18} 
 Moreover, the residual radial dependence $v \propto r^{-1/50}$ in (\ref{vr50}) is even weaker
than in the third-order case: the variation of $v(r)$ amounts to
$(\ln 10)/50 \approx 4.6\%$ per decade of $r$. 
For typical values
$M \sim 10^{11}\,M_\odot$ and $\abar \sim 10^{-10}\,\mathrm{m/s^2}$ this
yields $v \approx 300\,\mathrm{km/s}$ at $r \sim 10\,\mathrm{kpc}$, in
agreement with observed galactic rotation velocities. The deviation from the constant-velocity behavior is indistinguishable from the statistical scatter in typical galaxy samples, and the effective scaling
remains consistent with the empirical BTFR within observational uncertainties.
Thus, only a dedicated analysis of BTFR fine structures may allow discrimination among the MOND, third-order, and fifth-order mMOND regimes.

For a comparison of ${\mu^{(5)}(u)}$ with other IFs of  mMOND and MOND, see Figs. 
\ref{fig:if6as}, \ref{fig:if6aa}, \ref{fig:if6a} 
and the discussion in Sec.~\ref{sec:mus}.

\FloatBarrier 

\section{qMOND and MOND from the 6th moment of the spin connection distribution} 
\label{sec:phi6}

Let us consider the quantum average of the sixth power of (\ref{mo3a}) 
understood as $\ddot{x}{}^i \ddot{x}{}^j \ddot{x}{}^k \ddot{x}{}^i \ddot{x}{}^j \ddot{x}{}^k$. 
Taking into account that $\langle \tilde{\omega}{}^i\rangle = 0$, we obtain 
\beq \label{ddotx6}
|\ddot{\bx}|^6 = \left \langle  
\frac{\mu^6}{r^{12}} + 12\frac{\mu^4}{r^{10}}x^ix^j\tilde{\omega}{}_i \tilde{\omega}{}_j + 3\frac{\mu^4 \abar^2}{r^8}
+ 12\frac{\mu^2}{r^6} x^ix^j\tilde{\omega}{}_i \tilde{\omega}{}_j \tilde{\omega}^2 + 3\frac{\mu^2 \tilde{\omega}^4}{r^4} + \tilde{\omega}^6 
\right \rangle  \, .
\eeq
For the mixed moments, $\langle  x^ix^j\tilde{\omega}{}_i \tilde{\omega}{}_j \rangle$ and 
$\langle  x^ix^j\tilde{\omega}{}_i \tilde{\omega}{}_j \tilde{\omega}^2 \rangle$,
we have
\begin{align} \label{mixed4}
\left \langle
x^ix^j\tilde{\omega}{}_i \tilde{\omega}{}_j  \right \rangle = \frac13 r^2 \abar^2  \,,
\end{align}
\begin{align} \label{mixed4b}
\left \langle
x^ix^j\tilde{\omega}{}_i \tilde{\omega}{}_j \tilde{\omega}^2 \right \rangle = 2 r^2 \abar^4  . 
\end{align}
Therefore, the averaged acceleration is
\beq \label{ddot6}
|\ddot{\bx}|^{(6)} = \left ( \frac{\mu^6}{r^{12}} + 7 \frac{\abar^2 \mu^4}{r^8} + 42 \frac{\abar^4 \mu^2}{r^4} + \cbar{}^6 \right)^{1/6} \,,   
\eeq
where 
$\cbar{}^6 = \langle \tilde{\omega}{}^6\rangle = 90\abar^6$ %
denotes the sixth moment of the spin connection (cf. (\ref{avom6})). 

By integrating (\ref{ddot6}), one obtains the quantum-corrected Newtonian potential, 
which then allows us to write the modified dynamics law (\ref{ddot6}) in the form
$\ddot{\mathbf{x}} = -\nabla \Phi^{(6)}$  
with  the potential given by 
\beq
 \label{phi6int}   
\Phi^{(6)} (r) = 
\int \left ( \frac{\mu^6}{r^{12}} + 7 \frac{\abar^2 \mu^4}{r^8} + 42 \frac{\abar^4 \mu^2}{r^4} + \cbar{}^6 \right)^{1/6} dr \, .
\eeq
This potential takes the form of a trivariate Lauricella function \citep{functions}  (see Appendix~B)
\beq   \label{phi6a}   
\Phi^{(6)} (r)
=
-\frac{\mu}{r}\,
F_D^{(3)}\Biggl(
-\frac14;-\frac16,-\frac16,-\frac16;\frac34;
s_1 t,\,s_2 t,\,s_3 t
\Biggr)
+C,
\eeq
where
\beq
t= \frac{\abar^2 r^4}{\mu^2}
\eeq
and  \(s_1,s_2,s_3\) are the three roots of the cubic equation
\beq
s^3+7s^2+42s+k^6=0, \qquad k = \frac{\cbar}{\abar} = \sqrt[6]{90}.
\eeq

Alternatively, one can write this potential in the form which corresponds to the converging Lauricella series for $r > \sqrt{\mu/\cbar}$ 
(outer regions of galaxies) 
\beq \label{phi6b}   
\Phi^{(6)} (r) = 
\cbar\,r\,
F_D^{(3)}\Biggl(
-\frac14;-\frac16,-\frac16,-\frac16;\frac34;
s'_1 t',s'_2 t',s'_3 t'
\Biggr)
+C',
\eeq 
where
\[
t'=\frac{\mu^2}{\cbar^2\,r^4}
\]
and \(s'_1,s'_2,s'_3\) are the roots of the cubic equation 
\beq 
 s^3+42k^4 s^2+7k^2 s+1=0  \,.
\eeq %

Similar to ${\Phi^{(2)}}$ and ${\Phi^{(4)}}$, the potential ${\Phi^{(6)}}$ is Newtonian, $\propto\, -\mu/r$, at small $r$ and  has a linear asymptote, $\propto\, \bar{c}r$, at large distances $r$, with the far-field slope of $\Phi^{(6)}$ higher than that of $\Phi^{(4)}$, specifically: $\bar{c} = \sqrt[6]{90} \bar{a} \approx 2.11 \bar{a}$; see Figure~\ref{fig:phi23456} for comparison of ${\Phi^{(6)}}$ with other qMOND potentials of lower order.

\subsection{The rotation curve in the $\Phi^{(6)}$ potential}

For the circular velocity in the field of the qMOND potential $\Phi^{(6)}$, we obtain 
\beq  \label{vorb6} 
|\mathbf{v}|^{(6)}(r) = \left ( \frac{\mu^6}{r^{6}} + 7 \frac{\abar^2 \mu^4}{r^2} + 42 {\abar^4 \mu^2}{r^2} + \cbar{}^6 r^6 \right)^{1/12} . 
\eeq  
The minimum of this function is located at 
\beq \label{rm6} 
r_m^{(6)} \approx 0.987 \sqrt{\frac{\mu}{\cbar}} \approx 0.679 \sqrt{\frac{\mu}{\abar}} 
\, 
\eeq
and the circular velocity at this minimum is 
\beq\label{vmin6} 
 v_m^{(6)} \approx 1.155 \sqrt[4]{\mu \cbar} \approx 1.393 \sqrt[4]{\mu \abar} \,. 
\eeq
In the vicinity of the minimum, 
\begin{align} 
\begin{split}
\label{v6flat} 
|\mathbf{v}|^{(6)} %
&\approx v_m^{(6)} +  0.758 \sqrt[4]{\frac{\cbar^5}{\mu^3}}  \left(r - r_m^{(6)} \right)^2  \\
&\approx v_m^{(6)} +  1.935 \sqrt[4]{\frac{\abar^5}{\mu^3}}  \left(r - r_m^{(6)}\right)^2 .
\end{split}
\end{align}

For example, in comparison with the rotation curve for the potential $\Phi^{(2)}$ (cf. Fig.~\ref{fig:vorb5}), 
\begin{itemize}
\item $r_m^{(6)}$ is $32\%$ closer to the gravitating center than $r_m^{(2)}$, %
\item $v_m^{(6)}$ is $17\%$ higher than $v_m^{(2)}$, 
\item the parabola around $r_m^{(6)}$ is approximately $3.5$ times steeper than the parabola of $v_m^{(2)}(r)$ around $r_m^{(2)}$, 
\item the region with an approximately flat rotation curve shrinks by 28\%.  %
\end{itemize}

\subsection{MOND from $\Phi^{(6)}$}  
By following the procedure found in \citep{epl25,dice24,mg17,mpla25}, 
we introduce a fictitious force due to the global mean-field acceleration $\cbar$, 
which results from the large-distance linear asymptotic of the potential, $\Phi^{(6)}(r) \rightarrow \cbar r$: 
\beq \label{ab4} 
\frac{GM}{r^2} = |\ddot{\bx}| - \cbar . 
\eeq

Defining the effective acceleration as $g= |\ddot{\mathbf{x}}| -\cbar$ and interchanging the roles of force and acceleration in equation (\ref{ddot6}), we obtain a modified dynamics in the form:
\beq \label{mondo4}
\frac{GM}{r^2} = \left ( g^6 + 7 \abar^2 g^4 + 42 \abar^4 g^2  + \cbar{}^6 \right)^{1/6} - \cbar \, .
\eeq
 This is the canonical MOND form, $\frac{GM}{r^2} = \mu\left( \frac{g}{a_0}\right)  g$ , with the interpolating function, a function of the variable $u=g/a_0$,  given by:
\begin{equation} \label{if6}
\mu(u) = \mu^{(6)} (u)
 = \frac{7}{90^{2/3}u} \left(\sqrt[6]{
   \frac{90^{4}}{7^6} u^6
 + \frac{90^{7/3}}{7^3} u^4 + \frac{6}{7}\times 90^{2/3} u^2 + 1 } - 1 \right) 
\end{equation} 
or, approximately, 
\beq \label{if6num}   
\mu^{(6)} (u)
 \approx \left(1 + \frac{{0.1897}}{u^2} + \frac{{0.03086}}{u^4} + \frac{0.001793}{u^6}\right)^{1/6} - \frac{(0.001793)^{1/6}}{u}  \, , 
\eeq 
where the nominator in the last term is fine-tuned
 for consistency with the correct asymptotic behavior at $u \to 0^+$ despite the use of approximate numerical coefficients in the expression.
Here the MOND acceleration constant $a_0$ 
is related to $\cbar$ and $\abar$ as follows: %
\beq \label{a06}
a_0 = \frac{\cbar^5}{7\abar^4} = \frac{90^{2/3}}{7} \cbar = \frac{90^{5/6}}{7}\abar \approx 6.07\, \abar  \,.
\eeq

\section{Graphical comparison of MOND and mMOND interpolating functions and rotation curves}\label{sec:mus}

\begin{figure}[t]
\centering  
   \includegraphics[width=0.98\linewidth]{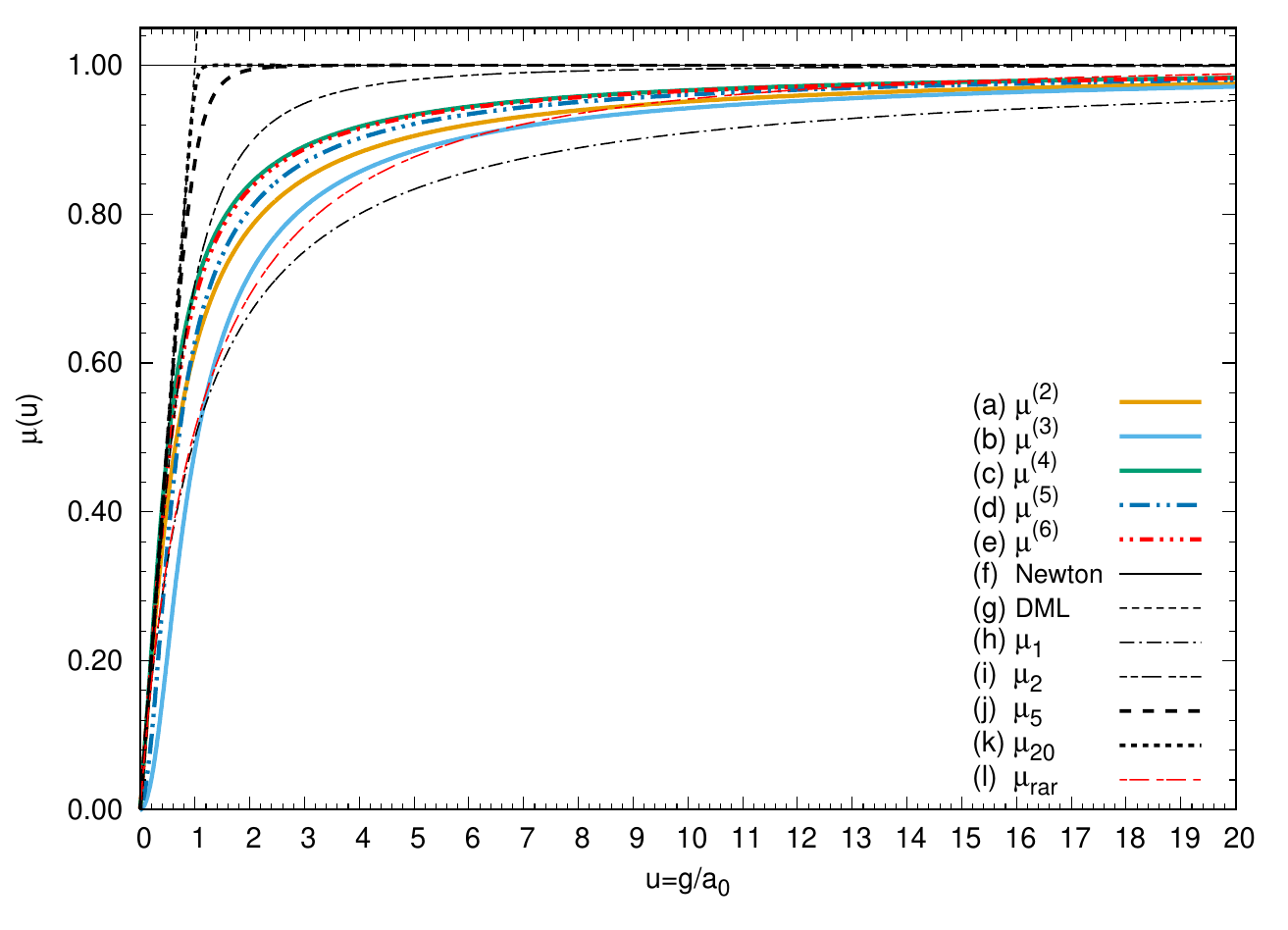}
   \caption{pQG-motivated theoretical MOND and mMOND IFs, $\mu^{(2)}\!\ $--$\ \mu^{(6)}$,
compared with the IFs from MOND phenomenology:
$\mu_\eta$ with $\eta=1,2,5,20$, eq.~(\ref{musim}), and
$\mu_{\rm rar}$, the numerical inverse of $\nu_{\rm rar}$, eq.~(\ref{nuRAR}).
(a)~$\mu^{(2)}(u)$, eq.~(\ref{ifmu2});
(b)~$\mu^{(3)}(u)$, eq.~(\ref{ifmu3});
(c)~$\mu^{(4)}(u)$, eq.~(\ref{ifmu4});
(d)~$\mu^{(5)}(u)$, eq.~(\ref{ifmmond5});
(e)~$\mu^{(6)}(u)$, eq.~(\ref{if6});
(f)~Newtonian asymptote: $\mu \to 1$ for $u \gg 1$;
(g)~deep-MOND asymptote: $\mu = u$ for $u \ll 1$;
(h)~simple IF, $\mu_1 = u/(1+u)$, eq.~(\ref{musim});
(i)~standard IF, $\mu_2 = u/\sqrt{1+u^2}$, eq.~(\ref{musim});
(j)~$\mu_5(u)$, eq.~(\ref{musim});
(k)~$\mu_{20}(u)$, eq.~(\ref{musim});
(l)~$\mu_{\rm rar}(u)$.
}
\label{fig:if6as}
\end{figure}

\begin{figure}[t]   %
\centering
        \includegraphics[width=0.95\linewidth]{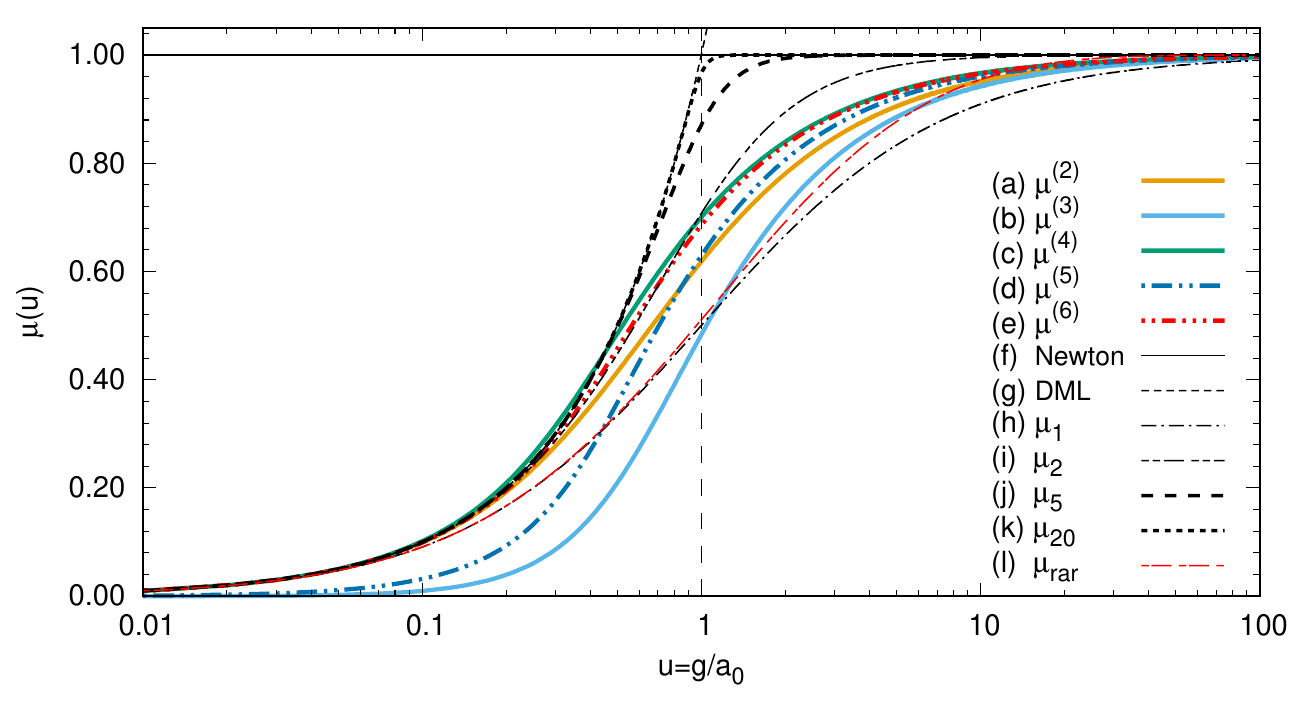}%
        \caption{%
        Same interpolating functions as in Fig.~\ref{fig:if6as}, shown on a logarithmic scale up to $u=100$. Highlights the convergence to the Newtonian asymptote $\mu(u) \to 1$ for large $u$, and the distinct asymptotic behavior of mMOND and MOND IFs for small $u\ll 1$.}
\label{fig:if6aa}
\centering
        \includegraphics[width=0.95\linewidth]{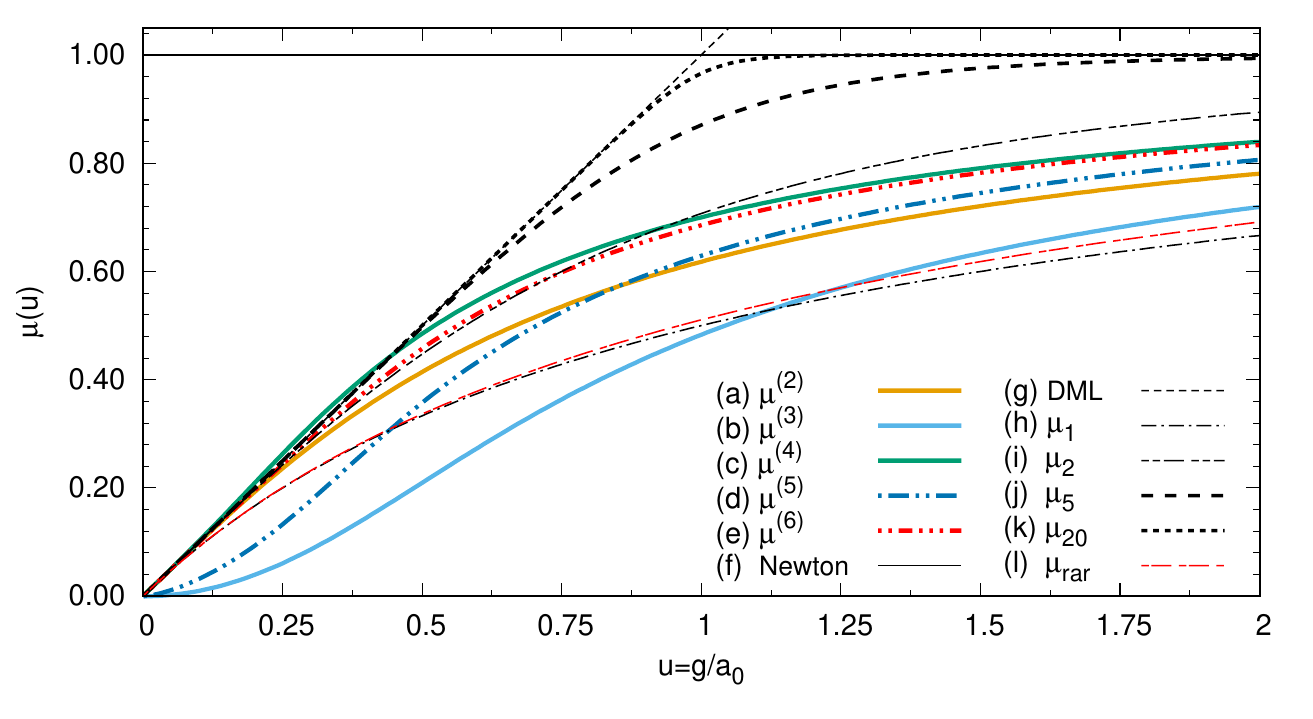}  %
        \caption{A comparison of derived MOND and mMOND IFs with the $\mu_\eta$ functions eq.~(\ref{musim})
and $\mu_{\rm rar}(u)$  (eq.~\ref{nuRAR}) in the Milgromian regime, $u\in [0,2]$, where the transition between the deep-MOND 
($u\ll 1$) and the Newtonian ($u\gg 1$) regimes occurs.}
\label{fig:if6a} 
\end{figure}

On figures \ref{fig:if6as}, \ref{fig:if6aa}, \ref{fig:if6a} 
we compare the mMOND interpolating function ${\mu^{(5)}(x)}$ derived in Sec.~\ref{sec:phi5}, 
the MOND IF ${\mu^{(6)}}$ derived in Sec.~\ref{sec:phi6}, the IFs $\mu^{(2)}$, ${\mu^{(3)}}$, ${\mu^{(4)}}$ from the earlier  discussion, 
the family of phenomenological ``simple IFs'', or $\eta$-family from \citep{mond5}, commonly used in MOND:
\begin{equation}
\label{musim}   
\mu_\eta(u)=\frac{u}{\left(1 + u^\eta \right)^{1/\eta}} \,, 
\end{equation}
and the IF $\mu_{\rm{rar}}(u)$ obtained by the numerical inversion of the well-known Radial Acceleration Relation (RAR) 
 defined by the inverse interpolating function (cf. Sec.~\ref{sec:ifnu}) 
\begin{equation}
\label{nuRAR}
\nu_{\rm rar}(y)=\frac{1}{1-e^{-\sqrt{y}}} \,,
\end{equation}
which is based on a study of 240 galaxies of all morphological types, spanning 9 dex in stellar mass 
\citep{mond6}. 
The case $\eta=1$ is known in MOND as the ``simple IF", while $\eta=2$ gives the ``standard IF''. The steeper IFs corresponding 
to $\eta=5$ and $\eta=20$ are mentioned in the discussions of the compatibility of MOND with the dynamics in the inner Solar System,  
see, e.g., \citep{mond4,solar0,solar1,solar2,solar3,solar4,solar5}. 

\FloatBarrier

\begin{figure}[t]
\centering
        \includegraphics[width=0.98\linewidth]{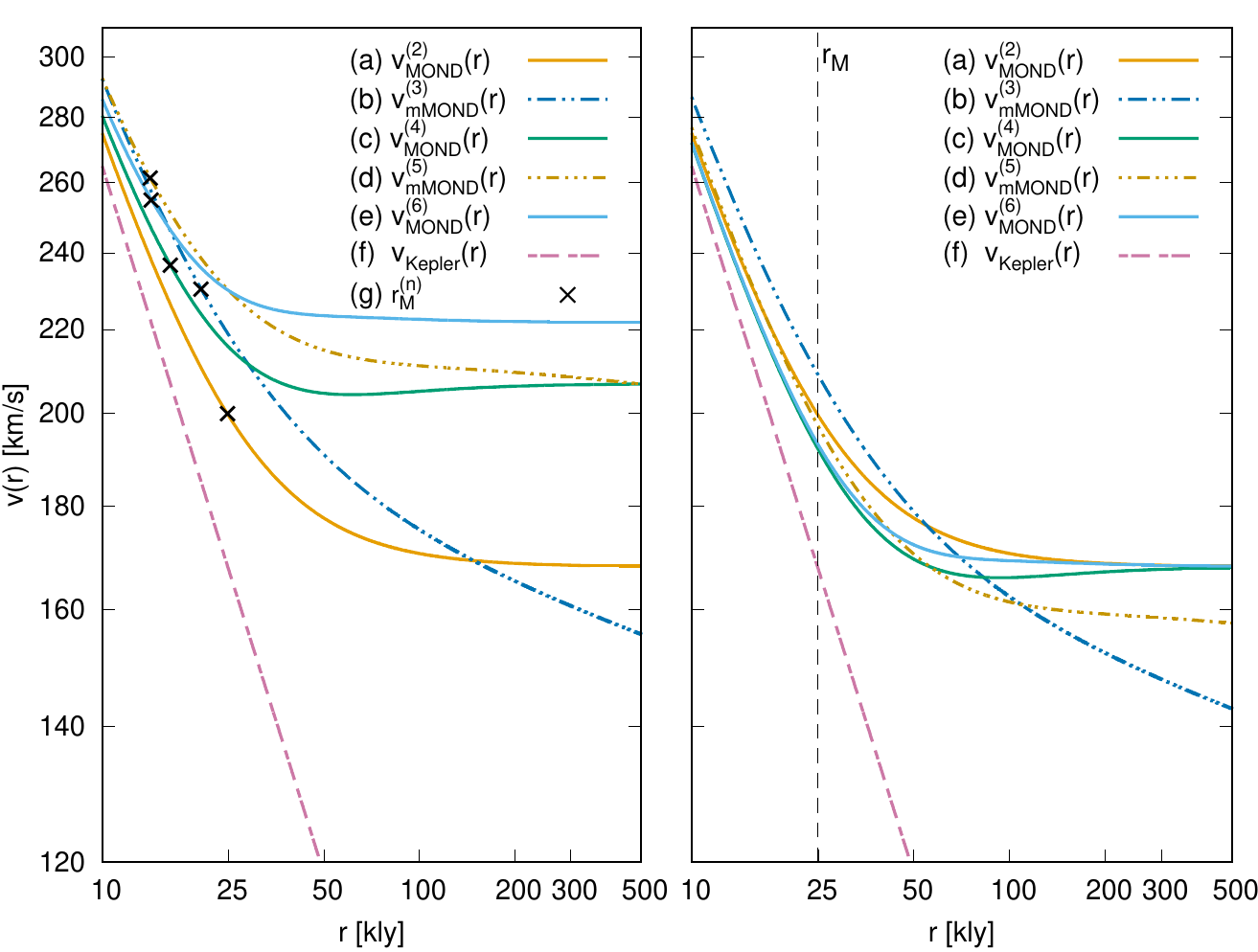}%
        \caption{Left: rotation curves for the 2nd, 4th and 6th-order MOND and the 3rd and 5th-order mMOND for a point-mass of $5\times 10^{10}M_\odot$, with a fixed $\abar = a_0/2$. %
     Crosses on the curves on the left panel correspond to the transition point (the Milgrom distance) where the effect of MOND or mMOND start to dominate over the Newtonian $GM/r^2$. 
 Right: the same but with a fixed empirical $a_0=1.2\times 10^{-10} {\rm{m}}/{\rm{s}^2}$. 
 In this case the Milgrom distances for all curves 
 are the same $r_M=\sqrt{GM/a_0}$.}
\label{fig:if10aba0}
\end{figure}

Figure \ref{fig:if10aba0} shows the MOND and mMOND rotation curves for a
point-mass galaxy of $5\times 10^{10}\,M_\odot$.
The left panel corresponds to a fixed $\abar = a_0/2$, using the relation
to the MONDian $a_0$ derived for second-order MOND
(cf.~eq.~(\ref{a02})). Although this identification is admittedly
arbitrary, a comparison with the identifications suggested by the other
higher-order variants of MOND, Eqs.~(\ref{a04}) and (\ref{a06}),
indicates that it provides a useful order-of-magnitude estimate of the
variance of the quantum fluctuations of the spin connection inferred
from the observational value of $a_0$.

As explained in \citep{mg17,epl25,dice24,tp1,tp2}, the current theory
does not yet allow us to calculate precisely either this variance or the
related value of the cosmological constant, because the value of the
precanonical quantization scale $\varkappa$ is not yet known;
however, it does explain from first principles why these two quantities
are small and related. The key point is that the precanonical
quantization scale $\varkappa$ enters the results rather than the
infinities or Planck-scale cutoffs of the standard approaches, and its
appearance in the estimate of the mass gap in quantum Yang--Mills theory
suggests that $\varkappa$ lies a factor of $\sim 10^{3\times 19}$ below
the Planck cutoff of the 3-volume of momentum space. Improving the
precision of these calculations is a purely technical matter: it concerns
the details of operator ordering in pQG, a more precise spectral estimate
of the gap in the spectrum of the DDW Hamiltonian of quantum Yang--Mills
theory --- a natural candidate for the origin of the YM mass gap within 
precanonical quantization --- and the precise value of the YM mass gap 
in the pure $SU(2)\otimes SU(3)$ gauge sector of the Standard Model itself, 
which would in turn allow us to determine the precanonical quantization 
scale $\varkappa$ with higher accuracy \citep{epl25,my-ymmg}.

The right panel corresponds to a fixed observational value of $a_0$,
even though $\abar$ is the fundamental quantity of our theory and the
values of $a_0$ for MOND and mMOND of different orders are related to it
through the relations (\ref{a02}), (\ref{a03}), (\ref{a04}), (\ref{a0r})
and (\ref{a06}) derived above. Specifically, for third- and fifth-order
mMOND one can still define the constants $a_0^{(3)}$ and $a_0^{(5)}$ as
the values of the $r$-dependent $a_0(r)$ in (\ref{a03}) and (\ref{a0r})
at $r_{\mathrm{mmond}}^{(3)}$ given by eq.~(78) in \citep{mpla25}: 
\beq
r_{\textrm{mmond}}^{(3)} = \frac{1}{\sqrt[4]{5\sqrt{3}}}\sqrt{\frac{GM}{\abar}} \approx 0.58\, \sqrt{\frac{GM}{\abar}} , 
\eeq
and $r_{\mathrm{mmond}}^{(5)}$ given by eq.~(\ref{rmmond5}), respectively. This yields 
\begin{align}
a_0^{(3)} &= 3^{1/4}\,5^{1/2}\,\abar \approx 2.94\,\abar \label{a035}\,,\\
a_0^{(5)} &= \frac{15^{5/6}}{14^{1/6}}\,\abar \approx 6.15\,\abar \label{a0355}\,. 
\end{align}
Compare with $a_0^{(2)} = 2\abar$, see eq.~(\ref{a02}),  $a_0^{(4)} \approx 4.6 \abar$, 
see eq.~(\ref{a04}) and $a_0^{(6)} \approx 6.1 \abar$, see eq.~(\ref{a06}).  

The MOND and mMOND rotation curves are obtained by substituting
$g = v^2/r$ into the MOND law (\ref{mond}) or the mMOND law
(\ref{mmonds}) and solving the resulting equations. This is equivalent
to using the inverse interpolating functions $\nu^{(n)}(g_N/a_0)$
discussed in Section~\ref{sec:ifnu}.

\FloatBarrier

\section{MOND/mMOND in terms of the inverse IFs $\nu^{(n)}$}  
\label{sec:ifnu}

In the preceding sections, we demonstrated how MOND and its modification, mMOND, emerge in the dynamics of a test particle in SCF. This description is formulated in an effective non-inertial reference frame freely falling in the mean field of quantum fluctuations of the spin connection. This framework has enabled us to derive modifications of Newtonian dynamics at small accelerations and to obtain theoretical interpolating functions 
$\mu^{(n)}(u)$ which describe the transition from the Newtonian dynamics at large accelerations to a modified dynamics below the characteristic acceleration $a_0$ which we connected to the variance as well as higher moments of the probability density of fluctuating spin connection derived from the non-relativistic SCF solution of pQG.  
 
 However, it is known that MOND can be equivalently reformulated as a modification of the dynamics at small force fields rather than at small accelerations \citep{mond1,mond4,mond5}. 
  Specifically, denoting $g_N = GM/r^2$, the Newtonian field, and $g$ the corresponding acceleration, an equivalent formulation of MOND can be written as 
 \beq \label{numond}
 g = \nu\left(\frac{g_N}{a_0}\right) g_N, 
 \eeq 
where the inverse interpolating function (IIF) $\nu(y)$ must satisfy the following asymptotic relations 
\begin{equation}
\label{nuas}
\nu(y) \rightarrow \begin{cases} 
1 & \text{for } y \gg 1 \\
\frac{1}{\sqrt{y}} & \text{for } y \ll 1 
\end{cases}
\end{equation}
such that the Newtonian limit is restored at large  fields $g_N\gg a_0$ and the Milgromian deep-MOND regime (\ref{deepmond}) is reproduced at weak fields $g_N \ll  a_0$. 
 The equivalence between the acceleration-based and force-based formulations of MOND requires the inverse interpolating function to satisfy
\begin{equation}
\label{munurel}
\nu(u \, \mu(u))=\frac{1}{\mu(u)} , 
\end{equation}
where $u=g/a_0$, $y = g_N/a_0$, so that $y = u \mu(u)$. 
  This relation allows us to derive the inverse interpolating functions \(\nu(y)\) from the interpolating functions \(\mu(u)\) obtained in the preceding sections. Although straightforward in principle, this procedure can be algebraically cumbersome. The $\nu_\eta (y)$ IIFs  corresponding to $\mu_\eta(u)$ IFs from the $\eta$-family (\ref{musim}) are, for example, given by \citep{solar1}
  \beq \label{nusim}
  \nu_\eta(y) = \left(\frac12 + \left(\frac14 +  \frac{1}{y^\eta}\right)^{1/2} \right)^{1/\eta} \,.
  \eeq

This section shows that the physical picture underlying the derivation of MOND/mMOND and the interpolating functions $\mu^{(n)}(u)$ also leads directly to the force-based formulation (\ref{numond}), with corresponding IIFs $\nu^{(n)}(y)$ that satisfy (\ref{munurel}) as a consequence of the underlying physical assumptions, rather than as an imposed mathematical requirement.

\subsection{$\nu^{(2)}$ from second-order qMOND}

We illustrate the procedure in the simplest case, namely the second moment, equation (\ref{ddx2}). As before, we begin by introducing the pseudo-force term in the non-inertial frame defined by the mean-field Newtonian acceleration, equation (\ref{nin}):
\begin{equation}
\label{nu1}
|\ddot{\mathbf{x}}| = g_N + \bar a.
\end{equation}
Equivalently, in vector form,
\begin{equation}
\ddot{\mathbf{x}}
= \mathbf{g}_N + \bar{\mathbf{a}}
= \left(\frac{GM}{r^2}+\bar a\right)\frac{\mathbf{r}}{r}.
\end{equation}
This vector expression reflects the fact that, in the problem considered here --- a test particle in the spherically symmetric field of a point mass $M$ immersed in the Galilean SCF --- the vectors appearing in the equations, including the gradients of the qMOND potentials, are radial. To keep the notation compact, we therefore do not usually write the vector form explicitly.

Next, we recall that equation (\ref{ddx2}) can be written as
\begin{equation}
\label{nu2}
g_N^2+\bar a^2=|\ddot{\mathbf{x}}|^2.
\end{equation}
To pass from the qMOND to the MOND description, we interchange $g_N$ and $g$ on the left-hand side, 
which reflects the  force-acceleration convention behind MOND. 
Substituting equation (\ref{nu1}) into the right-hand side gives
\begin{equation}
\label{nu3}
g^2+\bar a^2
= g_N^2+2\bar a g_N+\bar a^2,
\end{equation}
and hence
\begin{equation}
\label{nu4}
g
= \sqrt{g_N^2+2\bar a g_N}
= g_N\sqrt{1+\frac{2\bar a}{g_N}}.
\end{equation}
This is equivalent to the MOND form (\ref{numond}), with the Milgrom acceleration identified as
\begin{equation}
\label{nu5}
a_0=2\bar a,
\end{equation}
in agreement with equation (\ref{a02}). The resulting inverse interpolating function (IIF) is
\begin{equation}
\label{nu2fin}
\nu^{(2)}(y)=\sqrt{1+\frac{1}{y}},
\qquad
y=\frac{g_N}{a_0}.
\end{equation}
This IIF has the correct asymptotic limits (\ref{nuas}) for large and small $y$, and it satisfies the inversion property (\ref{munurel}) with $\mu(u)=\mu^{(2)}(u)$, as given in (\ref{ifmu2}). To see this, use the definitions
$u={g}/{a_0}, \,
y={g_N}/{a_0},
$
together with equation (\ref{nu3}), written as
$
g^2=g_N^2+a_0g_N.
$
It follows that
$
\mu^2+{\mu}/{u}=1,
$
where $\mu(u)$ denotes the interpolating function $\mu^{(2)}$, not the gravitational parameter $GM$ (which is also denoted by $\mu$ elsewhere in the manuscript). Consequently,
\begin{equation}
\frac{1}{\mu}
=\sqrt{1+\frac{1}{y}}
\qquad\text{when}\qquad
y=u\mu.
\end{equation}
Thus,
$
\nu^{(2)}\bigl(u\mu^{(2)}(u)\bigr)
=\frac{1}{\mu^{(2)}(u)},
$
and the inversion property (\ref{munurel}) follows. \hfill$\blacksquare$

\subsection{$\nu^{(3)}$ from the third-order qMOND}

In the case of the third-order qMOND, when the equation of motion is given by (\ref{ddx3}) 
\begin{equation}\label{copy-ddx3}
|\ddot{\bx}|^{(3)} =  %
\sqrt[3]{g_N^3   + \frac53 \abar^2 g_N} \,, 
\end{equation}
the asymptotic acceleration at the large $r$ is $\abbar(r) =  \sqrt[3]{\frac{5\abar^2 GM}{3}}\, r^{-2/3}$. 
We, therefore, have to work in the non-inertial frame moving with the asymptotic acceleration, 
and that means the addition of the fictious force term, i.e. 
(the acceleration in the noninertial reference frame is defined to be) 
such that 
\beq \label{nu31}
|\ddot{\bx}|^{(3)}=g  = g_N + \abbar(r) . 
\eeq
Substituting to (\ref{copy-ddx3}), 
\beq \label{nu31a}
 g_N + \abbar(r) = \sqrt[3]{g^3 + \abbar^3(r)}, 
\eeq
we obtain 
\begin{align} 
g &=\sqrt[3]{(g_N + \abbar(r))^3 - \abbar^3(r)} = g_N \sqrt[3]{ \left(1+\frac{\abbar(r)}{g_N}\right)^3  -  \frac{\abbar^3(r)}{g_N^3}} 
\nn \\
&= g_N \sqrt[3]{ 1+ 3\frac{\abbar(r)}{g_N} +  3\frac{\abbar^2}{g_N^2} } 
= g_N \sqrt[3]{ 1+ \frac{\sqrt{3}}{y} + \frac{1}{y^2}} = \nu^{(3)}(y)\, g_N \,, \label{nu31c}
\end{align} 
where we introduced $y=g_N/a_0$ and identified $a_0 = \sqrt{3}\abbar$,    in agreement with (\ref{a03}). 
Both $y$ and $a_0$ here are $r$-dependent. 

We, therefore, have derived from the third-order qMOND the third-order mMOND in the force-based formulation 
with the IIF %
\beq \label{nu3fin}
\nu^{(3)}(y)= \sqrt[3]{ 1+ \frac{\sqrt{3}}{y} + \frac{1}{y^2}} \,. 
\eeq
This function interpolates between the Newtonian behavior for strong fields $g_N\gg a_0(r)$ (large $y$), where 
\beq \label{nu31d}
\nu^{(3)}(y) = 1 + \frac{\sqrt{3}}{3y} + \mathscr{O}(y^{-2})    \approx 1+ \frac{0.58}{y}  + \mathscr{O}(y^{-2})       \, 
\eeq
and the deep-mMOND regime for weak fields $g_N\ll a_0(r)$ (small $y$), where 
\beq \label{nu31as}
\nu^{(3)}(y) = \frac{1}{\sqrt[3]{y^2}}+ \mathscr{O}(y^{1/3})  .
\eeq
Note that this small-$y$ deep-mMOND asymptote is different from the deep-MOND asymptote in (\ref{nuas}).

Let us show that $\nu^{(3)}(y)$ in (\ref{nu3fin}) and $\mu^{(3)}(u)$  in (\ref{ifmu3})
satisfy the condition (\ref{munurel}). From the definitions $u = {g}/{a_0}, \; y = {g_N}/{a_0}$, 
and the relation (\ref{nu31c}) written in the form 
$
  g^3 = g_N^3 + \sqrt{3}\, a_0\, g_N^2 + a_0^2\, g_N,
$
it follows that
$
  u^3 = y^3 + \sqrt{3}\, y^2 + y,
$
whence 
\beq
  \frac{1}{\mu^3} = \frac{u^3}{y^3}  = 1 + \frac{\sqrt{3}}{y} + \frac{1}{y^2}  = (\nu^{(3)})^3(y).  \nn
\eeq
Thus, the third-order IIF satisfies the inversion property in (\ref{munurel}).
\hfill$\blacksquare$

 \subsection{$\nu^{(4)}$ from the fourth-order qMOND}
 
In the case of fourth-order qMOND 
\beq \label{copy-ddx4}
|\ddot{\bx}|^{(4)} = %
\sqrt[4]{g_N^4 +\frac{10}{3}\abar^2g_N^2 + \bbar^4}, 
\eeq
where the asymptotic acceleration is $\bbar{} =\sqrt[4]{6}{\abar}$ and the transition to the 
asymptotic non-inertial frame is tantamount to introducing the effective force or a redefined acceleration 
\beq \label{nu41}
|\ddot{\bx}|^{(4)} %
= g_N + \bbar .
\eeq
 Following the same procedure as in the preceding subsections, we interchange the roles of the Newtonian field \(g_N\) and the effective acceleration \(g\) in (\ref{copy-ddx4}). This gives
\beq\label{nu42}
g_N + \bbar = \left ( g^4 + \frac{10}{3}  \abar^2 g^2 + \bbar{}^4 \right)^{1/4} .
\eeq
Solving (\ref{nu42}) for the positive acceleration \(g\), we obtain 
\begin{align}  
g &=  %
\sqrt{-\frac{5}{3}\bar a^2          +\sqrt{\left(g_N+  \sqrt[4]{6}\bar a\right)^4-\frac{29}{9}\bar a^4}} 
\nn \\   \label{g4nu}
&=\sqrt{
-\frac53\bar a^2+
\sqrt{
g_N^4
+4 \sqrt[4]{6}g_N^3\bar a
  +      6\sqrt6\,g_N^2\bar a^2  %
+4\sqrt[4]{6^3} g_N\bar a^3
+\frac{25}{9}\bar a^4
}
}
 \\
&= g_N\sqrt{
-\frac{5}{3}\left(\frac{\bar a}{g_N}\right)^2
+ \sqrt{
1
+4  \sqrt[4]{6}\frac{\bar a}{g_N}
     +     6\sqrt 6\left(\frac{\bar a}{g_N}\right)^2   %
+4\sqrt[4]{6^3}\left(\frac{\bar a}{g_N}\right)^3
+\frac{25}{9}\left(\frac{\bar a}{g_N}\right)^4
}}  \,. \nn
\end{align}
Introducing the variable $y= g_N/a_0$ with $a_0 = 6^{7/4}\abar/5 \approx 4.6\abar$ 
we can write the latter equation in the form of MOND in (\ref{numond}): 
\begin{align}
g & = 
g_N\sqrt{
-\frac{125}{3\cdot6^{7/2}}\frac{1}{y^2} +
\sqrt{1+\frac{10}{3\sqrt6}\frac{1}{y}
+\frac{25}{36}\frac{1}{y^2}        %
+\frac{125}{324\sqrt6}\frac{1}{y^3}
+\frac{15625}{9\cdot6^7}\frac{1}{y^4}}}
\nn \\ 
&= g_N\sqrt{
-\frac{125}{3\cdot6^{7/2}}\frac{1}{y^2}
+
\sqrt{
\left(1+\frac{5\sqrt6}{36y}\right)^4
- \frac{18125}{9\cdot6^7y^4}}}      = \nu^{(4)}(y) g_N \,. %
\end{align}
 The resulting fourth-order IIF is %
\begin{align}\label{nu4fin}
\nu^{(4)}(y) & = 
\sqrt{-\frac{125}{3\cdot6^{7/2}}\frac{1}{y^2}
+\sqrt{ \left(1+\frac{5\sqrt6}{36y}\right)^4
- \frac{18125}{9\cdot6^7y^4}}}  \, .  %
\end{align}
One can verify that the so defined IIF has the asymptotes consistent with ({\ref{nuas}): 
\begin{equation}
\begin{split}
\!\nu^{(4)}(y) =
\left\{
\begin{aligned}
& 1+\frac{5}{6\sqrt6}\,\frac{1}{y}+\mathscr{O}(y^{-2})
   \approx 1+\frac{0.34}{y}+\mathscr{O}(y^{-2})
   &&\!\! \text{at large } y \,, \\
& \frac{1}{\sqrt{y}} - \frac{99\sqrt6}{250}\sqrt{y}+\mathscr{O}(y^{3/2})
   \approx \frac{1}{\sqrt{y}} - 0.97\sqrt{y}+\mathscr{O}(y^{3/2})
   &&\!\! \text{at small } y \,.
\end{aligned}
\right.
\end{split}
\end{equation}

Let us verify that the inverse interpolating function
$\nu^{(4)}(y)$ in (\ref{nu4fin}) satisfies the inversion property
(\ref{munurel}) for the interpolating function $\mu^{(4)}(u)$
given in (\ref{ifmu4}).
From (\ref{nu42}), we have
\begin{equation}
g^4+\frac{10}{3}\bar a^2g^2
=(g_N+\bar b)^4-\bar b^4.
\end{equation}
Dividing by $a_0^4$, gives
\begin{equation}
u^4+\frac{10}{3}\left(\frac{\bar a}{a_0}\right)^2u^2
=
\left(y+\frac{\bar b}{a_0}\right)^4
-\left(\frac{\bar b}{a_0}\right)^4.
\label{nu4dless}
\end{equation}
Since $y=u\mu^{(4)}(u)$, this equation determines $y$ uniquely
for each positive $u$. By construction, its positive solution
is precisely the relation $g=g_N\nu^{(4)}(y)$ obtained in
(\ref{nu4fin}). Therefore,
\begin{equation}
\nu^{(4)}\bigl(u\mu^{(4)}(u)\bigr)
=\frac{g}{g_N}
=\frac{1}{\mu^{(4)}(u)}.
\end{equation}
Thus, the fourth-order IIF %
satisfies the inversion property in (\ref{munurel}).
\hfill$\blacksquare$

\subsection{$\nu^{(5)}$ from the fifth-order qMOND}

\newcommand{\bbb}{\bar{\bar{b}}}

In the case of the fifth-order qMOND, the equation of motion (\ref{ddx5}) 
reads  %
\begin{equation}
\label{jddx5}
|\ddot{\bx}|^{(5)} = \sqrt[5]{g_N^5 + \frac{14}{3}\,\abar^2 g_N^3 + 14\,\abar^4 g_N} \,. 
\end{equation}
At large $r$, the last term dominates, and the acceleration approaches 
the asymptotic value $\bbb(r)$ given by %
\begin{equation}
\label{jbbb5}
\bbb(r)= \sqrt[5]{14 \abar^4 g_N} \, .
\end{equation}
As in third-order qMOND, the asymptotic acceleration is position-dependent. 
This allows us to write (\ref{jddx5}) using only the asymptotic acceleration $\bbb= \bbb(r)$:
\begin{equation}
\label{jddx5b}
|\ddot{\bx}|^{(5)} = \sqrt[5]{g_N^5 + \frac{\sqrt{14}}{3}\,\bbb^{5/2}\, g_N^{5/2} + \bbb^5} \, .
\end{equation}

As in our derivations of MOND from qMOND, we use the fact that asymptotic observers are 
non-inertial because of the fluctuations of the spin connection, and the description of dynamics in those non-inertial frames associated with the mean field of fluctuations requires the introduction of a fictitious force such that 
$|\ddot{\bx}|^{(5)} = g_N + \bbb(r)$. Then, 
 following the procedure established in the preceding subsections, we interchange the roles of the Newtonian field and the effective acceleration. This yields 
\begin{equation}
\label{jnu51}
g_N + \bbb = \sqrt[5]{g^5 + \frac{\sqrt{14}}{3}\,\bbb^{5/2}\, g^{5/2} + \bbb^5} \,.
\end{equation} 
This gives the following equation for $g$: 
\begin{equation}
\label{jnu52}
g^5 + \frac{\sqrt{14}}{3}\,\bbb^{5/2}\, g^{5/2} + \bbb^5 - \left(g_N + \bbb\right)^5 = 0 \, .
\end{equation}
This is a quadratic equation in $g^{5/2}$ with the positive root  
\beq
\label{jnu53}
g^{5/2} = \frac{1}{3\sqrt{2}}\left[\sqrt{18\left(g_N + \bbb\right)^5 - 11\,\bbb^5} - \sqrt{7}\,\bbb^{5/2}\right] .
\eeq
Consequently, 
\begin{align}
\label{nu54}
&g  = \left( \sqrt{\left(g_N + \bbb\right)^{5} - \frac{11}{18}\, \bbb^{5}} - \frac{\sqrt{14}}{6}\, \bbb^{5/2} \right)^{2/5} 
\nn \\
&\!\!\!\!\!\!= g_N \sqrt[5]{ \left(1+\frac{\bbb}{g_N}\right)^{5} - \frac{2}{9}\left(\frac{\bbb}{g_N}\right)^{5}
 - \frac{\sqrt{14}}{3}\left(\frac{\bbb}{g_N}\right)^{5/2}
   \sqrt{\left(1+\frac{\bbb}{g_N}\right)^{5}-\frac{11}{18}\left(\frac{\bbb}{g_N}\right)^{5}}
} .   
\end{align}
Identifying 
\beq
\label{nu5a0}
a_0 (r) = \sqrt[3]{\frac{225}{14}}\,\bbb(r) , 
\eeq
the relation found earlier in (\ref{a0r}), 
and introducing  $y = g_N/a_0$, %
we bring the relation (\ref{nu54}) to the form of MOND in the force-based formulation, eq. (\ref{numond}), 
with the IIF given by 
\begin{align} \label{nu5fin}
\nu^{(5)}(y) &= 
  \left( \vphantom{\sum_{i=A^2}^{N^2}} 
1 + \frac{5}{ky} + \frac{10}{k^2 y^2} + \frac{10}{k^3 y^3} + \frac{5}{k^4 y^4} + \frac{7}{9\,k^5 y^5}
\right. \nn \\ 
& \left.  \vphantom{\sum_{i=A^2}^{N^2}} 
 - \frac{\sqrt{14}}{3}\,\frac{1}{k^{5/2}\,y^{5/2}}\,
\sqrt{1 + \frac{5}{ky} + \frac{10}{k^2 y^2} + \frac{10}{k^3 y^3} + \frac{5}{k^4 y^4} + \frac{7}{18\,k^5 y^5}}
\; \right)^{1/5}  \,, 
\end{align}
where $k = \sqrt[3]{15^2/14}$. %
The fifth-order IIF %
has the following asymptotic limits:
\beq \label{nu5fas}
 \nu^{(5)}(y)=
 \begin{cases}
 \displaystyle \frac{1}{y^{3/5}}\,-\frac{17k}{35}\,y^{2/5} +\mathscr{O}(y^{7/5}) \,,
 & y\to0^+,\\[1.4em]
 \displaystyle
 1+ \frac{1}{ky}
 + \mathscr{O}(y^{-5/2}),
 & y\to\infty .
 \end{cases}
\eeq
Thus, the fifth-order IIF interpolates between the Newtonian regime in the strong-field regime $g_N\gg a_0$ 
(but not too strong that general-relativistic corrections become important) %
and the  fifth-order deep-mMOND regime in the weak-field limit $g_N\ll a_0$:  
\beq \label{nu5dmond}
g= g_Ny^{-3/5}=\sqrt[5]{a_0^3\,g_N^2} , 
\eeq
consistent with eq. (\ref{dmmond5}) already found within the acceleration-based formulation.

To verify that the fifth-order IIF %
satisfies the inversion property (\ref{munurel}), from (\ref{jnu51}), we have
\begin{equation}
g^5+\frac{\sqrt{14}}{3}\bar b^{5/2}g^{5/2}
=(g_N+\bar b)^5-\bar b^5, 
\end{equation}
or, by dividing by $a_0^5$:
\begin{equation}
u^5+\frac{\sqrt{14}}{3}
\left(\frac{\bar b}{a_0}\right)^{5/2}u^{5/2}
=
\left(y+\frac{\bar b}{a_0}\right)^5
-\left(\frac{\bar b}{a_0}\right)^5.
\end{equation}
For fixed $u>0$, the right-hand side is strictly increasing in
$y>0$. Hence the positive solution is unique. By construction,
this solution is the one defining $\nu^{(5)}(y)$ in
(\ref{nu5fin}), and therefore
\begin{equation}
\nu^{(5)}\bigl(u\mu^{(5)}(u)\bigr)
=\frac{g}{g_N}
=\frac{1}{\mu^{(5)}(u)}.
\end{equation}
Thus, the fifth-order IIF %
satisfies the inversion property in (\ref{munurel}).   \hfill$\blacksquare$
 
\subsection{$\nu^{(6)}$ from the sixth-order qMOND}

We begin with the sixth-order qMOND equation of motion (\ref{ddot6}):
\beq \label{copy-ddot6}
|\ddot{\bx}|^{(6)} 
= \sqrt[6]{g_N^6  + 7\abar^2 g_N^4 +42 \abar^4 g_N^2 +\cbar{}^6}  \,,
\eeq
where $\cbar{}^6 = 90\abar^6$. Following the procedure established in the preceding subsections, we introduce a non-inertial frame co-moving with the asymptotic mean-field acceleration associated with the dispersion of the quantum fluctuations of the spin connection, 
\beq 
g = g_N + \cbar , 
\eeq
and by interchanging the roles of $g$ and $g_N$, we get 
\beq
g_N + \cbar = \sqrt[6]{ g^6 + 7 \abar^2 g^4 + 42\abar^4 g^2 + \cbar{}^6} \,.
\eeq
Then we have to solve the equation 
\beq
g^6+7\bar a^2g^4+42\bar a^4g^2+\bar c^6
-(g_N+\bar c)^6=0 \,. 
\eeq
It is a cubic equation in the variable $g^2$. 
Introducing the auxiliary quantities
\beq
p=\frac{77}{3}\bar a^4,
\quad 
q=-\frac{1960}{27}\bar a^6
+\bar c^6-(g_N+\bar c)^6 
\eeq
and 
\beq
\Delta=\left(\frac q2\right)^2+
\left(\frac p3\right)^3 \,,
\eeq
we obtain the unique positive solution \(g\) in Cardano form:
\beq \label{g6c}
g=
\sqrt{
-\frac73\bar a^2
+
\sqrt[3]{-\frac q2+\sqrt{\Delta}}
+
\sqrt[3]{-\frac q2-\sqrt{\Delta}}  \,. 
}
\eeq
  The original equation is strictly increasing in \(g>0\), so it has a unique positive solution.

Eq. (\ref{g6c}) can be rewritten in the form (with explicit coefficients)
\beq  \label{g6d}
\begin{aligned}
g&=g_N\left (
-\frac73\frac{\bar a^2}{g_N^2} +\sqrt[3]{\frac12\left[\left(1+\frac{\bar c}{g_N}\right)^6
-\frac{470}{27}\frac{\bar a^6}{g_N^6}\right]+\sqrt{D}
}    \right.\\
& \left. \qquad \qquad 
 +\sqrt[3]{\frac12\left[\left(1+\frac{\bar c}{g_N}\right)^6
-\frac{470}{27}\frac{\bar a^6}{g_N^6}
\right]
-\sqrt{D}
}\,\
\right )^{1/2} \,,
\end{aligned}
\eeq
where
\beq
 D=
\frac14\left[
\left(1+\frac{\bar c}{g_N}\right)^6
-\frac{470}{27}\frac{\bar a^6}{g_N^6}
\right]^2
+\frac{77^3}{9^3}\frac{\bar a^{12}}{g_N^{12}} \,.
\eeq

By identifying (cf. (\ref{a06}))
\beq
a_0=a_0^{(6)} = \frac{90^{5/6}}{7}\bar a 
\eeq  
and introducing variable $y=\frac{g_N}{a_0}$ 
we can write (\ref{g6d}) in the form (\ref{numond})
\beq
g=g_N\,\nu^{(6)}(y) \,, \nn
\eeq
where the function $\nu^{(6)}$ is given by 
\beq \label{nu6fin}
\begin{aligned}
\nu^{(6)}(y)=  \sqrt{
- \frac{7^3}{3\times 90^{5/3}}  \frac{1}{y^2} +\sqrt[3]{\frac{R(y)}2+\sqrt{D(y)}}
+ \sqrt[3]{\frac{R(y)}2-\sqrt{D(y)}}
}  \,, 
\end{aligned}
\eeq
where 
\beq \label{ry}
R(y)=
\left(1+\frac{7}{90^{2/3}}\frac{1}{y}\right)^6
-\frac{470\times 7^6}{27\times 90^5} \frac{1}{y^6} 
\eeq
and 
\beq \label{dy}
D(y)=\frac14 {R(y)^2}
+\frac{77^3 \times 7^{12}}{9^3\times 90^{10}} \frac{1}{y^{12}} 
 \, .
\eeq

This theoretically derived  IIF $\nu^{(6)}(y) $ 
has the correct MONDian asymptotes at small and large $y$ (cf. (\ref{nuas}): 
\beq \label{nu6as}
 \nu^{(6)}(y)=
 \begin{cases}
 \displaystyle \frac{1}{\sqrt y} +\frac{5\times 90^{2/3}}{196}\sqrt y
 +\mathscr{O}(y^{3/2}) \,,
 & y\to0^+,\\[1.4em]
 \displaystyle
 1+\frac{7}{90^{2/3}y}
 + \mathscr{O}(y^{-2}),
 & y\to\infty.
 \end{cases}
\eeq

To verify the consistency between the acceleration- and force-based formulations, eq. (\ref{munurel}),  
 we express  $y=g_N/a_0$ using (\ref{mondo4}) and (\ref{if6}) in the form 
$y=\mu(u)g/a_0 = u\mu(u)$, where $\mu(u) = \mu^{(6)}(u)$, and substitute it 
into the explicit expression for $\nu^{(6)}(y)$ obtained in (\ref{nu6fin}). For brevity, let us denote 
\beq
t=\frac{7}{90^{5/6}u\mu(u)} = \frac{\abar}{g_N} .\nn 
\eeq 
Then, from (\ref{ry}), 
\beq
R(y(u))=(1+90^{1/6}t)^6-\frac{470}{27}t^6 
\eeq
and the cubic root expressions in (\ref{nu6fin}) take the form 
\beq \label{upm}
U_\pm =\sqrt[3]{\frac{R}{2}\pm \sqrt{\frac{R^2}{4}+\frac{77^3}{9^3}\,t^{12}}} \,.
\eeq
The form of  $\mu^{(6)}(u)$ in (\ref{ddot6}) implies
$$
\frac{1}{\mu^6}+\frac{7t^2}{\mu^4}
+\frac{42t^4}{\mu^2}+90t^6
=(1+90^{1/6}t)^6.
$$
Now $z= 1/\mu^2+7t^2/3$ solves
\beq \label{zqube}
z^3+\frac{77}{3}t^4z=R.
\eeq
From the definitions of $U_+$ and $U_-$ it follows that  
$U_+^3+U_-^3=R$ and $U_+U_-=-77t^4/9$, so $U_+ + U_-$ solves the same cubic. Since it has a unique real root, $U_++ U_-=1/\mu^2+7t^2/3$. Then substitution into (\ref{nu6fin}) yields
$ {\nu^{(6)}(u\mu^{(6)}(u))={1}/{\mu^{(6)}(u)}.}$    
Thus, the sixth-order IIF satisfies the inversion property in (\ref{munurel}).     \hfill$\blacksquare$ 

\subsection{Confronting the theoretical IIFs with the RAR and the Solar System}

In Figs.~\ref{fig:nu6a}, \ref{fig:nu6b} we compare the theoretical IIFs
$\nu^{(2)}$--$\nu^{(6)}$ derived above with the phenomenological functions
of MOND: the simple and standard IIFs, their high-$\eta$ counterparts
$\nu_5$ and $\nu_{20}$ from the family of eq.~(\ref{nusim}), and the RAR
\citep{mond6}. Figure~\ref{fig:nu6a} shows $\nu(y)$ itself on a linear scale
and on a log-log scale, zoomed in on the small-$y$ regime. Fig.~\ref{fig:nu6b}
shows the reciprocal $1/\nu(y)$ on a linear scale and on a logarithmic
$y$-scale; the four representations are complementary, since each highlights
different aspects of the IIFs under consideration.

All the functions shown share the Newtonian asymptote, $\nu \to 1$ for
$y \gg 1$, so whatever distinguishes them at large $y$ 
 is rate at which
the Newtonian limit is approached. Figure~\ref{fig:nu6a} (top) makes the rate of
approach to the Newtonian limit the leading feature. It is convenient to
quantify this rate by the excess over the Newtonian asymptote,
$\Delta(y) \equiv \nu(y) - 1$: for $y \gtrsim 1$ the hierarchy of excesses is
\begin{equation}
\Delta_{20} < \Delta_5 < \Delta_2 < \Delta^{(n)} < \Delta_1 ,
\end{equation}
i.e., the theoretical IIFs approach the Newtonian limit faster than the
simple function $\nu_1$, yet more slowly than the rapidly converging
phenomenological functions $\nu_2$, $\nu_5$, and $\nu_{20}$. At $y = 3.5$,
for instance, $\Delta^{(3)} \simeq 0.16$ (the value $0.25$ is reached
already at $y \simeq 2.3$), whereas $\Delta_5 \simeq 4\times10^{-4}$ and
$\Delta_{20} \lesssim 10^{-12}$. Figure~\ref{fig:nu6b} displays the same
hierarchy for the reciprocal IIFs $1/\nu$: the high-$\eta$ phenomenological
functions $1/\nu_5$ and $1/\nu_{20}$ rise to the plateau $1/\nu = 1$
already by $y \simeq 1.5$--$2$, whereas $1/\nu_2$ and the theoretical
curves reach only $1/\nu \simeq 0.86$--$0.96$ at the edge of the plotted
range.

The deep-(m)MOND behavior, however, is qualitatively different, and it is
the log-log representation of Fig.~\ref{fig:nu6a} (bottom) that exposes it:
at $y \ll 1$ each function appears as a straight line whose slope directly
measures its power-law exponent. The phenomenological functions form a
single branch, $\nu \propto y^{-1/2}$ (the line marked Deep-MOND); of the
theoretical IIFs, $\nu^{(2)}$, $\nu^{(4)}$, and $\nu^{(6)}$ lie on the same
branch with unit coefficient, whereas $\nu^{(3)}$ and $\nu^{(5)}$ depart
from it toward steeper power laws: explicitly, $\nu^{(3)} \propto
y^{-2/3}$ and $\nu^{(5)} \propto y^{-3/5}$. At $y = 10^{-4}$, for example,
the deep-MOND line reads $\nu = 10^2$, while the same power laws give
$\nu^{(3)} \simeq 4.6\times 10^2$ and $\nu^{(5)} \simeq 2.5\times 10^2$,
in agreement with the plotted curves. It is this difference in the
deep-(m)MOND slopes that underlies the modified baryonic Tully--Fisher
relation discussed in Secs.~\ref{sec:sec3}, \ref{sec:phi5}:
in the limit $y \to 0$ the theory yields
$g \propto g_N^{1-\beta} a_0^{\beta}$ with $\beta = 2/3$ and
$\beta = 3/5$ for $\nu^{(3)}$ and $\nu^{(5)}$, respectively --- rather
than the $\beta = 1/2$ law on which the standard MOND BTFR rests.

The large-$y$ behavior separates the two families in a more subtle way. The
RAR has the expansion
\begin{equation}
\nu_{\rm rar}(y) = \frac{1}{1-e^{-\sqrt{y}}}
                 = 1 + e^{-\sqrt{y}} + O\!\left(e^{-2\sqrt{y}}\right),
\label{rarexp}
\end{equation}
i.e., its corrections to the Newtonian limit decay exponentially. All the
other IIFs shown approach this limit algebraically: for the
phenomenological family of eq.~(\ref{nusim}), $\nu_\eta = 1 +
y^{-\eta}/\eta + O(y^{-2\eta})$, so that only the simple function
$\nu_1$ has a $1/y$ tail, while for the theoretical IIFs
$\nu^{(n)} = 1 + c_k/y + \ldots$ with $c_2 \simeq 0.50$,
$c_3 \simeq 0.58$, $c_4 \simeq 0.34$, $c_5 \simeq 0.40$, and
$c_6 \simeq 0.35$ (see eqs.~(\ref{nu2fin}, \ref{nu4fin},
\ref{nu6fin})).

\begin{figure}[htbp]%
\centering%
        \includegraphics[width=0.98\linewidth,height=8cm,keepaspectratio]{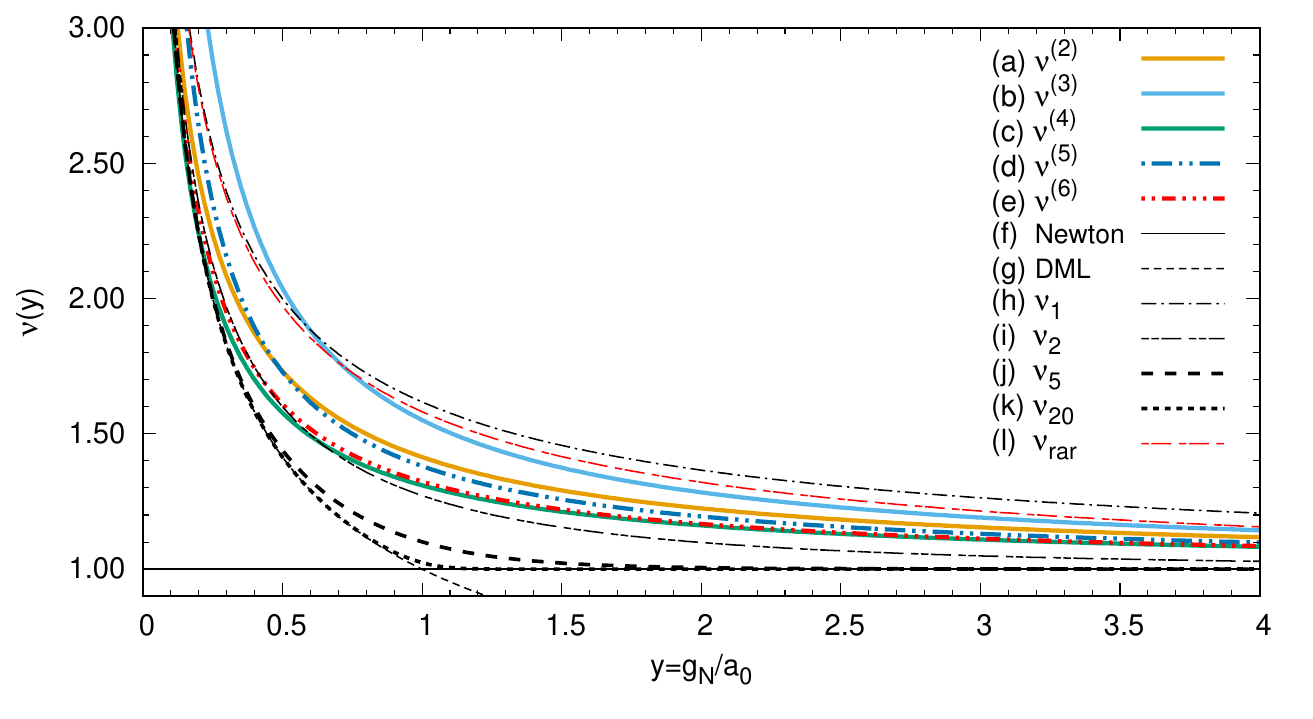}
        \includegraphics[width=0.98\linewidth,height=8cm,keepaspectratio]{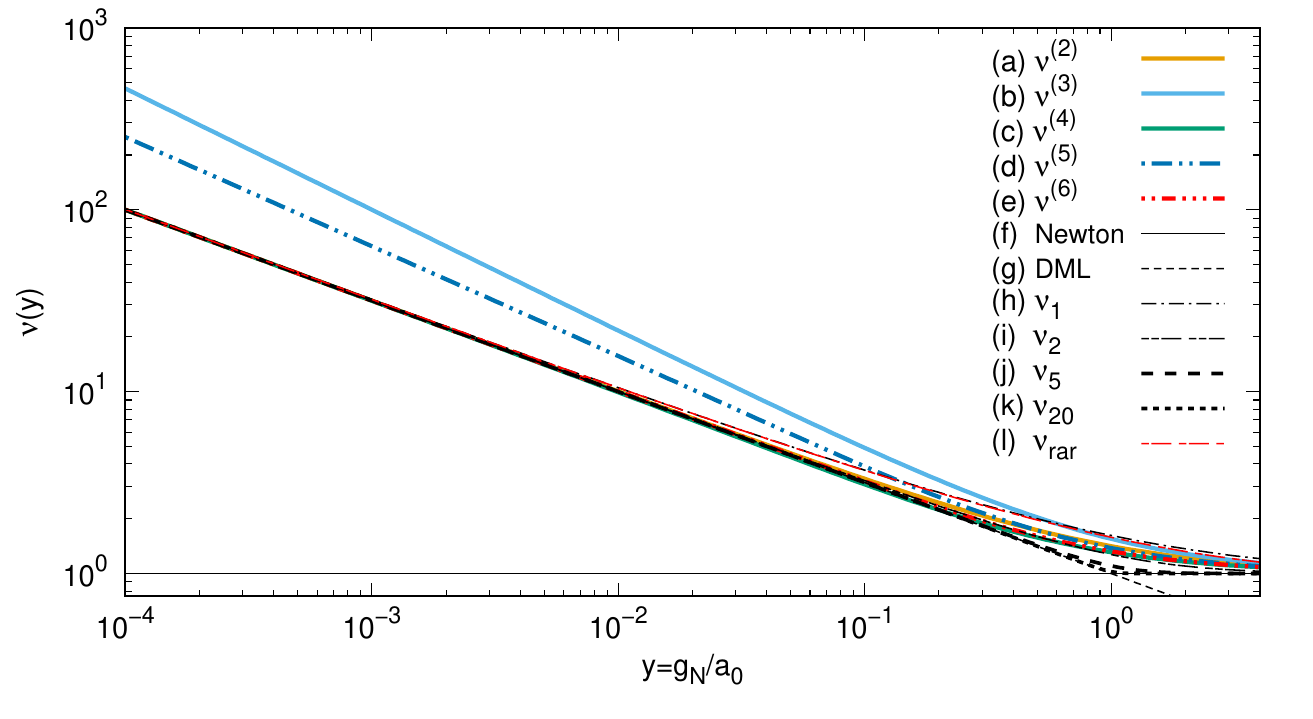}%
\caption{$\nu(y)$ for the theoretical MOND and mMOND IIFs
$\nu^{(2)}(y)$--$\nu^{(6)}(y)$ and the phenomenological IIFs:
$\nu_\eta$ with $\eta=1,2,5,20$, eq.~(\ref{nusim}), the RAR,
eq.~(\ref{nuRAR}), and the Newtonian asymptote and the deep-MOND
asymptote $\nu \propto y^{-1/2}$, shown in the transition region
$y\in[0,4]$ on a linear scale (top panel) and in the deep-(m)MOND
regime $y\in[10^{-4},4]$ on a log-log scale (bottom panel), where
the  deep-mMOND IIFs depart from the deep-MOND branch
toward steeper power laws.}
\label{fig:nu6a}
\end{figure} 

\FloatBarrier

\begin{figure}[htbp]%
\centering%
        \includegraphics[width=0.98\linewidth]{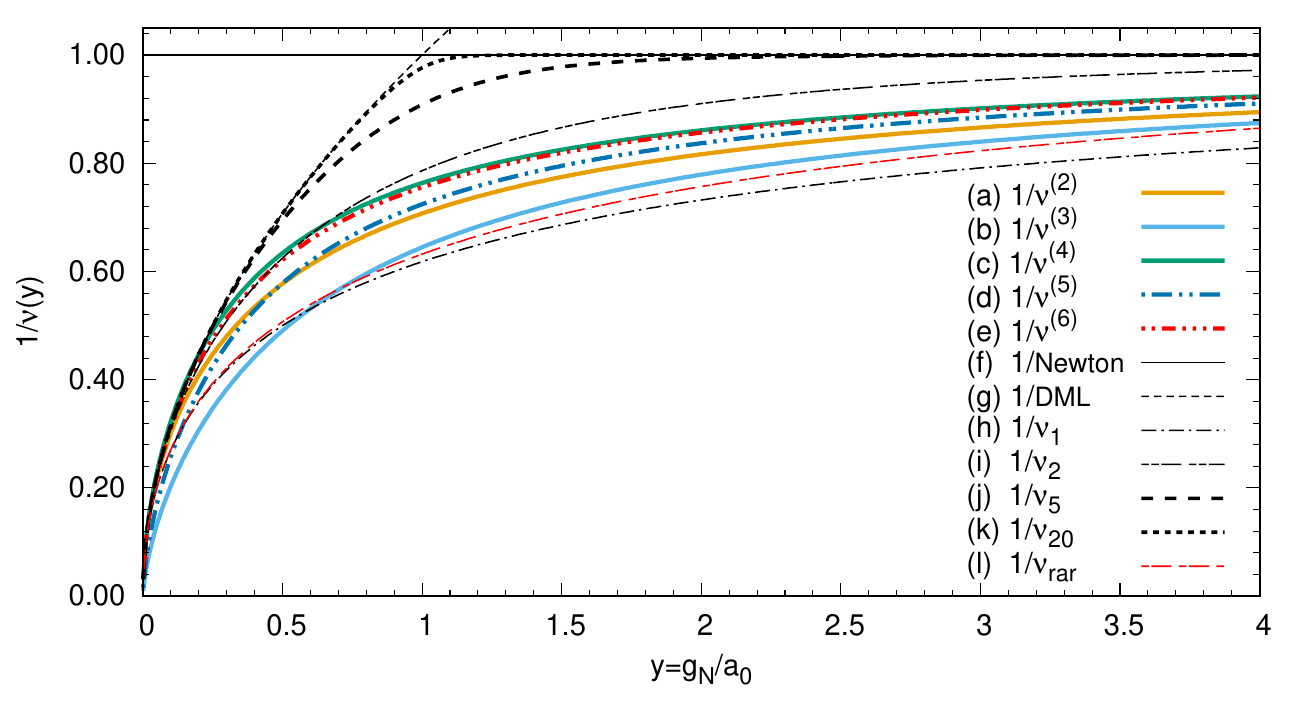}  %
        \includegraphics[width=0.98\linewidth]{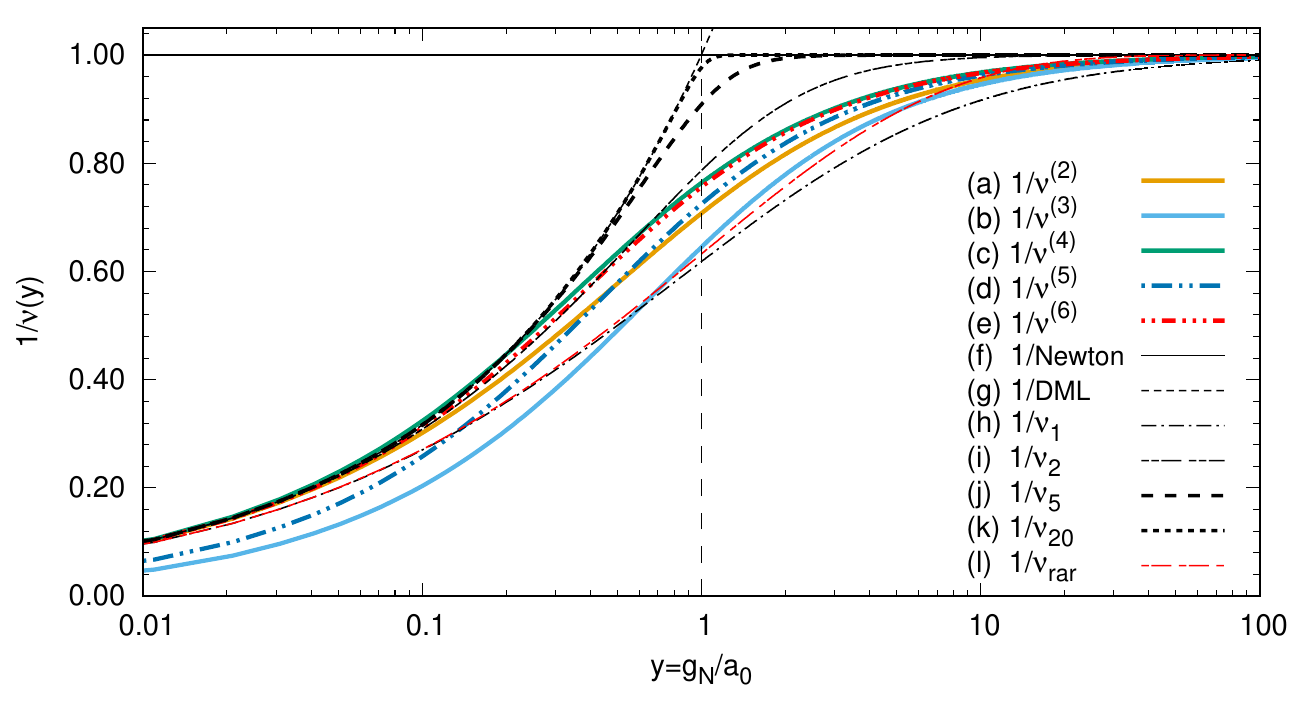} %
   \caption{Same as Fig.~\ref{fig:nu6a}, but for the reciprocal functions
$1/\nu(y)$: in the transition region $y\in[0,4]$ on a linear scale
(top panel) and for $y\in[0.01,100]$ on a logarithmic $y$ scale
(bottom panel), where the RAR is seen merging with the Newtonian
asymptote at high $y$.}
\label{fig:nu6b}
\end{figure}

\begin{figure}[t]
\centering
        \includegraphics[width=0.98\linewidth]{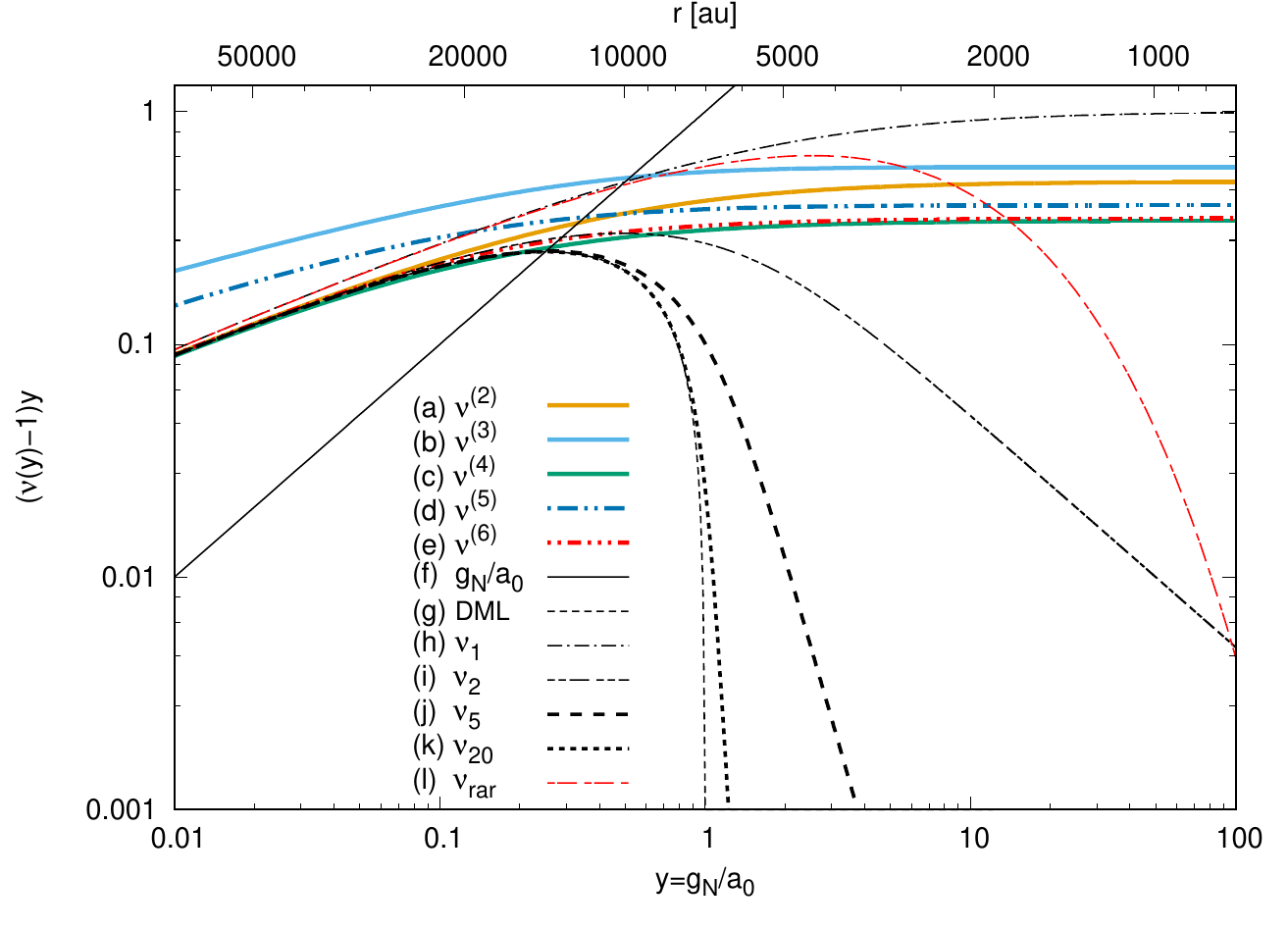}%
\caption{
        The MOND excess acceleration $\delta g/a_0=(g-g_N)/a_0=(\nu(g_N/a_0)-1)\,g_N/a_0$
between the MONDian and Newtonian accelerations for the theoretical IIFs
$\nu^{(2)}$--$\nu^{(6)}$, %
the phenomenological functions $\nu_\eta$ of eq.~(\ref{nusim}) with
$\eta=1,2,5,20$, and the RAR $\nu_{\rm rar}$ (eq.~(\ref{nuRAR})),
in the representation of \citep{solar1} (logarithmic scales):
(a)~$(\nu^{(2)}(y)-1)\,y$;
(b)~$(\nu^{(3)}(y)-1)\,y$;
(c)~$(\nu^{(4)}(y)-1)\,y$;
(d)~$(\nu^{(5)}(y)-1)\,y$;
(e)~$(\nu^{(6)}(y)-1)\,y$;
(f)~$y=g_N/a_0$ itself, for reference;
(g)~the deep-MOND asymptote, $(y^{-1/2}-1)\,y$, shown where positive ($y<1$);
(h)~simple IIF, $(\nu_1(y)-1)\,y$, eq.~(\ref{nusim});
(i)~standard IIF, $(\nu_2(y)-1)\,y$, eq.~(\ref{nusim});
(j)~$(\nu_5(y)-1)\,y$, eq.~(\ref{nusim});
(k)~$(\nu_{20}(y)-1)\,y$, eq.~(\ref{nusim});
(l)~$(\nu_{\rm rar}(y)-1)\,y$.
The curves (a)--(e) flatten onto $\delta g/a_0=c_k\simeq0.34$--$0.58$,
the coefficients of their algebraic Newtonian tails, so that at
Solar-System accelerations ($y\gtrsim10^4$) the MOND excess is an
essentially constant $\delta g\simeq c_k\,a_0$. The upper horizontal
axis shows the corresponding heliocentric distance for the Sun,
$r=\sqrt{GM_\odot/(a_0y)}\simeq7.0\times10^3\,\mathrm{au}\;y^{-1/2}$.
}                      
\label{fig:if6c}
\end{figure}

Since an exponential correction always overtakes an algebraic one at
sufficiently large $y$, the RAR eventually merges with every function
shown --- but where it does so separates the two families dramatically.
For the theoretical IIFs, the crossings occur within the data range:
at $y \simeq 8.5$, $5.7$, $14.1$, $11.7$, and $13.7$ for
$n = 2$, $3$, $4$, $5$, and $6$, respectively (for $\nu^{(3)}$ and
$\nu^{(5)}$ the crossings are double, at $y \simeq 0.7$, $5.7$ and
$0.14$, $11.7$, respectively), i.e., at accelerations
$g_N \sim (0.7\text{--}1.7)\times10^{-9}\,\mathrm{m\,s^{-2}}$, at the
very high-acceleration end of the rotation-curve data, where the RAR
approaches the Newtonian line and the scatter increases. These crossings
are visible at the high-$y$ end of the logarithmic panel
Fig.~\ref{fig:nu6b} (bottom). With the standard IIF and high-$\eta$ phenomenological
functions, by contrast, the merger is deferred far beyond the 
range probed by rotation curves: $y \simeq 97$ for $\nu_2$, $y \simeq 1.4\times 10^3$ for
$\nu_5$, and $y \simeq 5\times 10^4$ for $\nu_{20}$, i.e., at
$g_N \simeq 1.2\times10^{-8}$, $1.7\times10^{-7}$, and
$6\times10^{-6}\,\mathrm{m\,s^{-2}}$, respectively. 
Within the galactic acceleration range --- that is, below the
crossings listed above --- the RAR thus lies above all the theoretical
IIFs and the standard function, providing a stronger MOND boost than
any of them, second only to the simple IIF among the functions shown.
The rapid Newtonian convergence of $\nu_5$ and $\nu_{20}$, by
contrast, removes their differences with the RAR far beyond the range
probed by galactic rotation curves.

Moreover, the transition region, $y \sim 1$--$3$, is precisely where the
RAR is determined most tightly, as it departs most from the Newtonian
line. In this regime the RAR lies above all the theoretical IIFs, with a
difference $\Delta\nu \sim 0.04$--$0.27$ depending on the function
(smallest for $\nu^{(3)}$, largest for $\nu^{(4)}$ and $\nu^{(6)}$).
Beyond the crossings quoted above the ordering reverses: the algebraic
excess $c_k/y$ keeps $\nu^{(n)}$ systematically above the RAR at
arbitrarily large $y$, even though both approach unity and the absolute
difference falls below $\Delta\nu \sim 0.05$ already at
$y \simeq 3.4$--$5.2$ depending on $n$ (for $\nu^{(3)}$ it never
exceeds $0.05$ in this regime). Rotation curves of sufficient quality 
in the transition region may thus be able to tell the theoretical IIFs apart 
from the phenomenological ones. 

The Solar System provides a sterner test than galaxies.
Figure~\ref{fig:if6c}, drawn in the spirit of \citep{solar1}, shows
the MOND excess acceleration $\delta g/a_0 = (\nu-1)y$ as a function
of $y = g_N/a_0$. All the theoretical IIFs flatten onto plateaus
$\delta g/a_0 = c_k \simeq 0.34$--$0.58$ already at $y \gtrsim 10$;
for the Sun this corresponds to heliocentric distances
$r \simeq 7\times10^3\,{\rm au}\; y^{-1/2}$, so that throughout the
planetary system ($y \gtrsim 5\times10^4$, from Neptune inward) they
predict an essentially constant residual acceleration
$\delta g \simeq c_k a_0 = (4\text{--}7)\times10^{-11}\,
\mathrm{m\,s^{-2}}$. The poor Newtonian convergence noted in
Sect.~\ref{sec:sec3} has thus, unfortunately, survived the inclusion
of the higher moments: their only effect is to lower the plateau
value from $a_0$ to $(0.3\text{--}0.6)\,a_0$, so that the MOND
effects in the Solar System remain of order $a_0$ and are not
suppressed. 
By contrast, the RAR and the high-$\eta$ functions are effectively
Newtonian at planetary distances, with
$\delta g < 10^{-14}\,\mathrm{m\,s^{-2}}$ at the orbit of Neptune.
Planetary ephemerides indeed require transitions of precisely such
sharpness: $n \gtrsim 20$ for the family of \citep{solar1}, according
to the global adjustment of the planetary ephemerides \citep{solar2},
while functions with algebraic $\propto 1/y$ tails, such as the simple IIF and
all the theoretical IIFs derived here are in tension with these
constraints \citep{solar1,solar2}. (Here we neglect the external
Galactic field; including it, as in the detailed ephemerides analyses,
does not rescue slow transition functions --- the quadrupole of the
resulting MONDian field is itself tightly constrained by the Cassini
data \citep{desmond24,desmond26}.) In the following section, 
 the study of 
 the
MOND phantom distributions associated with our theoretical IIFs and
with the $\nu_\eta$ family suggest a possible breakdown of the
approximation of eq.~(\ref{mo3a}) at short distances, where the
MONDian phantom density effectively interacts with the central mass; 
a refinement of this approximation may improve the rate at which the 
theoretical IIFs approach the Newtonian limit. 
Whether such a refinement can reconcile the theoretical IIFs with
the stern test of the Solar System remains to be seen.

\section{qMOND and (m)MOND phantom densities}
\label{sec:phantom} 

Phantom mass distributions whose gravity can simulate the effects of
MOND and reproduce the effects attributed to dark matter were put
forward by Milgrom himself \citep{mil86a,mil86b}, in the early days of
MOND. In this section we will explore the phantom densities arising
in qMOND --- as the response of the Galilean SCF to a point mass ---
and in MOND and mMOND, where the response is viewed from the
perspective of a non-inertial system associated with the mean field
of quantum fluctuations of the spin connection and the roles of force
and acceleration are interchanged, a step that proved crucial in our
derivation of MOND from qMOND.

\subsection{Phantom densities of the qMOND potentials}

For a spherically symmetric potential $\Phi(r)$ the phantom density is
$\rho_{\rm ph}=(4\pi G)^{-1}\nabla^2\Phi$, i.e. 
\begin{equation}\label{rhophn}
\rho_{\rm ph}^{(n)}(r)
= \frac{1}{4\pi G}\,\frac{1}{r^2}\,\frac{d}{dr}
\left( r^2\,\frac{d\Phi^{(n)}}{dr}\right) \,.
\end{equation}
With the dimensionless
radius $x=r\sqrt{\abar/\mu} = r/r_t$, 
 for $n=2,\dots,6$, we obtain 
\begin{align}
\rho_{\rm ph}^{(2)} &= \frac{1}{4\pi G}\frac{\abar^{3/2}}{\sqrt{\mu}}\;
\frac{2x}{\big(1+x^4\big)^{1/2}} , 
\label{rhoph2}\\[2pt]
\rho_{\rm ph}^{(3)} &= \frac{1}{4\pi G}\frac{\abar^{3/2}}{\sqrt{\mu}}\;
\frac{\frac{20}{9}\,x}{\big(1+\frac{5}{3}x^4\big)^{2/3}},
\label{rhoph3}\\[2pt]
\rho_{\rm ph}^{(4)} &= \frac{1}{4\pi G}\frac{\abar^{3/2}}{\sqrt{\mu}}\;
\frac{\frac{10}{3}\,x+12\,x^5}{\big(1+\frac{10}{3}x^4+6x^8\big)^{3/4}} ,
\label{rhoph4}\\[2pt]
\rho_{\rm ph}^{(5)} &= \frac{1}{4\pi G}\frac{\abar^{3/2}}{\sqrt{\mu}}\;
\frac{\frac{56}{15}\,x\,(1+6x^4)}
{\big(1+\frac{14}{3}x^4+14x^8\big)^{4/5}},
\label{rhoph5}\\[2pt]
\rho_{\rm ph}^{(6)} &= \frac{1}{4\pi G}\frac{\abar^{3/2}}{\sqrt{\mu}}\;
\frac{\frac{14}{3}\,x+56\,x^5+180\,x^9}
{\big(1+7x^4+42x^8+90x^{12}\big)^{5/6}} .
\label{rhoph6}
\end{align}

For a point central mass all profiles vanish linearly, $\rho_{\rm ph}\propto x$, as $r\to0$:
the core is Newtonian, and the only remaining source of
$\nabla^2\Phi$ there is the point-mass term $\mu\,\delta^{(3)}(\vec r)$.
The asymptotic behaviour at large radii splits the orders into two
classes, according to whether the acceleration 
$d\Phi^{(n)}/dr$  at large $r$  tends to a constant:
\begin{equation}\label{rhophas}
\rho_{\rm ph}^{(n)} \to
\begin{cases}
\dfrac{1}{4\pi G}\,\dfrac{2\abar}{r}, & n=2,\\[6pt]
\dfrac{1}{4\pi G}\,\dfrac{\abar^{3/2}}{\sqrt{\mu}}\;
\dfrac{20}{9}\Big(\dfrac{3}{5}\Big)^{2/3} x^{-5/3}, & n=3,\\[8pt]
\dfrac{1}{4\pi G}\,\dfrac{2\cdot 6^{1/4}\,\abar}{r}, & n=4,\\[6pt]
\dfrac{1}{4\pi G}\,\dfrac{\abar^{3/2}}{\sqrt{\mu}}\;
\dfrac{8}{5}\,14^{1/5}\,x^{-7/5}, & n=5,\\[8pt]
\dfrac{1}{4\pi G}\,\dfrac{2\cbar}{r},\quad
\cbar=90^{1/6}\abar, & n=6.
\end{cases}
\end{equation}

For  $n=2,\,4,\,6$  the asymptotic acceleration is a constant, and the
phantom halo falls off as $\rho_{\rm ph}\propto 1/r$ --- shallower
even than the isothermal sphere, $\rho\propto r^{-2}$, with the
enclosed phantom mass growing as $r^2$. Such a tail cannot be
produced in Newtonian gravity by any finite-mass matter distribution.  
For $n=3$ and $n=5$ the acceleration itself decays as 
$r^{-2/3}$ and $r^{-2/5}$, respectively, giving steeper tails
$\rho_{\mathrm{ph}} \propto r^{-5/3}$ and $r^{-7/5}$,  thus
producing more compact phantom halos than in the previous case of even $n$.
In all cases the tails are shallower than $r^{-3}$ and the enclosed
phantom mass diverges.

Figure~\ref{fig:phqmond} shows the qMOND phantom density profiles of
orders 2 to 6 for a central point mass of $5\times 10^{10}\,M_\odot$
and $\abar = a_0/2$. Note the remarkable bell-like profiles peaked at
the characteristic transition radii $r_t$ from the point mass. These
typical qMOND phantom densities, of order
$10^{-3}\,M_\odot/\mathrm{pc}^3$, are an order of magnitude higher
than those of dark matter or MONDian phantom matter (see below).
\nopagebreak 
\begin{figure}[t]
\centering
        \includegraphics[width=0.98\linewidth]{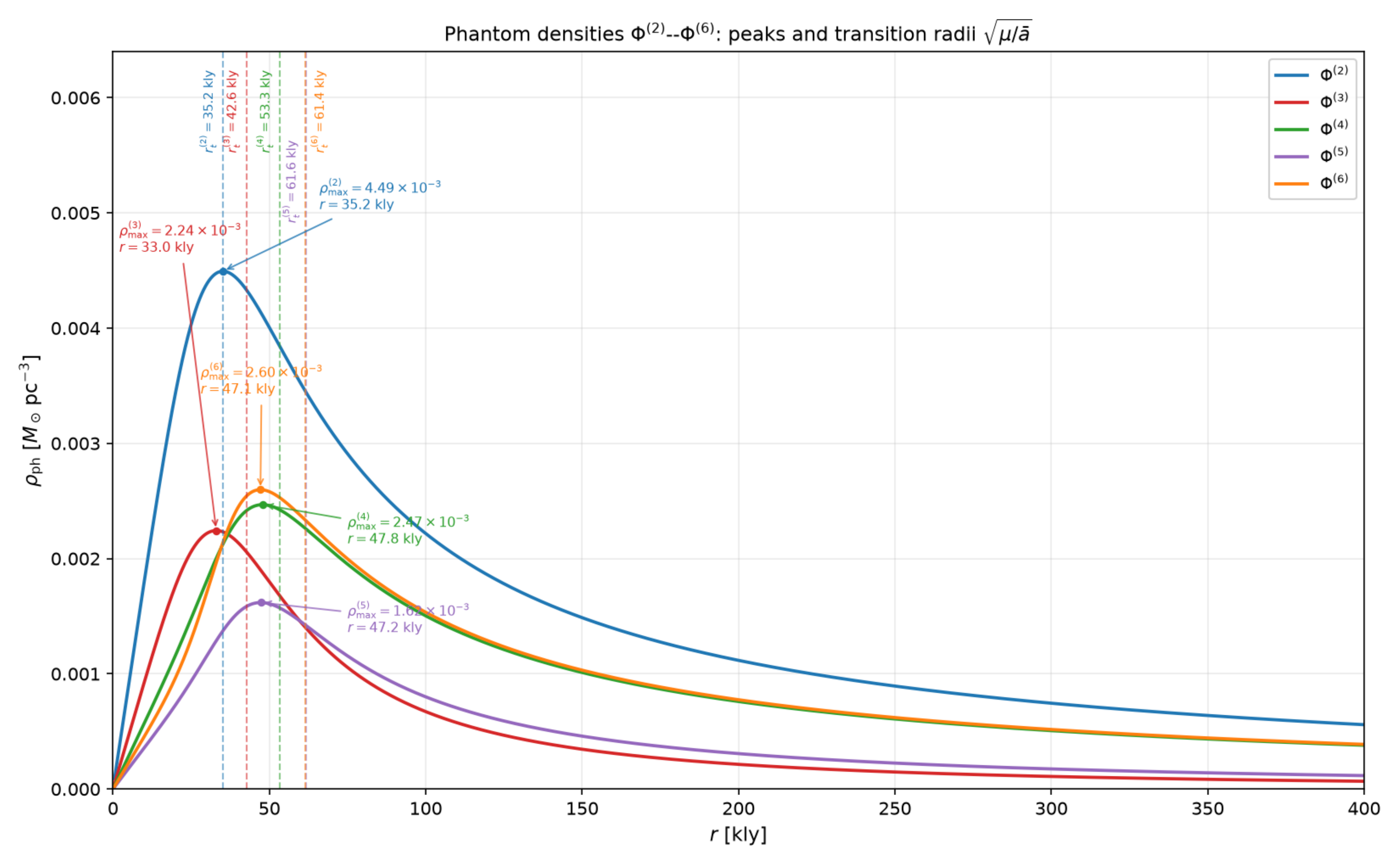} %
        \caption{qMOND phantom density profiles for $n=2,\ldots,6$ for a central point mass of $5\times 10^{10}\, M_{\odot}$ and $\abar = a_0/2 = 6 \times 10^{-11} \mathrm{m}/\mathrm{s}^2$.}
\label{fig:phqmond}
\end{figure}

\subsection{Phantom densities of MOND and mMOND}

In Newtonian gravity the spherically symmetric gravitational field $g(r)$ is  produced by the density (c.f. (\ref{rhophn}))
\beq
\rho_{\rm ph}(r) = \frac{1}{4\pi G}\,\frac{1}{r^2}\frac{d\!\left(r^2 g\right)}{dr} \,.
\label{phdef}
\eeq

Using $g(r) = \nu(y) g_N(r)$ (c.f. (\ref{numond})) with $y= GM/(a_0 r)^2$, we obtain $r^2g(r) = GM \nu(y)$ and, $d(r^2 g)/dr = GM\nu'(y) dy/dr = - 2GM y \nu'(y)/r$. 
Hence, 
\beq
\rho_{\rm ph}(r) = -\,\frac{M}{2\pi r^3}\,y\,\nu'(y) .
\label{phpoint}
\eeq
Using the expressions for our derived IIFs $\nu^{(2)}$ ---  $\nu^{(6)}$  %
and the simple ($\nu_1$) and the standard ($\nu_2$) IIFs used in MOND, we obtain the explicit formulas for the 
corresponding phantom densities: 
\beq
\begin{split}
\rho_{\rm ph}(r)=\frac{M}{2\pi r_M^{3}}\,
\begin{cases}
\dfrac{y}{2\sqrt{1+y}}\,,
 & \nu^{(2)},\\[3ex]
\dfrac{y^{5/6}\,\bigl(\sqrt{3}\,y+2\bigr)}{3\,\bigl(1+\sqrt{3}\,y+y^{2}\bigr)^{2/3}}\,,
 & \nu^{(3)},\\[3ex]
\dfrac{1}{\sqrt{y}\;\nu^{(4)}(y)}\left[
\dfrac{\dfrac{5\sqrt6}{36}\left(y+\dfrac{5\sqrt6}{36}\right)^{3}
-\dfrac{18125}{9\cdot 6^{7}}}
{\sqrt{\left(y+\dfrac{5\sqrt6}{36}\right)^{4}-\dfrac{18125}{9\cdot 6^{7}}}}
-\dfrac{125}{3\cdot 6^{7/2}}
\right],
 & \nu^{(4)},\\[3ex]
\dfrac{\sqrt[3]{\frac{14}{225}}\,y^{1/2}\,F(y)}{5\,\bigl[\nu^{(5)}(y)\bigr]^{4}}\,,
 & \nu^{(5)},\\[3ex]
\dfrac{B\,\bigl[(y+B)^{5}-B^{5}\bigr]-A\,y^{4}\,\nu^{4}-4B^{5}\,y^{2}\,\nu^{2}}
{\sqrt{y}\;\nu\,\bigl(y^{4}\nu^{4}+2A\,y^{2}\nu^{2}+2B^{5}\bigr)},
 & \nu^{(6)},\\[3ex]
\dfrac{y}{\sqrt{y+4}}\,,
 & \nu_1\ \text{(simple)},\\[3ex]
\dfrac{\sqrt{2}\,y}{\sqrt{y+\sqrt{y^{2}+4}}\;\sqrt{y^{2}+4}}\,,
 & \nu_2\ \text{(standard)},
\end{cases}
\label{phall}
\end{split}
\eeq
where $y=(r_M/r)^2$,\ $r_M=\sqrt{GM/a_0}$,
\beq
F(y)=5+20q+30q^{2}+20q^{3}+\frac{35}{9}q^{4}
-\frac{\sqrt{14}}{3}\,q^{3/2}\left[\frac{5}{2}\sqrt{T}
+\frac{q\,T'(q)}{2\sqrt{T}}\right],
\eeq
with 
\beq 
q=\sqrt[3]{\frac{14}{225}}\;\frac{1}{y}\,,
\eeq
\begin{align}
\begin{split}
T(q) &= (1+q)^{5}-\frac{11}{18}q^{5}, \\
T'(q)&= 5+20q+30q^{2}+20q^{3}+\frac{35}{18}q^{4}, 
\end{split}
\end{align}
\beq
A=\dfrac{7^{3}}{3\cdot 90^{5/3}}, \quad B=\dfrac{7}{90^{2/3}},
\eeq
and  $\nu\equiv\nu^{(6)}(y)$ in the $\nu^{(6)}$ line. 

Accordingly, the mass of the phantom halo inside radius $r$ is given by 
\begin{equation}
\frac{dM_{\rm ph}}{dr} = 4\pi r^2\,\rho_{\rm ph} = -\,\frac{2M}{r}\,y\,\nu'(y),
\qquad
\frac{d\nu}{dr} = -\,\frac{2y\,\nu'(y)}{r},
\label{mphdiff}
\end{equation} 
By assuming the normalisation  ${M_{\rm ph}}\to 0$ in the Newtonian regime $\nu\to 1$, we obtain 
\beq
{M_{\rm ph}}(r) = M(\nu(y) - 1)
\eeq 
i.e. $M_{\rm ph}$ diverges at large distances from the center where fields are weak and  $\nu(y) \propto  1/\sqrt{y}$ for MOND,  
$\nu(y) \propto  1/\sqrt[3]{y^2}$ for the third-order mMOND, see eq.~(\ref{nu31as}), and $\nu(y) \propto  1/\sqrt[5]{y^3}$ for 
the fifth-order mMOND,  see eq.~(\ref{nu5fas}). 

At large distances, the phantom densities behave as follows: 
\beq
\rho_{\rm ph}(r)\;\longrightarrow\;\frac{M}{2\pi r_M^{3}}
\begin{cases}
\dfrac{y}{2}=\dfrac{r_M}{2r^{2}}
\;\to\;\dfrac{\sqrt{GMa_0}}{4\pi G\,r^{2}}\,,
 & \nu_1,\ \nu_2,\ \nu^{(2)},\ \nu^{(4)},\ \nu^{(6)},\\[3ex]
\dfrac{2}{3}\,y^{5/6}
=\dfrac{a_0^{2/3}\,M^{1/3}}{3\pi\,G^{2/3}}\;r^{-5/3}\,,
 & \nu^{(3)},\\[3ex]
\dfrac{3}{5}\,y^{9/10}
=\dfrac{3\,a_0^{3/5}\,M^{2/5}}{10\pi\,G^{3/5}}\;r^{-9/5}\,,
 & \nu^{(5)}.
\end{cases}
\label{phaslarge}
\eeq
Thus, the simple, standard and even-order phantom halos are exactly
isothermal in the deep-MOND limit, and notably with one and the same
normalization, while the third- and fifth-order mMOND halos are
steeper, exceeding the isothermal profile by the factors
$\frac{4}{3}\,(r/r_M)^{1/3}$ and $\frac{6}{5}\,(r/r_M)^{1/5}$,
respectively.

\bigskip 

\begin{figure}[t]
\centering
        \includegraphics[width=0.98\linewidth]{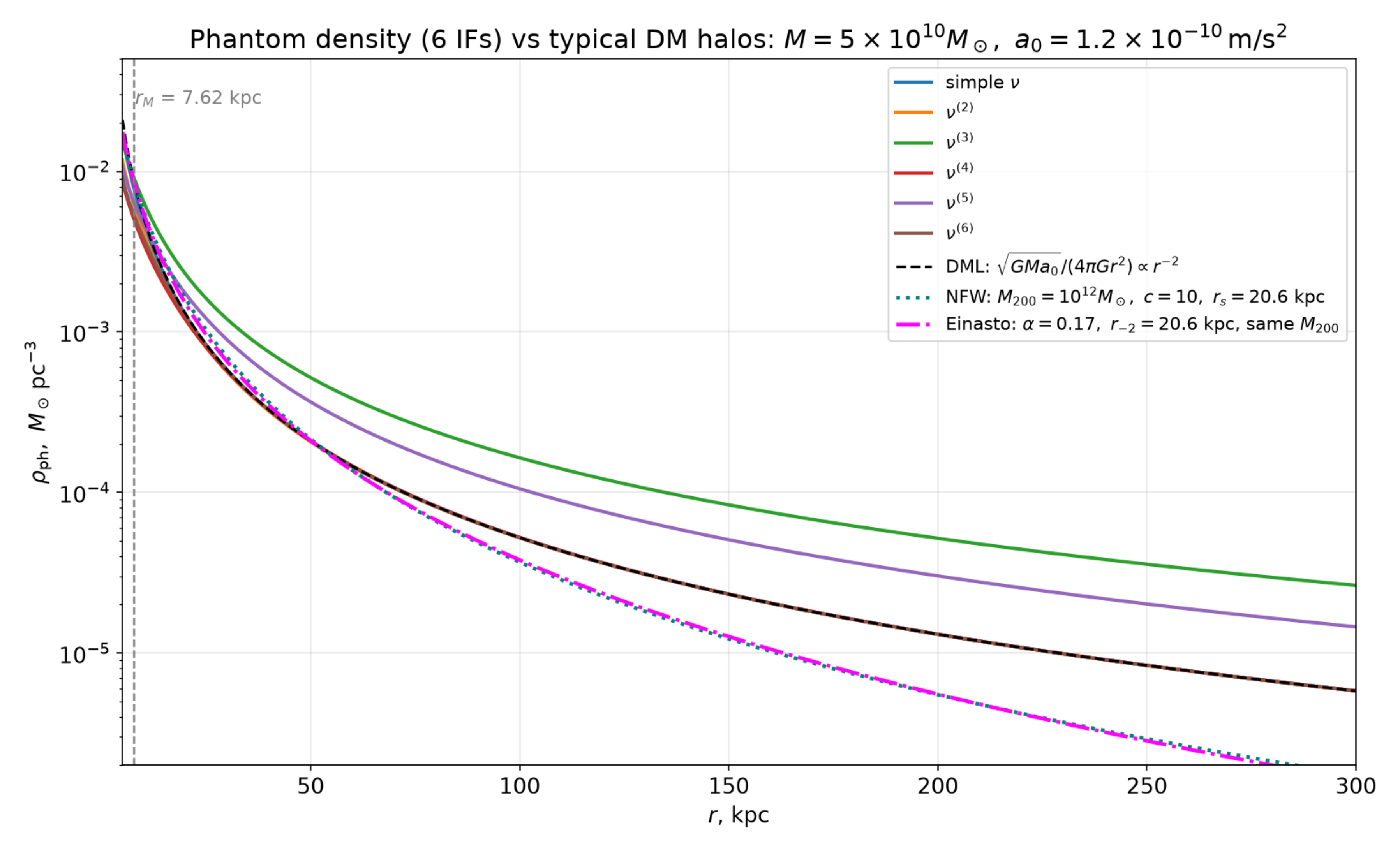} %
        \caption{MOND/mMOND phantom densities and their comparison with the standard galactic DM profiles}
\label{fig:phmond}
\end{figure}
In Fig.~\ref{fig:phmond} we show the MONDian and mMONDian phantom density profiles of order from 2 to 6 
(\ref{phall})
generated by a central point mass $M=5\times10^{10}\,M_\odot$ 
for the
IIFs $\nu^{(2)},\ldots,\nu^{(6)}$ together with the
$\nu_1$ (simple) from MOND phenomenology (eq.~(\ref{nusim})).
For all curves, $a_0=1.2\times10^{-10}\,\mathrm{m\,s^{-2}}$ is fixed,
and so is the transition radius
$r_M=\sqrt{GM/a_0}\simeq 7.6\,$kpc (vertical dashed line).
In the Newtonian regime, $\nu^{(n)}(y)=1+c_n/y+o(y^{-1})$, so that towards the centre the phantom
densities develop the power-law cusp
$\rho_{\rm ph}=Mc_n/(2\pi r_M^2\,r)\propto 1/r$, i.e. a constant phantom
acceleration $g_{\rm ph}\to c_n a_0$, the amplitudes following the
ordering $c_3\approx 0.577 >c_2 \approx 0.5 >c_5\approx 0.396 >c_6\approx 0.349>c_4\approx 0.340\,,$
seen in Fig.~\ref{fig:phmond}.
The simple $\nu_1$ density and the even-order phantom density profiles of
$\nu^{(2)}$, $\nu^{(4)}$, $\nu^{(6)}$ are practically indistinguishable
from each other and asymptotically follow the deep-MOND isothermal law
$\rho_{\rm ph}\to\sqrt{GMa_0}/(4\pi G r^2)\propto r^{-2}$.
The third- and fifth-order mMOND densities lie systematically higher:
substituting the asymptotes $\nu^{(3)}(y)\propto y^{-2/3}$ and
$\nu^{(5)}(y)\propto y^{-3/5}$ of (\ref{nu31as}) and (\ref{nu5fas}) into
(\ref{phpoint}) yields $\rho_{\rm ph}\propto r^{-5/3}$ and
$\rho_{\rm ph}\propto r^{-9/5}$, respectively, so that in the range
$50\lesssim r\lesssim 300\,$kpc they exceed the isothermal profile by
a factor of $2 - 4$.

For comparison, Fig.~\ref{fig:phmond} also shows the standard galactic
DM halo profiles: the NFW profile with $M_{200}=10^{12}\,M_\odot$ and
concentration $c=10$, $r_s=r_{-2}=20.6\,$kpc, and the Einasto profile
with $\alpha=0.17$ and the same $M_{200}$ and $r_{-2}$. In the range
$50\lesssim r\lesssim 250\,$kpc the NFW and Einasto densities run
nearly parallel to the isothermal law and lie only slightly below the
simple $\nu_1$ phantom density, while at larger radii they fall off
progressively faster, $\rho\propto r^{-3}$ for NFW and faster than any
power law for Einasto, so that the phantom densities overtake them.
Thus, over the entire range of galactic radii, the phantom halos
produced by averaged quantum fluctuations of the spin connection
reproduce the normalization and the radial behaviour of the standard
DM halo profiles generated by the same baryonic mass, without invoking
dark matter particles.

Note that the phantom densities for the $\eta$-family IIFs $\nu_\eta$ defined in (\ref{nusim})
have the form 
\beq
\rho_{\rm ph}(r) = \frac{M}{2\pi r^3}\,\frac{\nu\left(\nu^\eta - 1\right)}{2\nu^\eta - 1}\,,
\label{pheta}
\eeq
with the argument of the $\nu$-functions $y=g_N/a_0=(r_M/r)^2$. The phantom
mass within the sphere of radius $r$ retains its exact form  $M_{\rm ph}(r) = M\left(\nu - 1\right)$. 
Therefore, in the Newtonian regime near the center, where $\nu\to 1$,
\beq
\rho_{\rm ph} \simeq \frac{M^{1-\eta}\,a_0^{\eta}}{2\pi G^{\eta}}\; r^{\,2\eta-3},
\qquad
g_{\rm ph} \to \frac{1}{\eta}\,\frac{a_0^{\eta}}{g_N^{\eta-1}},
\qquad
M_{\rm ph} \propto r^{\,2\eta}.
\label{phetascale}
\eeq
For $\eta=1$ this reproduces the $1/r$ cusp of the simple IIF, while
already for $\eta=2$ (the standard IIF) the density vanishes linearly
towards the centre, $\rho_{\rm ph}\propto r$, and the hollow-core
behavior sharpens rapidly with increasing $\eta$: the phantom
densities become increasingly hollow near $r=0$ the larger $\eta>3/2$
is. This explains the observation of \citep{solar1,solar2} that IIFs
with higher $\eta$ comply better with the dynamics of the inner Solar
system, whereas our theoretically derived IIFs $\nu^{(n)}$, whose
Newtonian asymptotes coincide with that of the simple IIF, offer only
a minor improvement over the simple IIF as far as the rate of the
transition to the Newtonian regime is concerned; their distinction
from $\nu_1$ develops entirely in the deep-MOND regime,
see Fig.~\ref{fig:phmond}.

\section{Conclusion}

Although the connection between precanonical quantum gravity (pQG)
and the modifications of classical Newtonian dynamics caused by
averaged quantum fluctuations of the spin connection in the
spin-connection foam (SCF), in the form of qMOND, MOND and mMOND,
has already been established in \cite{epl25,dice24,mg17,mpla25}, the
novel contributions of this work are as follows:
\begin{enumerate}
\item An improved treatment of quantum Minkowski spacetime, which adds
the constraint (\ref{5ga5}) to the equations (\ref{3_rev}) and
(\ref{5_rev}) defining the quantum state of Minkowski spacetime. This
does not alter the description of the SCF in the non-relativistic
(Galilean spacetime) approximation which underlies the main results of
this and previous papers, but will prove essential beyond this
approximation.

\item A derivation of the new fifth- and sixth-order qMOND potentials
$\Phi^{(5)}(r)$ and $\Phi^{(6)}(r)$, expressed in terms of the Appell
$F_1$ and Lauricella $F_D^{(3)}$ functions, respectively --- see
(\ref{phi5a}), (\ref{phi5b}) and (\ref{phi6a}), (\ref{phi6b}).

\item A derivation of MOND from the qMOND dynamics in the field of
$\Phi^{(6)}(r)$ and mMOND from the qMOND dynamics in the field of
$\Phi^{(5)}(r)$, together with the respective interpolating functions
$\mu^{(6)}$ and $\mu^{(5)}$.

\item A derivation of the force-based formulations of MOND and mMOND
up to the sixth order, with the corresponding inverse interpolating
functions $\nu^{(2)}$--$\nu^{(6)}$. This derivation rests on the same
physical assumptions as the derivation of the acceleration-based
formulations and their interpolating functions $\mu^{(2)}$--$\mu^{(6)}$;
the fact that the derived $\nu$-functions satisfy the required relation
(\ref{munurel}) to the $\mu$-functions provides a self-consistency
check of our approach.

\item A radial generalization of the baryonic Tully--Fisher relation
derived from mMOND, in which the rotation speed of a galaxy in the
asymptotic (mMOND) regime is related to its baryonic mass $M$ and the
galactocentric distance $r$ as
$v_{\rm as}\propto(M^5/r)^{1/18}$ for the 3rd-order mMOND and
$v_{\rm as}\propto(M^{13}/r)^{1/50}$ for the 5th-order mMOND ---
both exponents close to the classic MOND prediction
$v_\infty\propto M^{1/4}$.

\item A derivation of the phantom density profiles produced by a point
mass immersed in the non-relativistic SCF. In the qMOND regime, we find
bell-like halos peaked at the characteristic transition radii $r_t$,
with tails shallower than $r^{-3}$ for all considered orders --- for
even $n$ as shallow as $r^{-1}$, impossible for any finite-mass
distribution in Newtonian gravity --- and peak densities about an order
of magnitude above those of dark matter or MONDian phantom matter 
(cf. Figs.~\ref{fig:phqmond} and \ref{fig:phmond}). 
The MOND and odd-order mMOND phantom densities behave very similarly
to those for the simple IIF in MOND: they diverge as $1/r$ at small
distances and fall off as $1/r^{2}$ at large distances --- the simple,
standard and even-order IIFs approach the exact isothermal law
$\rho_{\rm ph}\to\sqrt{GMa_0}/(4\pi G\,r^{2})$ with one and the same
normalization --- while the 3rd- and 5th-order mMOND densities fall off
even shallower, as $r^{-5/3}$ and $r^{-9/5}$, respectively, all lying
above the $r^{-3}$ decline of the usual dark matter profiles, which the
phantom densities therefore exceed at large galactocentric distances. The corresponding
phantom mass grows without saturation,
$M_{\rm ph}(r)=M\bigl(\nu(y)-1\bigr)$ with $y=(r_M/r)^2$: as
$M_{\rm ph}\propto r$ in MOND and as $M_{\rm ph}\propto r^{4/3}$ and
$r^{6/5}$ for the 3rd- and 5th-order mMOND
(eqs.~(\ref{nu31as}), (\ref{nu5fas})), reflecting the absence of a
finite halo size --- the price paid for reproducing flat rotation
curves without dark matter.
\end{enumerate}

These results further develop the programme of our earlier papers
\cite{bial22,ik-mink}, which followed the development of precanonical 
quantization of gravity in \cite{ikv1,ikv2,ikv3,ikv4,ikv5}.
In the works that followed \citep{epl25,dice24,mg17,mpla25}, we
pointed out that pQG provides
a framework capable of explaining the effects usually attributed to
galactic dark matter and cosmological dark energy, and their
interrelation --- a fact noted phenomenologically at the dawn of MOND
\citep{mond1,mondwhite} and in Mannheim's program of conformal
gravity \citep{mannheim,obrien1,obrien2,mann19} --- without invoking postulated
substances and particles, but merely by following the first
principles of the synthesis of quantum theory with general relativity
achieved within pQG and the physical picture of quantum space-time as
the SCF derived from it. Furthermore, the relation between Milgrom's
characteristic acceleration scale $a_0$, the slope $\gamma_0$ of the
linearly growing component of the spherically symmetric static metric
in conformal gravity, and $\sqrt{\Lambda}$, namely  
$$a_0/c^2 \sim \gamma_0 \sim 8\pi\hbar G\varkappa \sim \sqrt{\Lambda}, $$ 
naturally emerges as a consequence of the pQG framework, in which
all these scales trace back to a specific interplay between the Planck
scale, set by $G\hbar$, and the hadronic scale, set by $\varkappa$
through its relation to the Yang--Mills mass gap \citep{my-ymmg,epl25}.

\begin{figure}[t]
\centering
\includegraphics[width=0.7\linewidth]{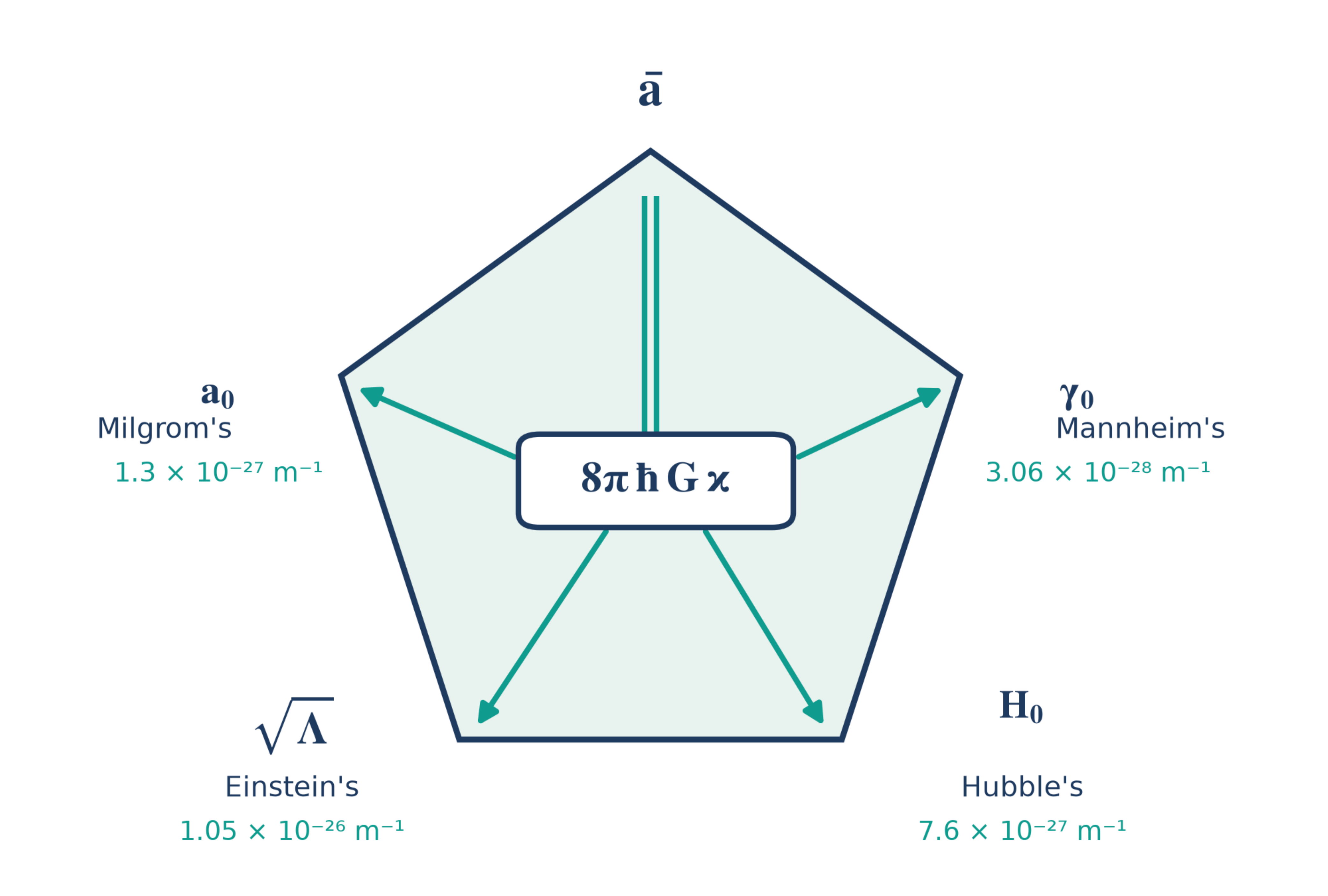}  %
\caption{The pentagon of interrelated characteristic scales: the pQG
scale $8\pi\hbar G\varkappa$ at the centre, and the variance $\abar$
of quantum fluctuations of the spin connection together with
Milgrom's $a_0$, Mannheim's $\gamma_0$, Einstein's $\sqrt{\Lambda}$,
and Hubble's $H_0$ at the vertices; the double line marks the
equality $\abar = 8\pi\hbar G\varkappa$ established in
(\ref{avom2}).}
\label{fig:pentagon}
\end{figure}

\FloatBarrier

The striking connection between the scale $8\pi\hbar G\varkappa$,
which appears upon the procedure of precanonical quantization in pQG,
the variance of the fluctuations of the spin connection, $\abar$,
calculated from the wave function of the Galilean SCF, and the other
characteristic scales of the universe is summarized in
Fig.~\ref{fig:pentagon}. While the $a_0$, $\gamma_0$, $\sqrt{\Lambda}$,
and $\abar$ vertices of this pentagon already admit a qualitative
explanation within pQG, the Hubble vertex requires an extension of
the SCF underlying this work to the cosmological context --- an
extension which we leave for future work.

\backmatter

\bmhead{Acknowledgements}
We thank Dr. Natascha Riahi (Vienna) for reading a draft of the manuscript and for her critical comments.

\nopagebreak

\begin{appendices}

\phantomsection
\addcontentsline{toc}{section}{Appendices}
\section{%
The integral~(\ref{phi5int}) in terms of the Appell function $F_1$}\label{secA1}

Let us consider the indefinite integral with positive real parameters $\mu$ and $\bar{a}$: 
\beq
I = \int \left(\frac{\mu^5}{r^{10}} + \frac{14}{3}\frac{\mu^3 \bar{a}^2}{r^6} + \frac{14 \mu \bar{a}^4}{r^2} \right)^{1/5} dr \,.
\eeq
Substituting  $z = r^4$, so that $dz = 4r^3 dr$, $dr = \frac{1}{4} z^{-3/4} dz$, gives 
\begin{equation}
I = \frac{\mu}{4} \int z^{-5/4} \left( 1 + \frac{14}{3} \frac{\bar{a}^2}{\mu^2} z + 14 \frac{\bar{a}^4}{\mu^4} z^2 \right)^{1/5} dz.
\eeq
The quadratic polynomial under the radical factorizes into %
\beq
1 + \frac{14}{3} \frac{\bar{a}^2}{\mu^2} z + 14 \frac{\bar{a}^4}{\mu^4} z^2 = (1 - \lambda_+ z)(1 - \lambda_- z),
\eeq
where %
\begin{equation}
\lambda_{\pm} = \frac{(-7 \pm i\sqrt{77})\bar{a}^2}{3\mu^2} \,.
\eeq
Then the integral can be evaluated using the formula %
\beq \label{b5}
\int t^{a-1} (1 - x t)^{-b_1} (1 - y t)^{-b_2} \,dt = \frac{t^a}{a} \, F_1\!\left(a; \, b_1, b_2; \, a+1; \, x t, \, y t\right) + C \,,
\eeq
where $F_1$ is the Appell function defined by the bivariate hypergeometric series 
\beq \label{b6}
F_1(a; b_1, b_2; c; x, y) = \sum_{m,n=0}^{\infty} \frac{(a)_{m+n} (b_1)_m (b_2)_n}{(c)_{m+n} \, m! \, n!} \, x^m y^n  \,, 
\eeq
and $
(a)_n = a(a+1)(a+2)\cdots(a+n-1) %
$ is the Pochhammer symbol (shifted factorial). 

Note that Eq. (\ref{b5}) follows from the Euler representation of $F_1$ \citep{functions,erdelyi,appel13}
\begin{equation}
F_{1}\!\left(a;\,b_1,\,b_2;\,c;\,x,\,y\right)
= \frac{\Gamma(c)}{\Gamma(a)\,\Gamma(c-a)}
\int_0^1 u^{a-1}\,(1-u)^{c-a-1}\,(1-xu)^{-b_1}\,(1-yu)^{-b_2}\,du .
\label{F1euler}
\end{equation}
Upon setting $c=a+1$, $u=ts$, 
\begin{align}
\int_0^t u^{a-1}(1-xu)^{-b_1}(1-yu)^{-b_2}\,du
  &= t^{a}\int_0^1 s^{a-1}(1-xt\,s)^{-b_1}(1-yt\,s)^{-b_2}\,ds,
\nn  \\[2pt]
  &= \frac{t^{a}}{a}\,F_{1}\!\left(a;\,b_1,b_2;\,a+1;\,xt,\,yt\right).
\end{align}

The result is 
\beq\label{b7}
I = -\frac{\mu}{r} F_1\left(-\frac{1}{4}; -\frac{1}{5}, -\frac{1}{5}; \frac{3}{4}; -\frac{(7+i\sqrt{77})\bar{a}^2 r^4}{3\mu^2}, -\frac{(7-i\sqrt{77})\bar{a}^2 r^4}{3\mu^2}\right) + C,
\end{equation}
where $C$ denotes the constant of integration.

The Appell hypergeometric series in (\ref{b6}) converges in the unit polydisc  $|x| <1$, $|y| <1$. Hence the representation in (\ref{b7}) 
works for sufficiently small $r < \left(\frac{3}{14}\right)^{1/4} \sqrt{\frac{\mu}{\abar}}$.  
Although it can be understood via an analytic continuation beyond it,  
it is of interest to find a representation of the potential given by the convergent series at large $r$.

For large $r$, the leading behaviour of the integrant is $\propto \left(14\mu\abar^4/r^2\right)^{1/5}$. 
Its integral behaves as $\propto r^{3/5}$. We, therefore, factor the dominant term:
\beq
\left(
\frac{\mu^5}{r^{10}}
+\frac{14}{3}\frac{\mu^3\bar a^2}{r^6}
+14\frac{\mu\bar a^4}{r^2}
\right)^{1/5}
=  %
  \left(\left(\frac{14\mu\abar^4}{r^2}\right)
\left(
1+\frac13\zeta^2+\frac1{14}\zeta^4
\right)\right) ^{1/5},
\eeq
where $\zeta={\mu}/{\bar a\,r^2}   
$
such that 
$
dr=  %
 -\tfrac12\sqrt{\mu/\abar}\,\zeta^{-3/2}\,d\zeta, \;
r^{-2/5}=\bigl(\bar a\zeta/\mu\bigr)^{1/5} . 
$
Then the integral becomes
\beq
-\frac12\,14^{1/5}\sqrt{\mu\abar}
\int
\left(1+\frac13\zeta^2+\frac1{14}\zeta^4\right)^{1/5}\,\frac{d\zeta}{\zeta^{13/10}} \,.
\eeq
By setting $t=\zeta^2, \;
\zeta^{-13/10}\,d\zeta
=\frac12 t^{-23/20}\,dt$, 
 the quadratic factorizes as 
\beq
1+\frac13 t+\frac1{14}t^2=(1-s_+ t)(1-s_- t)
\eeq
with the roots 
\beq 
s_{\pm}=-\frac16\pm i\frac{\sqrt{77}}{42}.
 \eeq

The integral is again a generating integral for the Appell function $F_1$, now with parameters
\beq
a= -\frac3{20},\qquad b_1=b_2=-\frac15,  \qquad c = a+1=\frac{17}{20}.  
\eeq
Hence, 
\begin{align}
I = \frac{5}{3}\, %
\sqrt[5]{14\mu \abar^4 r^3}\,  
F_1\Biggl(
-\frac{3}{20};-\frac15,-\frac15;\frac{17}{20};
s_+ t,s_- t
\Biggr)
+C',
\end{align}
where  $t = \mu^2/\abar^2r^4$.

\section{%
The integral (\ref{phi6int}) in terms of the Lauricella function \(F_D^{(3)}\)}\label{secA2}

To evaluate the indefinite integral
\beq \label{B1}
I = \int\left(
\frac{\mu^6}{r^{12}}
+7\frac{\abar^2\mu^4}{r^8}
+42\frac{\abar^4\mu^2}{r^4}
+\cbar^6
\right)^{1/6}\,dr
\eeq
we proceed as follows: 

\noindent 
1. Factor out the leading monomial $\mu/r^2$:
\beq
\left(
\frac{\mu^6}{r^{12}}
+7\frac{\abar^2\mu^4}{r^8}
+42\frac{\abar^4\mu^2}{r^4}
+\cbar^6
\right)^{1/6}
=\frac{\mu}{r^2}
\Biggl(
1+7\zeta^2+42\zeta^4+k^6\zeta^6
\Biggr)^{1/6}, \nn
\eeq
where %
\beq
\zeta=\frac{\abar\,r^2}{\mu},\qquad
k=\frac{\cbar}{\abar}  . \nn
\eeq
2. Substitute $\zeta\mapsto t=\zeta^2$,  eq.~(\ref{B1}) yields 
\beq
I = \int t^{-5/4}
\bigl(1+7t+42t^2+k^6 t^3\bigr)^{1/6}\,dt.
\eeq
3. Factorize the cubic polynomial 
\beq
1+7t+42t^2+k^6 t^3
=(1-s_1 t)(1-s_2 t)(1-s_3 t), \nn
\eeq
where $s_1,s_2,s_3$ are the three roots of the cubic equation
\beq
s^3+7s^2+42s+k^6=0. \nn
\eeq
4. Then the resulting integral is the standard generating integral for the trivariate Lauricella function $F^{(3)}_D$  \citep{functions,erdelyi,appel13}: 
\beq \label{fd}
\int t^{a-1}\prod_{i=1}^3(1-s_i t)^{-b_i}\,dt
=\frac{t^a}{a}\,
F_D^{(3)}(a;b_1,b_2,b_3;a+1;s_1 t,s_2 t,s_3 t),
\eeq
with the parameters
\beq
a =-\frac14,\qquad
b_1=b_2=b_3=-\frac16.
\eeq
The  Lauricella function $F_D^{(3)}$ is defined by the (Lauricella) series 
\beq
F_D^{(3)}(a; b_1, b_2, b_3; c; x_1, x_2, x_3) = 
\sum_{m,n,p=0}^{\infty} 
\frac{(a)_{m+n+p} (b_1)_m (b_2)_n (b_3)_p}{(c)_{m+n+p} \, m! \, n! \, p!} \, x_1^m x_2^n x_3^p \,, 
\eeq 
a trivariate generalization of the Gauus hypergeometric series. 
 It converges %
for $|x_{1,2,3}|<1$,  and it is understood via analytic continuation elsewhere. 

Therefore, 
\begin{align}
&\int\left(
\frac{\mu^6}{r^{12}}
+7\frac{\abar^2\mu^4}{r^8}
+42\frac{\abar^4\mu^2}{r^4}
+\cbar^6
\right)^{1/6}\,dr   
\nn \\[1mm]
&\qquad=
-\frac{\mu}{r}\,
F_D^{(3)}\Biggl(
-\frac14;-\frac16,-\frac16,-\frac16;\frac34;
s_1 t,\,s_2 t,\,s_3 t
\Biggr)
+C,
\end{align} 
where  $t = \abar^2 r^4/\mu^2$ 
and \(s_1,s_2,s_3\) are the roots defined above. 
This expression is defined by the convergent Lauricella series for  sufficiently small $r$. 

\bigskip

To obtain the expression converging at large $r$, we observe that 
 the constant term dominates at infinity, so we factor it out of the radicand:
\beq
\left(
\frac{\mu^6}{r^{12}}
+7\frac{\abar^2\mu^4}{r^8}
+42\frac{\abar^4\mu^2}{r^4}
+\cbar^6
\right)^{1/6}
=\cbar\Biggl(
1+42k^4 t+7k^2 t^2+ t^3
\Biggr)^{1/6},
\eeq
and introduce the new dimensionless variable 
$t = ({\mu}/{\cbar\,r^2})^2$.    
Then 
\beq
\int\ldots\,dr
=-\frac14\sqrt{\mu\cbar}
\int
\bigl(1+42k^4 t+7k^2 t^2+t^3\bigr)^{1/6}\,\frac{dt}{t^{5/4}} \,.
\eeq
Factorization of the cubic  yields
\beq
1+42k^4 t+7k^2 t^2+t^3
=(1-s_1 t)(1-s_2 t)(1-s_3 t),
\eeq
where \(s_1,s_2,s_3\) are the three roots of the cubic equation
\beq
s^3+42k^4 s^2+7k^2 s+1=0.
\eeq
Using the generating integral for Lauricella functions of type $F_D^{(n)}$   
\citep{functions,erdelyi,appel13}  
\beq 
\int t^{a-1} \prod_{k=1}^{n} (1 - x_k t)^{-b_k} \,dt = \frac{t^a}{a} \, F_D^{(n)}\!\left(a; \, b_1, \dots, b_n; \, a+1; \, x_1 t, \dots, x_n t\right) + C \,,
\eeq
we can express the integral in terms of  the trivariate Lauricella functions\ of type $F_D^{(3)}$  
 with the parameters
\beq
a=-\frac14,\qquad
b_1=b_2=b_3=-\frac16, 
\eeq
     namely, 
\begin{align}
&\int\left(
\frac{\mu^6}{r^{12}}
+7\frac{\abar^2\mu^4}{r^8}
+42\frac{\abar^4\mu^2}{r^4}
+\cbar^6
\right)^{1/6}\,dr
\\[1mm]
&\qquad=
\cbar\,r\,
F_D^{(3)}\Biggl(
-\frac14;-\frac16,-\frac16,-\frac16;\frac34;
s_1 t,s_2 t,s_3 t
\Biggr)
+C' \,,
\end{align}
where $ t=({\mu}/{\cbar\,r^2})^2$ and 
\(s_1,s_2,s_3\) are the roots of the cubic \(s^3+42k^4 s^2+7k^2 s+1=0\) with \(k=\abar/\cbar\). 
The series definition of \(F_D^{(3)}\) converging for sufficiently small $|x_{1,2,3}|$, now converges at large $r$. 
\end{appendices}

\phantomsection

\end{document}